\documentclass[a4paper,11pt]{article}
\usepackage{jheppub} 
\usepackage{lineno}

\usepackage[T1]{fontenc}
\usepackage{lmodern} 

\PassOptionsToPackage{normalem}{ulem}
\usepackage{array}
\usepackage{calc}
\usepackage{longtable}
\usepackage{multirow,booktabs}
\usepackage{relsize}
\usepackage{pstricks}
\usepackage{graphicx}
\usepackage{xspace}
\usepackage{units}
\usepackage{afterpage}
\usepackage{placeins}
\usepackage{graphpap}

\usepackage[format=hang,labelfont=bf,hypcap=true]{caption}
\usepackage{subcaption}
\usepackage{bm}

\newcommand{\UGeV}{\ensuremath{\mathrm{GeV}}\xspace}

\newcommand{\sla}[1]{\ensuremath{{#1\kern-0.45em/}}}

\newcommand{\bea}{\begin{align}}
\newcommand{\eea}{\end{align}}
\newcommand{\beq}{\begin{equation}}
\newcommand{\eeq}{\end{equation}}

\newcommand{\bs}{\begin{split}}
\newcommand{\es}{\end{split}}

\newcommand{\bi}{\begin{itemize}}
\newcommand{\ei}{\end{itemize}}
\newcommand{\bc}{\begin{center}}
\newcommand{\ec}{\end{center}}
\newcommand{\bac}{\begin{array}{c}}
\newcommand{\bacc}{\begin{array}{cc}}
\newcommand{\ea}{\end{array}}

\def\spa#1.#2{\langle#1\,#2\rangle}
\def\spb#1.#2{[#1\,#2]}

\newcommand\lep{LEP\xspace}

\newcommand\LEP{\lep}

\newcommand\HERA{HERA\xspace}
\newcommand\EIC{EIC\xspace}

\newcommand{\MCatNLO}{M\protect\scalebox{0.8}{C}@N\protect\scalebox{0.8}{LO}\xspace}

\newcommand{\Herwig}{H\protect\scalebox{0.8}{ERWIG}\xspace}

\newcommand{\Pythia}{P\protect\scalebox{0.8}{YTHIA}\xspace}

\newcommand{\Collier}{C\protect\scalebox{0.8}{OLLIER}\xspace}

\newcommand{\OpenLoops}{O\protect\scalebox{0.8}{PEN}L\protect\scalebox{0.8}{OOPS}\xspace}

\newcommand{\Sherpa}{S\protect\scalebox{0.8}{HERPA}\xspace}
\newcommand{\Comix}{C\protect\scalebox{0.8}{OMIX}\xspace}

\newcommand{\Amegic}{A\protect\scalebox{0.8}{MEGIC}\xspace}
\newcommand{\CSS}{CSS\protect\scalebox{0.8}{HOWER}\xspace}

\newcommand{\Ahadic}{A\protect\scalebox{0.8}{HADIC}\xspace}

\newcommand{\Professor}{P\protect\scalebox{0.8}{ROFESSOR}\xspace}
\newcommand{\Apprentice}{A\protect\scalebox{0.8}{PPRENTICE}\xspace}
\newcommand{\Rivet}{R\protect\scalebox{0.8}{IVET}\xspace}

\newcommand{\LHAPDF}{L\protect\scalebox{0.8}{HAPDF}\xspace}

\newcommand{\hmer}{H\scalebox{0.8}{MER}\xspace}
\newcommand{\hztool}{HZT\scalebox{0.8}{OOL}\xspace}

\usepackage{todonotes}
\usepackage{subcaption}
\usepackage{xcolor}
\usepackage{tikz}
\usepackage{float}

\usepackage{hyperref}
\hypersetup{pdfborder={0 0 0},unicode=true}

\preprint{MCNET-26-44, ZU-TH 65/26}

\title{Hadronisation tuning beyond LEP: complementary constraints from HERA data}

\author[1]{Christian G\"utschow,}
\author[2]{Peter Meinzinger,}
\author[3]{Vithyaban Anjelo Narendran,}
\author[4]{Moritz Pabst,}
\author[4]{and Steffen Schumann}

\affiliation[1]{Centre for Advanced Research Computing, University College London, Gower Street, London, WC1E 6BT, UK}
\affiliation[2]{Physik-Institut, Universität Z\"urich, CH-8057 Z\"urich, Switzerland}
\affiliation[3]{Department of Physics, University of Oxford, Denys Wilkinson Building, Keble Road, Oxford, OX1 3RH, UK}
\affiliation[4]{Institut f\"ur Theoretische Physik, Georg-August-Universit\"at G\"ottingen, Friedrich-Hund-Platz 1, 37077 G\"ottingen, Germany}

\hypersetup{
    pdfauthor={Christian G\"utschow, Peter Meinzinger, Vithyaban Anjelo Narendran, Moritz Pabst, Steffen Schumann},
    pdftitle={Hadronisation tuning beyond LEP: complementary constraints from HERA data},
    pdfkeywords={
    }
}

\abstract{
Monte Carlo event generators rely on phenomenological models of hadronisation, such as the Lund-string and cluster-fragmentation models, whose parameters are traditionally calibrated to $e^+e^-$ collider data.
We investigate whether deep-inelastic scattering measurements at HERA admit a common parameterisation with LEP data and provide additional constraints on hadronisation. 
To facilitate their use, we have migrated additional \HERA analyses to the \Rivet framework.
Employing History Matching, an emulator-based approach that identifies regions
of parameter space compatible with the data, we independently calibrate the cluster-fragmentation model
of the \Sherpa event generator to \LEP and \HERA measurements. 
Sampling the overlap of the resulting parameter regions allows us to quantify the remaining parameter freedom 
and the corresponding spread of observable predictions.
We find that both datasets admit common parameter values
and that the \HERA measurements constrain beam-remnant fragmentation as well as several parameters already accessible at LEP, reducing their ranges in some cases by more than a factor of two.
Conversely, correlations among model parameters allow LEP data to indirectly constrain beam-remnant fragmentation, 
highlighting the importance of a joint calibration. 
Finally, we present predictions for the future Electron-Ion Collider (EIC), demonstrating how the inclusion of HERA data affects both central predictions and estimates of hadronisation-parameter uncertainties.
}

\begin{document}

\maketitle
\flushbottom

\tableofcontents

\section{Introduction}

The description of hadronic final states in Monte Carlo event generators (MCEGs) relies on the combination of perturbative QCD calculations with phenomenological models of non-perturbative dynamics~\cite{Buckley:2011ms,Campbell:2022qmc}. A central ingredient is the hadronisation model, which describes the transition from the partonic final state of the shower evolution to primary hadrons. Two approaches have become particularly well established.
Cluster-hadronisation models~\cite{Webber:1983if,Gottschalk:1983fm,Winter:2003tt,Chahal:2022rid}, based on the QCD colour-preconfinement property~\cite{Amati:1979fg}, are employed in \Herwig~\cite{Bellm:2015jjp,Bellm:2019zci,Bellm:2025pcw} and \Sherpa~\cite{Gleisberg:2003xi,Sherpa:2019gpd,Sherpa:2024mfk}. String-fragmentation models~\cite{Andersson:1983ia,Andersson:1983jt,Andersson:1997xwk}, motivated by the approximately linear confining potential between colour charges, form the basis of hadronisation in the \Pythia family of generators~\cite{Sjostrand:1986hx,Bengtsson:1987kr,Sjostrand:1993yb,Sjostrand:2006za,Bierlich:2022pfr}.
Both approaches introduce a sizeable number of phenomenological parameters that need to be calibrated against experimental measurements, ranging from global event shapes and energy-flow observables to identified-particle multiplicities and momentum spectra.

A central assumption underlying these models is the universality of the hadronisation mechanism across different collision systems. Consequently, their parameters are traditionally constrained using precision
measurements of electron--positron annihilation, in particular those at the $Z^0$ pole by the LEP experiments.
The absence of coloured particles in the initial state makes these measurements particularly well suited to isolate the effects of final-state fragmentation. In hadron--hadron collisions, additional non-perturbative phenomena, including beam-remnant fragmentation and multiple parton interactions, complicate such a calibration.

Deep-inelastic lepton--hadron scattering (DIS) provides a particularly interesting intermediate environment. The presence of a single hadronic beam gives access to colour configurations and fragmentation dynamics that are absent in electron--positron annihilation, while avoiding much of the complexity associated
with the underlying event in hadron--hadron collisions.
Measurements of hadronic final states in DIS therefore offer an opportunity both to test the transferability of hadronisation models calibrated to LEP data and to constrain parameter combinations that are only weakly probed by these data.

The H1 and ZEUS experiments at HERA have performed a wealth of measurements relevant to such studies. However, a significant fraction of these measurements has so far been difficult to exploit in contemporary event-generation workflows.
As part of this work, we have migrated a number of analyses from the \hztool library~\cite{Bromley:1995np,Waugh:2006ip,HZTool} to the \Rivet analysis package~\cite{Bierlich:2024vqo}. Beyond their application to hadronisation-model calibration, these analyses provide valuable benchmarks for recent advances in the perturbative description of DIS~\cite{Carli:2010cg,Banfi:2023mhz,Knobbe:2023ehi,Buonocore:2024pdv,Karlberg:2024hnl,Borsa:2024rmh,Meinzinger:2025pam,Helenius:2026odp}.
The renewed interest in precision simulations of DIS is driven in particular by the future Electron-Ion Collider (EIC) at Brookhaven National Laboratory~\cite{Accardi:2012qut,AbdulKhalek:2021gbh}, prospective electron--hadron collisions at CERN~\cite{Ahmadova:2025vzd}, and applications in neutrino physics~\cite{FerrarioRavasio:2024kem,Krauss:2026lzf}.

Conventional approaches to generator calibration, commonly referred to as \emph{tuning}, typically seek a parameter point that minimises a goodness-of-fit measure, such as a weighted $\chi^2$. Parameter uncertainties are then often estimated through local variations around the resulting optimum. When combining heterogeneous data sets, however, it is of interest to establish whether the parameter regions favoured by the individual data sets are mutually compatible and to identify the additional constraints provided by each. Addressing these questions through local variations around individual best-fit points can be challenging, particularly in high-dimensional parameter spaces featuring extended degeneracies or disconnected regions of comparable fit quality.

\begingroup
\sloppy
In this work, we employ History Matching (HM)~\cite{craig1997pressure, bower2010galaxy, vernon2014galaxy}, recently applied to hadronisation-model calibration using LEP data~\cite{Iskauskas:2026rxi}. HM  aims to identify regions of parameter space that cannot be ruled out on the basis of the available observations and the associated uncertainties.
 Such regions are referred to as \emph{non-implausible},
emphasising that the absence of grounds for exclusion does not constitute positive evidence in favour of a parameter point.
\par
\endgroup
To efficiently explore high-dimensional parameter spaces, HM employs Bayes linear emulators~\cite{goldstein2007bayes} that provide estimates of the generator response and the corresponding emulation uncertainty. We use the implementation provided by the \hmer package~\cite{iskauskas2021hmer}.

We apply this approach to the \Ahadic cluster-hadronisation model implemented in \Sherpa. We independently determine the non-implausible regions of parameter space using measurements from LEP and HERA and subsequently study their intersection. The LEP calibration comprises 19 model parameters, while the HERA calibration includes three additional parameters governing beam-remnant fragmentation. The use of emulators with output-specific subsets of active variables allows us to explore the full parameter space without decomposing the calibration into a sequence of lower-dimensional tunes.

The remainder of this paper is organised as follows: In Sec.~\ref{sec:HMforLEP}, we introduce the simulation setup and review the HM procedure using the calibration to LEP data. Section~\ref{sec:HMforHERA} presents the HERA measurements, their sensitivity to hadronisation-model parameters and the results of an independent HM calibration to DIS data. In Sec.~\ref{sec:HMcombined} we combine the LEP and HERA constraints and study their impact on predictions for LEP, HERA and the EIC. Finally, we present our conclusions in Sec.~\ref{sec:conclusions}. 

\section{History Matching for cluster fragmentation using LEP data}\label{sec:HMforLEP}

In this work, we consider the \Ahadic cluster-fragmentation model~\cite{Chahal:2022rid} implemented in the \Sherpa-3 multi-purpose event generator~\cite{Sherpa:2024mfk}. The current model constitutes a substantial revision of the implementation employed in earlier releases of \Sherpa~\cite{Winter:2003tt}. An initial calibration of \Ahadic using \Professor~\cite{Buckley:2009bj} was presented in Ref.~\cite{Chahal:2022rid}. A subsequent calibration to LEP event-shape and jet 
observables using \Apprentice~\cite{Krishnamoorthy:2021nwv} has been presented in Ref.~\cite{Knobbe:2023njd}. 
The latter thereby included an estimate of uncertainties inherent to the tuning method based on dedicated 
replica tunes. More recently, Ref.~\cite{Iskauskas:2026rxi} employed HM to constrain both \Ahadic and the Lund-string fragmentation model of \Pythia~\cite{Bierlich:2022pfr}, using a common
perturbative simulation setup and an identical set of LEP measurements. In the following, we summarise the simulation setup and introduce the HM procedure using the calibration of \Ahadic to LEP data. 
This calibration serves as the baseline against which we assess the additional constraints provided by HERA.

\subsection{Simulation of hadronic final states at LEP}
\label{sec:sim-setup}

For all our event simulations we employ a pre-release version of \Sherpa-3.1~\cite{Sherpa:2024mfk}.
To accurately model perturbative QCD phenomena, we evaluate the hard-process component 
for $e^+e^-\to q\bar{q}+0,1j$ at next-to-leading order (NLO) accuracy, assuming four light-quark 
flavours. To properly account for heavy-flavour final states, we furthermore consider
$e^+e^-\to b\bar{b}+0,1j$ production at NLO, treating the $b$-quarks as massive. For the 
strong coupling we assume $\alpha_s(m_Z^2)=0.118$ with three-loop running. Tree-level matrix 
elements are provided by \Comix~\cite{Gleisberg:2008fv} and \Amegic~\cite{Krauss:2001iv}. 
One-loop virtual amplitudes are taken from the internal loop generator of \Sherpa, except for
$e^+e^-\to b\bar{b}+0,1j$, where \OpenLoops~\cite{Cascioli:2011va} in conjunction with the
\Collier library~\cite{Denner:2002ii,Denner:2005nn,Denner:2010tr} is used. Infrared divergences 
are treated by Catani--Seymour dipole subtraction~\cite{Catani:1996vz,Catani:2002hc}, implemented 
in \Amegic~\cite{Gleisberg:2007md}. NLO calculations are matched to  the \Sherpa dipole shower~\cite{Schumann:2007mg} (\CSS) using the \MCatNLO method~\cite{Hoeche:2011fd}, and final states 
of different jet multiplicity are merged with the truncated-shower method~\cite{Hoeche:2009rj,Hoeche:2010kg,Hoeche:2012yf,Gehrmann:2012yg}. We use a merging-scale 
parameter of $Q_\text{cut}=\sqrt{y_\text{cut}\,s}$ with $y_\text{cut}=10^{-2}$, where the centre-of-mass
energy is given by $\sqrt{s}=91.2\,\text{GeV}$. The generation of primary hadrons is accomplished with \Ahadic~\cite{Chahal:2022rid}, while their subsequent decays are treated by \Sherpa's internal hadron-decay module. 
To analyse simulated events and for the representation of experimental measurements we employ the \Rivet analysis package~\cite{Bierlich:2024vqo}.

The \Ahadic model comprises two main stages, cluster formation and cluster decay~\cite{Chahal:2022rid}. Following the termination of the parton shower, final-state gluons are forced to split non-perturbatively into quark--anti-quark or diquark--anti-diquark pairs. The resulting constituents, endowed with non-vanishing constituent masses, are combined according to their colour connections into              colour-singlet mesonic or baryonic clusters, exploiting the colour-preconfinement property of QCD~\cite{Amati:1979fg}.\footnote{We here discard the option of soft-colour reconnections~\cite{Pabst:2026pwv}, 
i.e.\ the large-$N_c$ colour assignments obtained after terminating the evolution with \CSS are not altered.} The formed primary clusters are then subject to an iterative fission process 
\begin{equation}\label{eq:CDecay}
    {\cal{C}}[f_1\bar{f}_2] \to    {\cal{C}}_1[f_1\bar{f}]  + {\cal{C}}_2[f\bar{f}_2] \,, 
\end{equation}
where again (di)quark-flavour pairs  $f\bar{f}$ are drawn from the vacuum. Ultimately, low-mass clusters transition to known hadrons, which subsequently decay. Both elements of the hadronisation model introduce 
sets of parameters, steering, for example, flavour and spin-state selections, or aspects of the fission kinematics. 

For the two-body cluster decay ${\cal{C}}\to {\cal{C}}_1+{\cal{C}}_2$, with the flavour assignments according to Eq.~\eqref{eq:CDecay}, the four-momenta of the decay products, expressed in the rest frame of ${\cal{C}}$, read
\begin{align}
    p^\mu_{{\cal{C}}_1} &= \frac{m_{\cal{C}}}{2}\left(z^{(1)}n^\mu_+ + (1-z^{(2)})n^\mu_-\right)+k^\mu_T\,,\\ 
    p^\mu_{{\cal{C}}_2} &= \frac{m_{\cal{C}}}{2}\left((1-z^{(1)})n^\mu_+ + z^{(2)}n^\mu_-\right)-k^\mu_T\,.
\end{align}
Here we assume that the constituents of the decaying cluster, i.e.\ $f_1$ and $\bar{f}_2$, move along the positive and negative $z$-direction, respectively. $z^{(1),(2)}$ denote longitudinal momentum fractions with respect to the light-like vectors $n^\mu_\pm=(1,0,0,\pm 1)$, and $k^\mu_T$ denotes the transverse momentum, whose magnitude is drawn from a Gaussian distribution of width $k_{T,0}$ with an upper cutoff $p_{T,\max}$. The momentum fractions are distributed according to
\begin{equation}\label{eq:zdist}
    {\cal{P}}_i(z)\propto z^{\alpha_i}(1-z)^{\beta_i} \,\exp\left(-\frac{\gamma_i}{z}\,\frac{k^2_T+\tilde{m}^2}{k^2_{T,0}}\right)\,, \quad i \in \{ h, \ell, d, B \}\,,
\end{equation}
where the parameter set $i$ depends on the type of the respective constituent, $f_1$ or $\bar{f}_2$: leading quarks ($h$), i.e.\ quarks present at the end of the parton shower, non-leading quarks ($\ell$), diquarks ($d$), and beam-remnant (di)quarks ($B$), cf.\ Sec.~\ref{sec:HMforHERA}. The parameters $\alpha_i$ and $\beta_i$ govern the shape of the distribution, while $\gamma_i$ controls the exponential suppression of small momentum fractions, with $\tilde{m}$ set by the constituent masses of the decaying cluster. The transverse-momentum parameters $k_{T,0}$ and $p_{T,\max}$ are common to all constituent types and also enter the non-perturbative gluon splittings, which are governed by one further parameter, $\alpha_g$, cf.\ Tab.~\ref{tab:hadronisation-params}.

For details of the model, we refer to the original publication~\cite{Chahal:2022rid}. Of the 50 parameters in
\Ahadic, we vary the same 19 parameters considered in Ref.~\cite{Iskauskas:2026rxi} for the calibration to electron--positron data. Their physical interpretation and initial parameter-value ranges are summarised in Tab.~\ref{tab:hadronisation-params}. For DIS, we additionally vary three parameters governing beam-remnant fragmentation, as discussed in Sec.~\ref{sec:HMforHERA}. 
All remaining parameters are kept at their default values.

\subsection{Emulation and History Matching}
\label{subsec:hmer}

\begin{figure}
    \centering
    \includegraphics[width=1.0\linewidth]{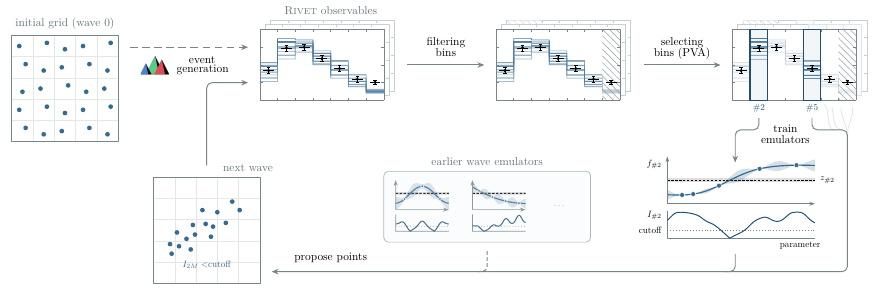}
    \caption{Illustration of the History Matching and Bayes linear emulation workflow for hadronisation-model calibration, see text for details.}
    \label{fig:flowchart}
\end{figure}

In contrast to conventional tuning methods, which aim to find a \emph{best-fit} set of model parameters for a given set of constraining data, called targets in what follows, HM attempts to identify the regions of parameter space that are not excluded by the data, i.e.\ that can be considered non-implausible. To this end, HM uses an implausibility measure based on the discrepancy between the data and the expectation value of a Bayes linear emulator, which is trained to approximate the model response at a given parameter point. The emulator also quantifies the uncertainty of its prediction away from the points seen during training. To fully explore high-dimensional parameter spaces, HM proceeds in consecutive \emph{waves}, each of which further reduces the remaining non-implausible volume, until certain stopping criteria are met. A graphical illustration of the HM workflow detailed in what follows is given 
in Fig.~\ref{fig:flowchart}.

Here we use the calibration of \Ahadic to LEP data to introduce the HM procedure and the nomenclature used below for HERA. Following Ref.~\cite{Iskauskas:2026rxi}, to which we refer for a more detailed discussion, we use the same 432 target bins. The corresponding \Rivet analyses and observables are listed in Tabs.~\ref{tab:lep-analysis} and \ref{tab:tune-observables-lep} in App.~\ref{app:anas_obs}, respectively. The initial grid, which we denote by \emph{wave~0}, consists of 1000 \Sherpa runs that span the ranges of the 19 parameters listed in Tab.~\ref{tab:hadronisation-params}. In each wave, we reserve half of the runs for validation and train the emulators on the other half. Before selecting the outputs to emulate, we remove bins that are too sparsely populated to be emulated reliably: each bin must contain at least ten effective entries in at least 80\% of the runs. We further require the envelope of the predictions across the runs to cover the measured value within three standard deviations of its combined uncertainty, which serves a purpose similar to the grid-envelope criterion in \Apprentice.\footnote{As in conventional tuning approaches, this requirement excludes bins for which the generator cannot reproduce the measurement within the considered parameter ranges and uncertainties. Such bins may nevertheless provide valuable information on deficiencies of the underlying modelling.} Among the remaining bins of each observable, a Principal Variable Analysis (PVA)~\cite{McCabe01051984,cumming2007dimension} then selects a subset that captures most of the variation between the runs, such that each group of strongly correlated bins is represented by only a few selected bins. For each observable, we select the smallest number of bins that explain 95\% of the variance across the runs, but at most five. In total, 95 bins are emulated in wave~0 and 101 in each of the subsequent waves.

For each selected bin~$i$, we train a Bayes linear emulator of the \Sherpa prediction $f_i(\boldsymbol{x})$ at the parameter point~$\boldsymbol{x}$. The emulator combines a regression surface, given by a polynomial of at most second order in the parameters, with a correlated residual that captures the deviations of the training runs from this surface. The polynomial terms are selected by stepwise regression, and the parameters entering the regression form the \emph{active variables} of the bin. Only these enter the correlated residual, while the effect of the remaining, inactive parameters is absorbed into an uncorrelated nugget term. After the Bayes linear adjustment to the training runs, the emulator provides at each $\boldsymbol{x}$ an expected bin content $\mathrm{E}[f_i(\boldsymbol{x})]$ and a variance $\mathrm{Var}[f_i(\boldsymbol{x})]$, which is small close to the training points and grows with the distance from them. The emulators are validated against the runs held back, as described in detail in Ref.~\cite{Iskauskas:2026rxi}. The \emph{implausibility} of bin~$i$ is defined as the distance between the emulated and the measured value~$z_i$, in units of the combined standard deviation,
\begin{equation}
  I_i(\boldsymbol{x})=\frac{\big|\mathrm{E}[f_i(\boldsymbol{x})]-z_i\big|}{\sqrt{\mathrm{Var}[f_i(\boldsymbol{x})]+\sigma_{\text{exp},i}^2+\sigma_{\text{MC},i}^2+\sigma_{\text{disc},i}^2}}\,.
  \label{eq:implausibility}
\end{equation}
Besides the emulator variance and the experimental uncertainty $\sigma_{\text{exp},i}$, the denominator contains the statistical uncertainty of the MC prediction, $\sigma_{\text{MC},i}$, taken as the mean MC error of the bin across the runs, and a model discrepancy $\sigma_{\text{disc},i}$, which accounts for deficiencies of the simulation that no choice of parameters can remove, such as missing higher orders in the matrix elements, the limited logarithmic accuracy of the parton shower and limitations of the hadronisation model. We fix it by expert judgement and, following Ref.~\cite{Iskauskas:2026rxi}, set it to 3\% of the measured value. The implausibility of a parameter point as a whole is given by the second-largest bin-wise implausibility, $I_{2M}(\boldsymbol{x})$, and the point is ruled implausible if $I_{2M}(\boldsymbol{x})$ exceeds a cutoff of~3. Tolerating a single bin above the cutoff prevents one poorly emulated or poorly modelled bin from ruling out an otherwise acceptable point.

The choice of a cutoff of three is motivated by Pukelsheim's three-sigma rule~\cite{pukelsheim1994three}, according to which at least approximately 95\% of the probability mass of a unimodal distribution with finite variance lies within three standard deviations of its mean. This provides a conservative criterion for identifying large discrepancies without assuming Gaussianity. Its application to the second-largest implausibility should be understood as a pragmatic exclusion criterion and does not imply a corresponding confidence level for the resulting parameter region.

We emphasise that HM constitutes an iterative exclusion procedure. The resulting non-implausible region contains parameter points that cannot be ruled out given the selected observations and the assumed uncertainties. HM does not assign a posterior probability to these points, nor does it identify a preferred parameter point within the remaining region. Consequently, the distributions obtained by sampling this region depend on the sampling prescription and should be interpreted accordingly.

Using these emulators, we draw 800 parameter points for the next wave from the non-implausible region, i.e.\ with $I_{2M}(\boldsymbol{x})<3$. To generate these points, \hmer starts from a Latin hypercube design, populates the non-implausible region by line and importance sampling, and selects the final points with a maximin criterion, such that they cover the whole region. \Sherpa is then run at these points and the resulting runs are used to train the emulators for the next wave.

As a result, the runs of each wave lie within the non-implausible region of all preceding waves; \emph{wave~3}, for example, consists of the runs at the points selected with the emulators of waves~0, 1 and~2. As the training runs become increasingly local, the emulator variance shrinks and the implausibility becomes more discriminating, such that bins whose emulators were too uncertain to rule out parameter space in one wave can do so in the next. A bin may therefore be emulated in several waves, whenever it is selected by the PVA. In this case, it is assigned the largest implausibility among its emulators, and $I_{2M}$ is evaluated over all bins emulated in any wave. In our LEP calibration, these are 171 distinct bins with a total of 297 emulators after wave~2. Since additional emulators can only increase $I_{2M}$, a point ruled out in an earlier wave remains ruled out, and the non-implausible region contracts with each wave. The wave-0 emulators alone leave less than $10^{-3}$ of the initial parameter space non-implausible, and the emulators of waves~0 to~2 together less than $10^{-7}$.\footnote{We estimate these fractions by drawing between $2\cdot 10^5$ and $10^6$ points uniformly within the (reduced) parameter ranges of the respective waves and counting the points that pass the emulators.}

\begin{figure}
    \centering
    \includegraphics[width=0.49\linewidth]{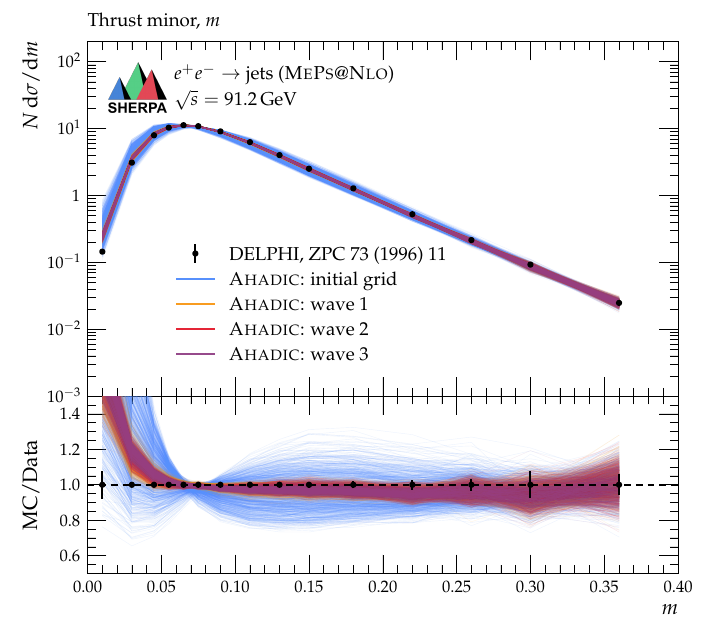}\hfill
    \includegraphics[width=0.49\linewidth]{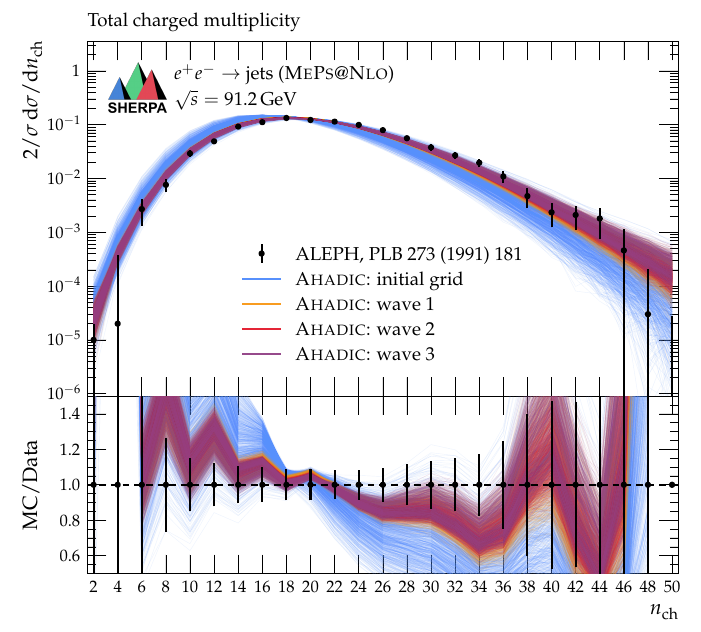}
    \caption{Thrust minor from DELPHI~\cite{DELPHI:1996sen} (left) and charged-particle multiplicity from ALEPH~\cite{ALEPH:1991ldi} (right), compared with the \Sherpa predictions of the initial grid points and of waves~1 to~3. 
    \label{fig:lep-observables}}
\end{figure}

We stop the HM sequence after three waves. The main reason is that the spread of the predictions no longer decreases. Across the 29 LEP observables, the width of the band spanned by the central 90\% of the predictions in each bin shrinks by a median factor of 0.40 from the initial grid to wave~1 and of 0.80 from wave~1 to wave~2, but remains unchanged from wave~2 to wave~3. This is illustrated in Fig.~\ref{fig:lep-observables} for the DELPHI thrust minor~\cite{DELPHI:1996sen} and the ALEPH charged-particle multiplicity~\cite{ALEPH:1991ldi}. In addition, the emulator uncertainty has become a subdominant contribution to the denominator of Eq.~\eqref{eq:implausibility}: at the wave-3 points, the variance of the wave-2 emulators stays below 5\% of the total uncertainty at every point for almost half of the emulated bins. Where it exceeds the combined experimental and modelling uncertainties, the implausibility of the bin lies well below the cutoff. Together, these observations suggest that further waves would yield diminishing returns in terms of the precision of the resulting predictions.

\begin{figure}
    \centering
    \includegraphics[height=0.53\linewidth]{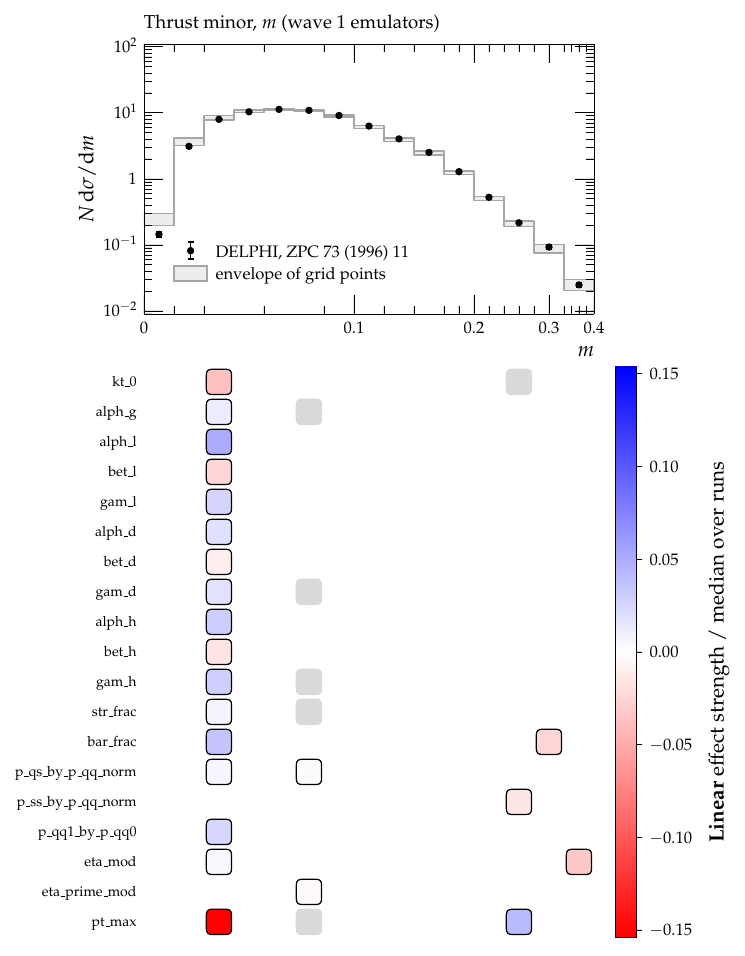}\hfill
    \includegraphics[height=0.53\linewidth]{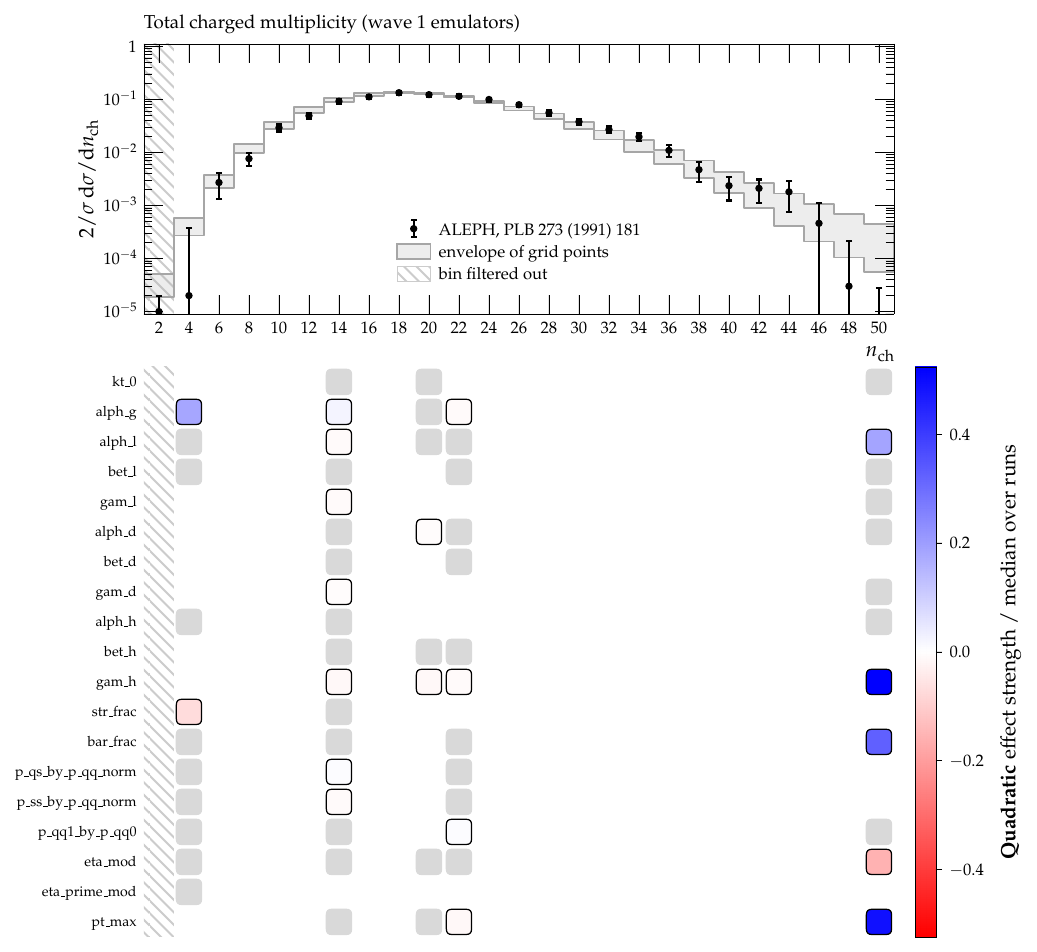}
    \caption{Active variables of the wave-1 emulators for thrust minor from DELPHI~\cite{DELPHI:1996sen} (left) and charged-particle multiplicity from ALEPH~\cite{ALEPH:1991ldi} (right). The upper panels compare the data with the envelope of the wave-1 runs; hatched bins are filtered before the PVA selection. In the lower panels, the cells mark the active variables (rows) of each emulated bin (columns). Their colour gives the linear (left) or quadratic (right) effect strength, divided by the median prediction of the bin over the training runs. Grey cells mark active variables without a linear (left) or squared (right) term.}
    \label{fig:lep-active-variables}
\end{figure}

Figure~\ref{fig:lep-active-variables} shows which parameters enter the wave-1 emulators for these two distributions. Hatched bins in the upper panels are removed by the filters described above, before the PVA is applied. In the lower panels, each populated column corresponds to an emulated bin, and the marked rows indicate its active variables. The cells show the effect of a parameter on the regression surface, with all other parameters at the centre of the range covered by the emulator. For thrust minor, we show the linear effect strength, defined as half the change of the surface when the parameter is varied across this range. For the charged-particle multiplicity, we show the quadratic effect strength, which measures the curvature of the surface: it is the amount by which the average of the surface at the two ends of the range exceeds its value at the centre. To compare bins with very different values, the colour scale gives their sign and strength divided by the median prediction of the bin over the training runs. For instance, for the thrust minor at small $m$ (third bin), $p_{T,\max}$ has by far the largest linear effect, followed by $\alpha_\ell$, $k_{T,0}$ and $f_b$ (\texttt{bar\_frac}).

\begin{figure}
    \centering
    \includegraphics[width=0.8\linewidth]{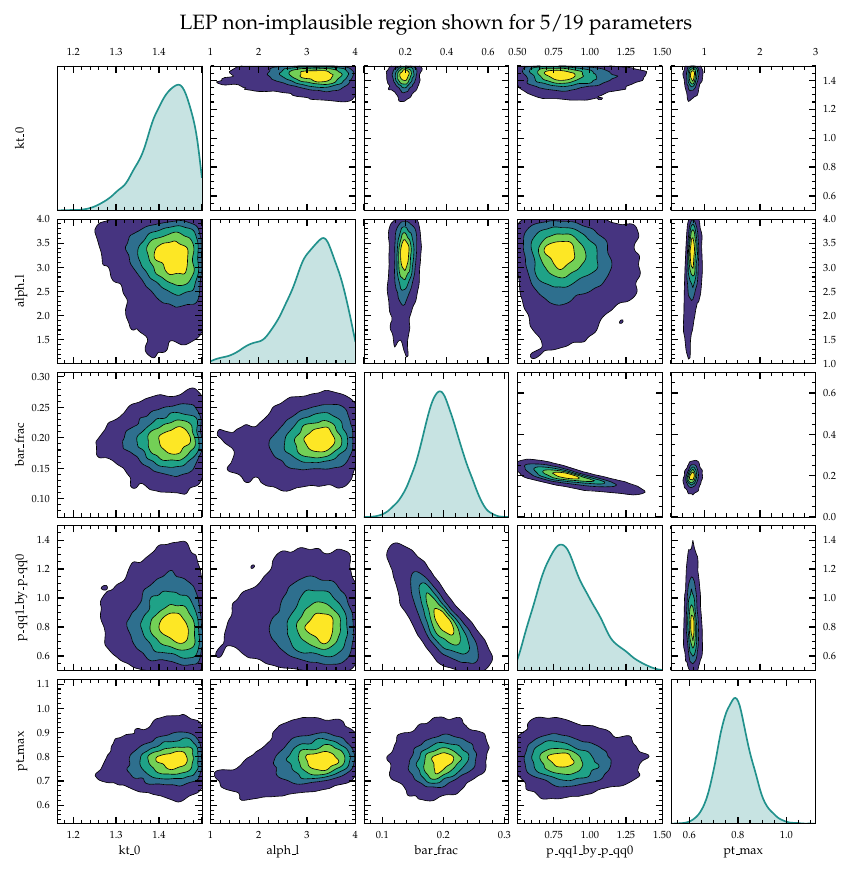}
    \caption{Non-implausible region of the LEP calibration after three waves of HM, shown as the density of $10^4$ points proposed with the emulators of waves~0 to~2, and displayed for 5 out of 19 parameters. Above the diagonal, the panels span the initial parameter ranges, while below the diagonal they zoom into the range covered by the sample. The diagonal shows the one-dimensional projection of the density over the same reduced range. In each two-dimensional panel, the density is normalised to its maximum and shown in five bands of equal width between 5\% and 100\% of the maximum; below 5\% of the maximum, nothing is drawn.}
    \label{fig:lep_non_implausible_region_5_of_19}
\end{figure}

The final allowed parameter region can be visualised by sampling points with the emulators of all three waves and displaying their density. Figure~\ref{fig:lep_non_implausible_region_5_of_19} shows this for $10^4$ points and 5 of the 19 parameters. Compared with their initial ranges, several parameters are tightly constrained by the LEP data.

\begin{figure}
    \centering
    \includegraphics[width=1.0\linewidth]{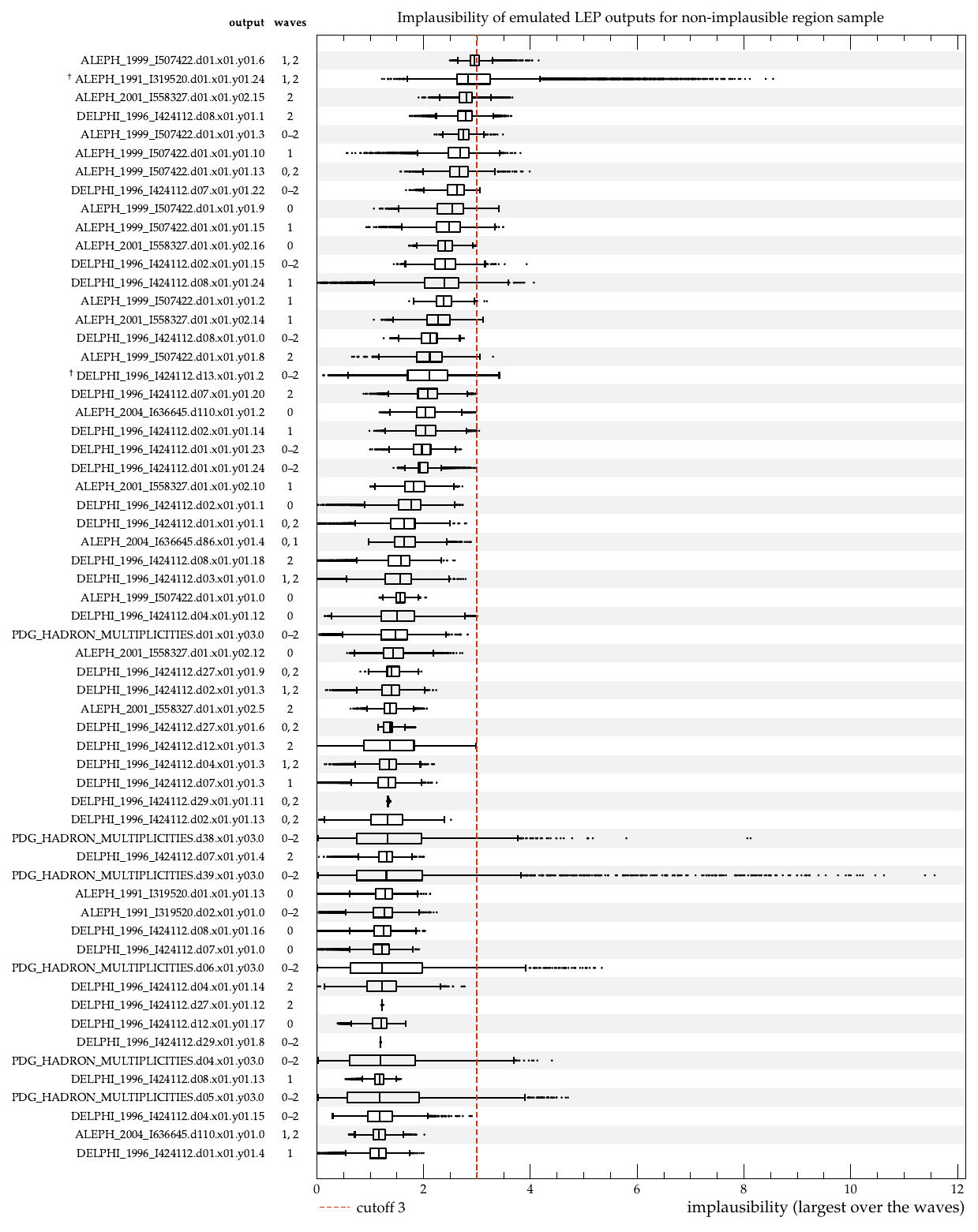}
    \caption{Distribution of the bin-wise implausibility over the $10^4$ non-implausible points of Fig.~\ref{fig:lep_non_implausible_region_5_of_19}, for the 60 emulated LEP bins with the largest median implausibility. For bins emulated in several waves (listed next to each bin) the largest implausibility across the waves is used. The bins marked with $^\dagger$ belong to the observables shown in Figures~\ref{fig:lep-observables} and~\ref{fig:lep-active-variables}.}
    \label{fig:lep_implausibility_top_60}
\end{figure}

The same set of points also yields the distribution of the implausibility of each emulated bin, shown in Fig.~\ref{fig:lep_implausibility_top_60} for the 60 bins with the largest median implausibility. Bins towards the top stay close to the cutoff throughout the non-implausible region or exceed it for some of the points, whereas bins towards the bottom are compatible with the data everywhere in the region. Since $I_{2M}$ is defined as the second-largest bin-wise implausibility, at most one bin may exceed the cutoff at any given parameter point. Many bins play this role: 24 of the 171 emulated bins, from 14 observables, exceed the cutoff for at least one of the $10^4$ points, as visible in the figure. The remaining discriminating power is therefore not concentrated in a few measurements, but shared by many bins that jointly delimit the non-implausible region.

\section{Constraining cluster hadronisation with HERA data}\label{sec:HMforHERA}

In this section, we extend the application of HM to the calibration of the \Ahadic cluster model to DIS data from HERA experiments. To accomplish this, we increased the number of HERA measurements available in the \Rivet analysis package, by migrating additional ones from the \hztool library~\cite{Bromley:1995np,Waugh:2006ip,HZTool}. After introducing our calculational setup used to simulate neutral-current DIS and illustrating the sensitivity of HERA data to hadronisation-model parameters, we perform a dedicated HM of \Ahadic based on a wide range of HERA data.

\subsection{Hadronic final-state measurements at HERA}

The H1 and ZEUS experiments at HERA have performed an extensive programme of measurements of hadronic final states in DIS. While many of these measurements were motivated by studies of proton structure and perturbative QCD, they also provide valuable information on the dynamics of hadronisation. Of particular relevance to the present study are event shapes and energy-flow observables, measurements of jet structure, and inclusive and identified-particle spectra and multiplicities.

\begingroup
\sloppy
A substantial number of these measurements were originally implemented in the \hztool library~\cite{Bromley:1995np,Waugh:2006ip,HZTool}, a predecessor of the \Rivet analysis framework~\cite{Bierlich:2024vqo}. Although several HERA analyses have subsequently been made available in \Rivet, many of the original implementations have remained accessible only through \hztool. As part of this work, we have migrated in total 14 additional analyses to \Rivet, making them directly accessible to contemporary event generators and analysis workflows.
\par
\endgroup
These legacy measurements are complemented by recent reanalyses of preserved HERA data, exploiting advances in analysis techniques~\cite{H1:2024mox} and the development of new observables~\cite{H1:2024pvu,H1:2024aze,H1:2024nde}. In particular, we consider measurements of Soft-Drop~\cite{Larkoski:2014wba} groomed hadronic final states~\cite{H1:2024pvu} and of the 1-jettiness event shape~\cite{H1:2024aze}.

The measurements used in the calibration are summarised in Tab.~\ref{tab:hera-analysis}, distinguishing between analyses previously available in \Rivet, those migrated from \hztool as part of this work, and recent measurements based on preserved HERA data. Eight of the 14 migrated analyses enter the calibration; the remaining six are listed in Table~\ref{tab:hera-analysis-additional}.

The ability to exploit these measurements decades after data
taking illustrates the importance of preserving both
experimental results in machine-readable form and the
corresponding particle-level analysis definitions. Indeed,
a number of potentially relevant HERA measurements could
not be included in the present study owing to the absence
of numerical results on \textsc{HEPData}~\cite{Maguire:2017ypu,
HepData} or insufficient information to reproduce the
published analysis.

\begin{table}[ht!]
      \centering
      \begin{tabular}{lcl}\toprule
        \Rivet tag & Ref. & Observables \\\midrule
         \texttt{H1\_1995\_I394793}    & \cite{H1:1995cqf}      & Breit-frame fragmentation, charged mult.\ vs $Q^2$, $x_p$ \\
        \texttt{H1\_1996\_I422230}    & \cite{H1:1996ovs}      & Charged-particle multiplicity distributions \& moments \\
        \texttt{H1\_1996\_I424463}    & \cite{H1:1996muf}      & Charged-particle transverse-momentum spectra \\
        \texttt{H1\_1997\_I445116}    & \cite{H1:1997mpq}      & Breit-frame fragmentation function (peak \& width) \\
        \texttt{H1\_2000\_I503947}    & \cite{H1:1999dbb}      & Transverse energy flow in DIS\\
        \texttt{H1\_2006\_I699835}    & \cite{H1:2005zsk}      & Event shapes (thrust, broadening, jet mass, $C$-param.) \\
        \texttt{H1\_1996\_I421030*}    & \cite{H1:1996kfw}      & Strange-hadron ($K^0$, $\Lambda$) production \\
        \texttt{H1\_1997\_I443753*}    & \cite{H1:1997hbl}      & Event-shape variables (thrust, broadening, jet mass) \\
        \texttt{H1\_1999\_I473521*}    & \cite{H1:1998qoz}      & $(2{+}1)$-jet event rate $R_{2+1}$ \\
       \texttt{H1\_1999\_I482053*}    & \cite{H1:1998rpm}      & Internal jet structure (jet shapes, subjet mult.) \\
       \texttt{H1\_2004\_I642523*}    & \cite{H1:2004nvb}      & Low $Q^2$ dijet production \\
        \texttt{H1\_2005\_I690939*}    & \cite{H1:2005cox}      & Forward jet production in DIS \\
         \texttt{ZEUS\_1996\_I402646*}  & \cite{ZEUS:1995acw}    & Inclusive charged particle distribution in DIS \\
        \texttt{ZEUS\_1999\_I468803*}  & \cite{ZEUS:1998fts}    & Jet shapes in high-$Q^2$ DIS \\ 
        \texttt{H1\_2024\_I2769135$^\dagger$} &  \cite{H1:2024pvu}               & Soft-Drop groomed 1-jettiness and invariant mass \\
        \texttt{H1\_2024\_I2769150$^\dagger$}                & \cite{H1:2024aze}                & 1-jettiness event shape in DIS \\  \bottomrule
      \end{tabular}
      \caption{HERA data used in the calibration. The analyses marked with an asterisk have been ported from \hztool to \Rivet as part of this work (six further ported analyses, not used in the calibration, are listed in Table~\ref{tab:hera-analysis-additional}). For those marked with a $\dagger$ we used preliminary versions provided by the H1 experiment, which will be made available on \textsc{HEPData} and in \Rivet soon.}
      \label{tab:hera-analysis}
\end{table}

In total, we use 1893 target bins in 220 observables from \HERA, see Tab.~\ref{tab:tune-observables-hera} for details.

\subsection{Simulation of deep-inelastic scattering}

To extract corresponding constraints, we consider neutral-current lepton--proton DIS at HERA, using beam energies of $E_e=27.6\,\UGeV$ and $E_p=820\,\UGeV$, requiring a virtuality of $Q^2>10\,\UGeV^2$.
For the new H1 analyses of (groomed) 1-jettiness and invariant mass, especially used to constrain beam fragmentation, we also simulate events with a proton-beam energy of $E_p=920\,\UGeV$. We simulate the hard processes 
\begin{equation}
 e^+p\to e^++1,2\,j\,@\,\text{NLO}+3\,j\,@\,\text{LO}   
\end{equation}
matched and merged with \Sherpa's dipole shower. The merging scale is dynamically set to $Q_\text{cut}=\bar{Q}_\text{cut}/\sqrt{1+\bar{Q}^2_\text{cut}/Q^2}$ with
$\bar{Q}_\text{cut}=5\,\UGeV$. We use the NNLO \texttt{PDF4LHC21\_40\_pdfas} parton density functions~\cite{PDF4LHCWorkingGroup:2022cjn}, accessed through the \LHAPDF package~\cite{Buckley:2014ana}. For the strong coupling we consistently use $\alpha_s(m^2_Z)=0.118$ in the matrix elements and parton showers. The factorisation, renormalisation, and resummation scales are set to the core-process scale, obtained by clustering the final state back to a $2\to2$ configuration~\cite{Hoeche:2009rj}. 

\begin{figure}
    \centering
    \includegraphics[width=0.75\linewidth]{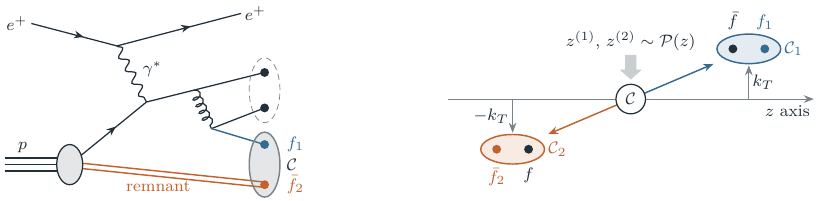}
    \caption{Illustration of the beam-remnant fragmentation of \Ahadic. The left-hand side provides a sketch of the initial formation of a remnant cluster ${\cal{C}}$. The right-hand figure illustrates its subsequent two-body decay ${\cal{C}}\to {\cal{C}}_1+{\cal{C}}_2$ in its rest frame.}
    \label{fig:beam-frag}
\end{figure}

Compared to the final state at LEP, the simulation of hadrons emerging from DIS events requires modelling the fragmentation of
the hadronic beam remnant, left behind after the extraction of the struck quark, i.e.\ after the termination of 
its initial-state shower evolution. 
In the \Ahadic cluster model, this introduces three additional parameters, $\alpha_B$, $\beta_B$, and $\gamma_B$, cf.\ Tab.~\ref{tab:beam-frag-params}, which enter Eq.~\eqref{eq:zdist} for beam-remnant (di)quarks.
Since the flavours produced in the fission of such clusters are also treated as beam-remnant constituents, these parameters steer the entire chain of cluster fissions emerging from the remnant, as illustrated in Fig.~\ref{fig:beam-frag}.
The transverse momenta in these fissions, however, are governed by the common parameters $k_{T,0}$ and $p_{T,\max}$, such that the effects of the beam-remnant fragmentation parameters are intrinsically coupled to those of parameters already accessible in electron--positron annihilation.
A preliminary tune of the beam-fragmentation parameters to a selection of HERA data has been presented in Ref.~\cite{Knobbe:2023ehi}.
However, here we explore the full 22-dimensional parameter space simultaneously, in a calibration to a substantially extended set of DIS data.

\subsection{Sensitivity to hadronisation-model parameters}

While the three beam-remnant fragmentation parameters are inaccessible to measurements at LEP, hadronic final states in DIS are potentially sensitive to all 22 parameters considered in this study. Previous calibrations of \Ahadic to HERA data have focussed on determining the values of $\alpha_B$, $\beta_B$ and $\gamma_B$, keeping the remaining hadronisation parameters fixed~\cite{Knobbe:2023ehi}.

However, DIS event-shape observables such as 1-jettiness and broadening are also expected to probe parameters governing cluster-fission kinematics, including $p_{T,\max}$ and $k_{T,0}$. Similarly, measurements of hadron multiplicities and fragmentation functions provide sensitivity to the parameters determining flavour selection.

\begin{figure}
    \centering
    \includegraphics[width=0.49\linewidth]{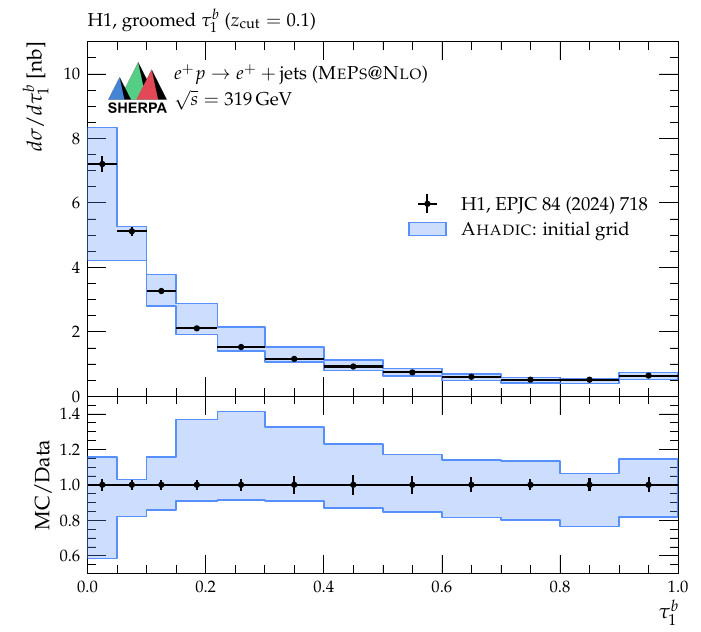}\hfill
    \includegraphics[width=0.49\linewidth]{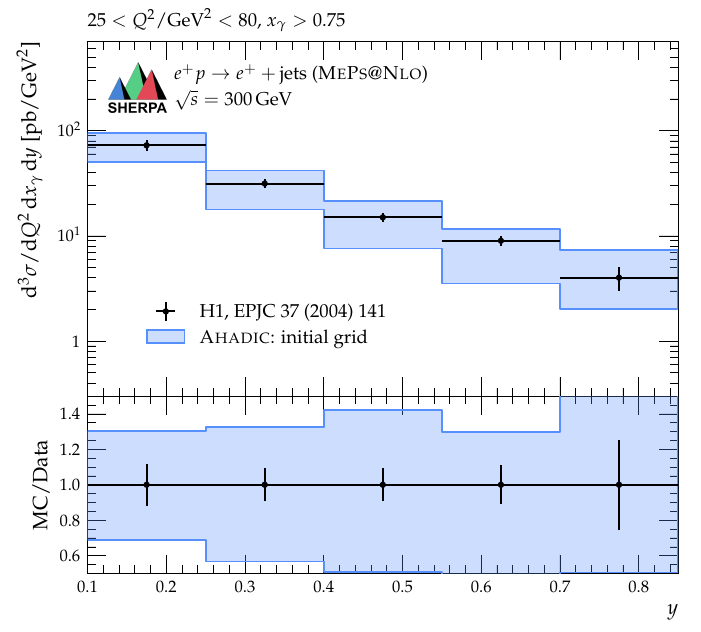}
    \caption{Spread of predictions for the 1-jettiness event shape (left) and the dijet cross section as a function of the inelasticity $y$ (right) obtained with \Ahadic when considering 1500 random samples from the full 22-dimensional parameter space. For comparison, corresponding measurement results from the H1 experiment are shown~\cite{H1:2024aze,H1:2004nvb}.}
    \label{fig:hera-sensitivity}
\end{figure}

To give a first indication of the potential of HERA data to constrain parameters of \Ahadic, we show in Fig.~\ref{fig:hera-sensitivity} the envelope of predictions obtained for 1500 random samples from the entire 22-dimensional parameter space, cf.\ Tabs.~\ref{tab:hadronisation-params} and \ref{tab:beam-frag-params} for the considered ranges of individual parameters. For the shown 1-jettiness distribution (left), and the (triple-differential) dijet cross section as a function of the inelasticity $y$ (right), the observed spread of the predictions from \Ahadic significantly exceeds the uncertainties on the experimental data~\cite{H1:2024aze,H1:2004nvb}. Examples of the explicit sensitivity of DIS observables to specific parameters are presented in Fig.~\ref{fig:hera-active-variables}, to be discussed in the next section. 

Of particular interest is whether such sensitivity persists when restricting the 19 shared parameters to the non-implausible region obtained from the LEP calibration. In this case, HERA measurements may provide complementary constraints on the modelling of final-state fragmentation.

This motivates an independent calibration to HERA data in which we simultaneously vary all 19 parameters collated in Tab.~\ref{tab:hadronisation-params} and the three beam-remnant fragmentation parameters listed in Tab.~\ref{tab:beam-frag-params}.

\subsection{History Matching using HERA data}

As a starting point, we consider the aforementioned grid of 1500 points from the 22-dimensional parameter box. Further waves use 800 points each, and we consider up to three full waves. In principle, we follow the procedure of the LEP calibration described in Sec.~\ref{subsec:hmer}: half of each wave's points are held out for validation, the same filters are applied to the bins, and points with $I_{2M}(\boldsymbol{x})>3$ are ruled out. In three respects, however, the HERA calibration differs from the LEP one. First, for LEP we generated $10^6$ events per parameter point in every wave. For HERA, we noticed that, as the non-implausible region shrinks, a higher statistical precision is needed to differentiate the effects of the parameters from statistical fluctuations. We therefore increased the number of events from $10^6$ for the initial grid (wave~0) to $2\cdot 10^6$ for wave~1 and $5\cdot 10^6$ for further waves. Second, we adapt the selection of the bins to emulate. With 1948 target bins in 224 observables, HERA provides more than four times as many targets as LEP. Many of these observables measure the same distribution in different kinematic regions, e.g.\ 1-jettiness in 26 regions of $Q^2$ and $y$~\cite{H1:2024aze}. Instead of applying the PVA to each observable, we group similar observables of an analysis together and let the PVA select from each group (as for LEP, the smallest number of bins that explain 95\% of the variance, but at most five). In this way, bins that vary together across the runs are represented by a few emulators, even if they belong to different observables. With 21 groups for the 16 analyses, we obtain 103, 101 and 102 emulators in waves~0, 1 and~2, respectively, i.e.\ about as many as for LEP, despite the much larger number of targets. Third, we increase the model discrepancy in Eq.~\eqref{eq:implausibility} from 3\% of the measured value for LEP to 5\% for HERA, to account for further modelling uncertainties that are absent in $e^+e^-$ annihilation, such as those of the parton distribution functions.

\begin{figure}
    \centering
    \hspace*{\fill}
    \includegraphics[height=0.75\linewidth]{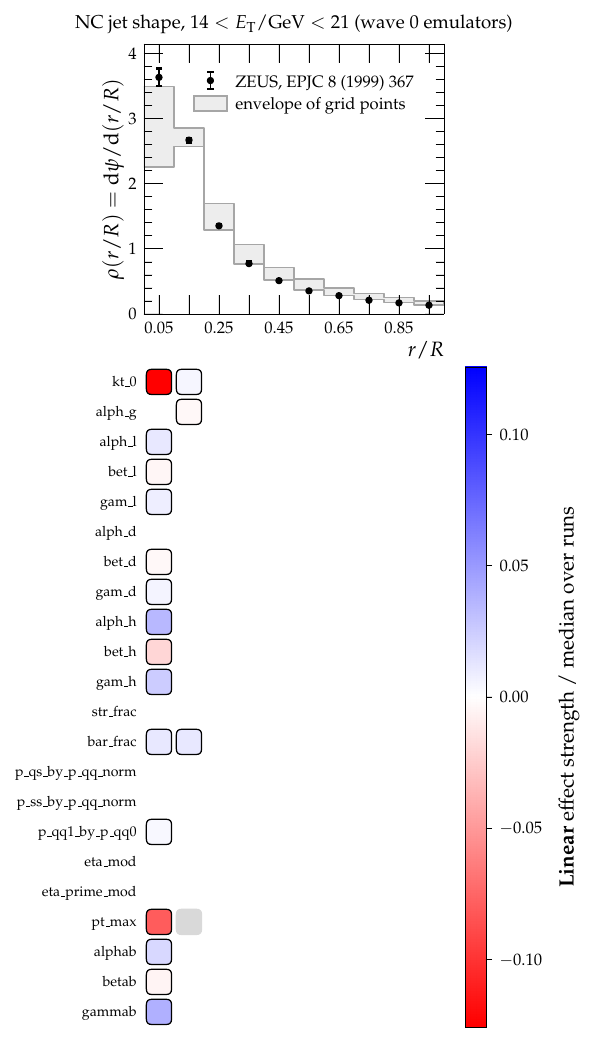}
    \hfill
    \includegraphics[height=0.75\linewidth]{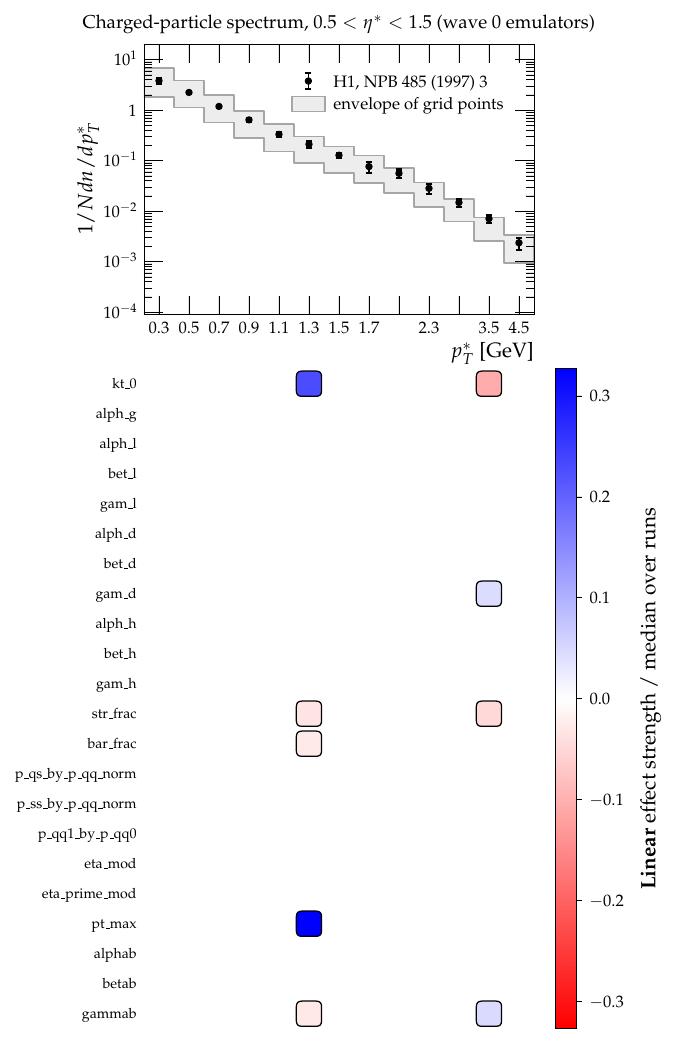}
    \hspace*{\fill}
    \caption{Sensitivity of two representative HERA observables to \Ahadic parameter variations, namely a jet-shape distribution as measured by ZEUS~\cite{ZEUS:1998fts} (left) and a charged-particle momentum spectrum from H1~\cite{H1:1996muf} (right). The upper panels show the spread in the predictions for the 1500 members of the initial wave. The lower panels indicate the linear effect strength for the active variables of the trained emulators.}
    \label{fig:hera-active-variables}
\end{figure}

In Fig.~\ref{fig:hera-active-variables} we show exemplary results for the PVA and active-variable analysis for two HERA observables, namely a differential jet-shape distribution (left) and the transverse momentum of charged particles (right). In the upper panels, similar to Fig.~\ref{fig:hera-sensitivity}, the grey band represents the spread of the predictions obtained for the 1500 wave-0 grid points. For illustration, here we also overlay corresponding data from the ZEUS~\cite{ZEUS:1998fts} and the H1~\cite{H1:1996muf} experiments, respectively.
For both observables, the PVA of \hmer selected two bins for which Bayes linear emulators are trained. For these emulators, the list of active variables and their linear effect strength, indicated as a heatmap, are shown in the lower panels. For the jet-shape variable, the first two bins are selected, probing the inner core of the jet. For the first bin, 15 variables are active. In particular, variations in $k_{T,0}$, $p_{T,\text{max}}$, as well as $\gamma_B$ show a significant impact, i.e.\ parameters that control the patterns of cluster splittings. For the second bin, only four variables are active, in particular the baryon-fraction parameter $f_b$ (\texttt{bar\_frac}) exhibits a linear effect, while $p_{T,\text{max}}$ only enters the emulator of this bin through a quadratic term (cell coloured grey). For the two bins selected from the charged-particle transverse-momentum distribution, only 5 and 4 variables are active, respectively. However, while again $k_{T,0}$ and $p_{T,\text{max}}$ are most influential, the parameters that affect the production  of baryons and strange-flavour hadrons have an impact as well.

\begin{figure}
    \centering
    \includegraphics[width=0.49\linewidth]{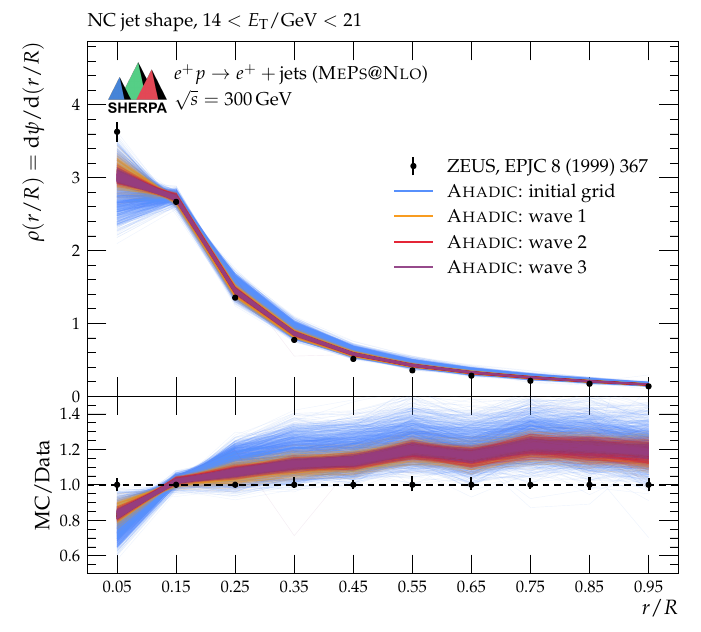}\hfill
    \includegraphics[width=0.49\linewidth]{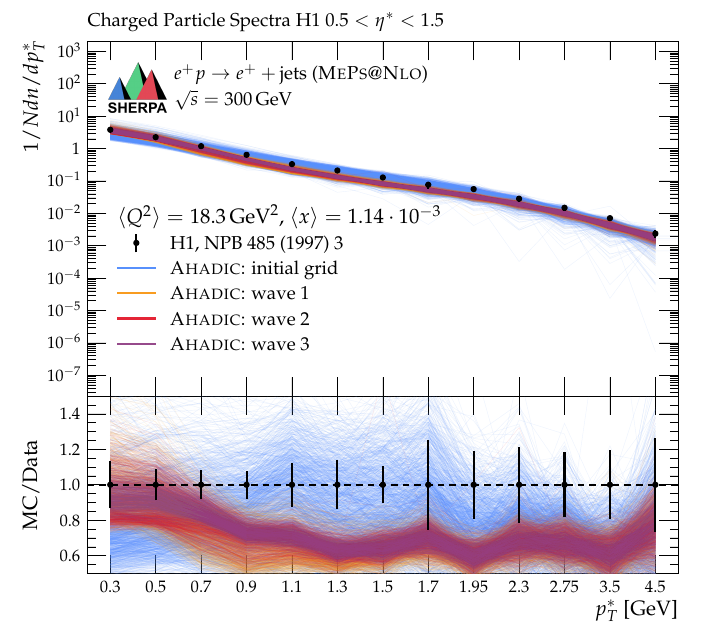}
    \caption{Jet shape for $14<E_T/\UGeV<21$ from ZEUS~\cite{ZEUS:1998fts} (left) and charged-particle transverse-momentum spectrum for $0.5<\eta^*<1.5$ from H1~\cite{H1:1996muf} (right), compared with the \Sherpa predictions of waves~0 to~3.}
    \label{fig:hera-observables}
\end{figure}

For the two considered observables, Fig.~\ref{fig:hera-observables} illustrates how the spread of the predictions shrinks with the progression through the waves of the calibration process. In particular, from wave~0 to wave~1 the reduction is very significant. Part of this effect originates from the first bin of the jet-shape variable, which, as seen in Fig.~\ref{fig:hera-active-variables}, strongly constrains the kinematic variables responsible for the fragmentation of the leading quark. Overall, the members of the final wave provide a satisfactory description of the data. For the jet shape, some tension remains in the first bin and in the tail of the distribution, while in the region $p^*_T\approx 0.9$--$3.5\,\UGeV$ of the momentum distribution the later waves are consistently below the data.   

\begin{figure}
    \centering
    \includegraphics[width=\linewidth]{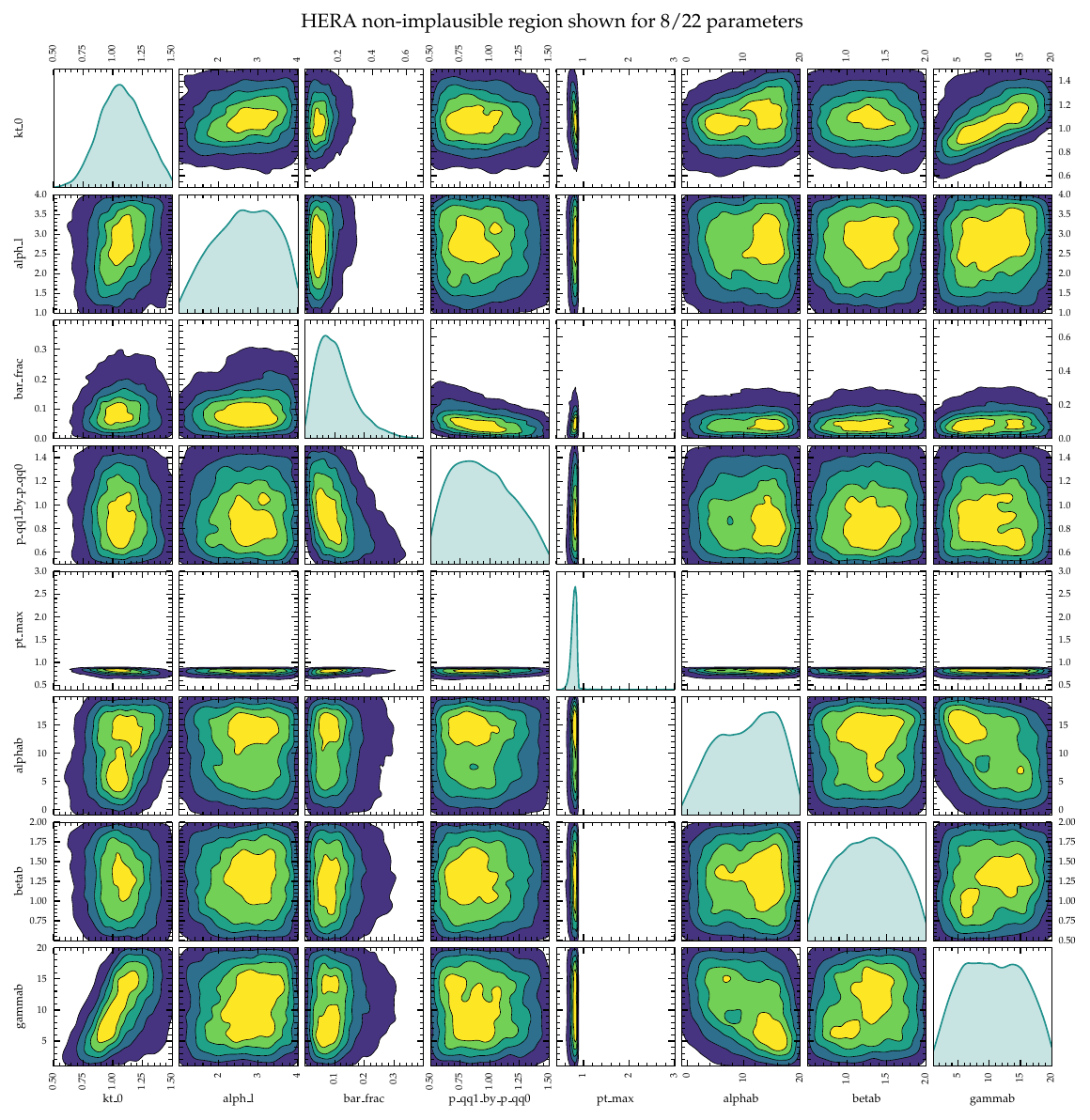}
    \caption{Non-implausible region of the HERA calibration after three waves of HM, shown as the density of $10^4$ points proposed with the emulators of waves~0 to~2 and projected onto 8 of the 22 parameters. Panels and densities are shown as in Fig.~\ref{fig:lep_non_implausible_region_5_of_19}.}
    \label{fig:hera-region}
\end{figure}

The calibrated non-implausibility plots (as 2D projections) for the most significant parameters are shown in Fig.~\ref{fig:hera-region}. The parameters $p_{T,\max}$ and $f_b$ are strongly constrained, while some other parameters, including the beam-fragmentation parameters, are constrained more modestly. The reduced non-implausible fraction in the parameter space in the first wave is approximately $10^{-1}$ compared to $10^{-3}$ in the \LEP calibration.
After all waves, the total fraction compared to the original box is of order 
$10^{-3}$ compared to $10^{-7}$ in the \LEP scenario. 
A detailed comparison of the limits set by \HERA with those of \LEP will be presented in Sec.~\ref{sec:HMcombined}. We note here that the smaller reduction of the non-implausible region is primarily due to the larger experimental uncertainties of the \HERA analyses, which enter the denominator of Eq.~\eqref{eq:implausibility}.

\section{Combining LEP and HERA constraints}
\label{sec:HMcombined}

Having independently calibrated the \Ahadic model to LEP and HERA data in Secs.~\ref{sec:HMforLEP} and~\ref{sec:HMforHERA}, we now investigate to what extent the resulting constraints are mutually compatible and complementary. In particular, we are interested in whether DIS measurements provide additional constraints on the 19 hadronisation parameters accessible at LEP and how these translate into predictions for hadronic final states in both collision systems. We subsequently investigate the implications of the combined calibration for predictions at the future \EIC.

\subsection{Sampling from the overlap region}

We denote the 19 cluster-fragmentation parameters common to both calibrations by $\boldsymbol{x}$ and the three additional beam-remnant fragmentation parameters by $\boldsymbol{b}=(\alpha_B,\beta_B,\gamma_B)$. The non-implausible region of the combined calibration is then defined by
\begin{equation}
  \mathcal{P}_{\mathrm{LEP}\cap\mathrm{HERA}}
  =
  \left\{(\boldsymbol{x},\boldsymbol{b})\,\middle|\,
  I_{2M}^{\mathrm{LEP}}(\boldsymbol{x}) < 3
  \;\land\;
  I_{2M}^{\mathrm{HERA}}(\boldsymbol{x},\boldsymbol{b}) < 3
  \right\}\,,
  \label{eq:overlap}
\end{equation}
where both implausibilities are evaluated using the emulators of all three waves of the respective calibrations.
In principle, the overlap could be sampled by evaluating the LEP emulators at the corresponding 19-dimensional projections of points drawn from the HERA calibration. However, the non-implausible region identified by LEP occupies less than $10^{-7}$ of the initial parameter-space volume, several orders of magnitude less than the corresponding fraction for HERA. Indeed, none of the $10^4$ HERA points shown in Fig.~\ref{fig:hera-region} satisfies the LEP constraints.

We therefore proceed in the opposite direction, starting from the 800 points of the LEP wave-3 sample. For each point, we keep $\boldsymbol{x}$ fixed and sample $\boldsymbol{b}$ from the beam-remnant parameter triplets of the $10^4$ non-implausible HERA points. Sampling complete triplets preserves the correlations among the three beam-remnant parameters present in the HERA sample and improves the sampling efficiency.

Each resulting 22-dimensional parameter point is evaluated using the HERA emulators. We retain the first assignment of $\boldsymbol{b}$ satisfying Eq.~\eqref{eq:overlap} and otherwise continue sampling for the same $\boldsymbol{x}$, with up to $10^4$ draws per LEP point.\footnote{All compatible assignments were found within the first $5\cdot 10^3$ draws, and the subsequent draws did not yield a compatible assignment for any further LEP point, such that we did not continue the search beyond $10^4$ draws.} This procedure yields compatible beam-remnant assignments for 106 of the 800 LEP points (13\%), which constitute our \emph{wave-3 overlap sample}. Repeating this procedure for the larger sample of $10^4$ non-implausible LEP points shown in Fig.~\ref{fig:lep_non_implausible_region_5_of_19} yields 1276 compatible points, corresponding to a consistent survival fraction of approximately 13\%.

The existence of a common non-implausible region demonstrates that the LEP and HERA measurements admit a common parameterisation of \Ahadic within the adopted uncertainty and exclusion criteria. At the same time, the relatively small fraction of LEP points for which a compatible beam-remnant assignment is found indicates that DIS measurements provide additional constraints on the shared fragmentation parameters. We emphasise that this fraction characterises the survival probability of the sampled LEP points under the above procedure and does not directly measure the volume of the overlap in the full 22-dimensional parameter space.

\begin{figure}
    \centering
    \includegraphics[width=\linewidth]{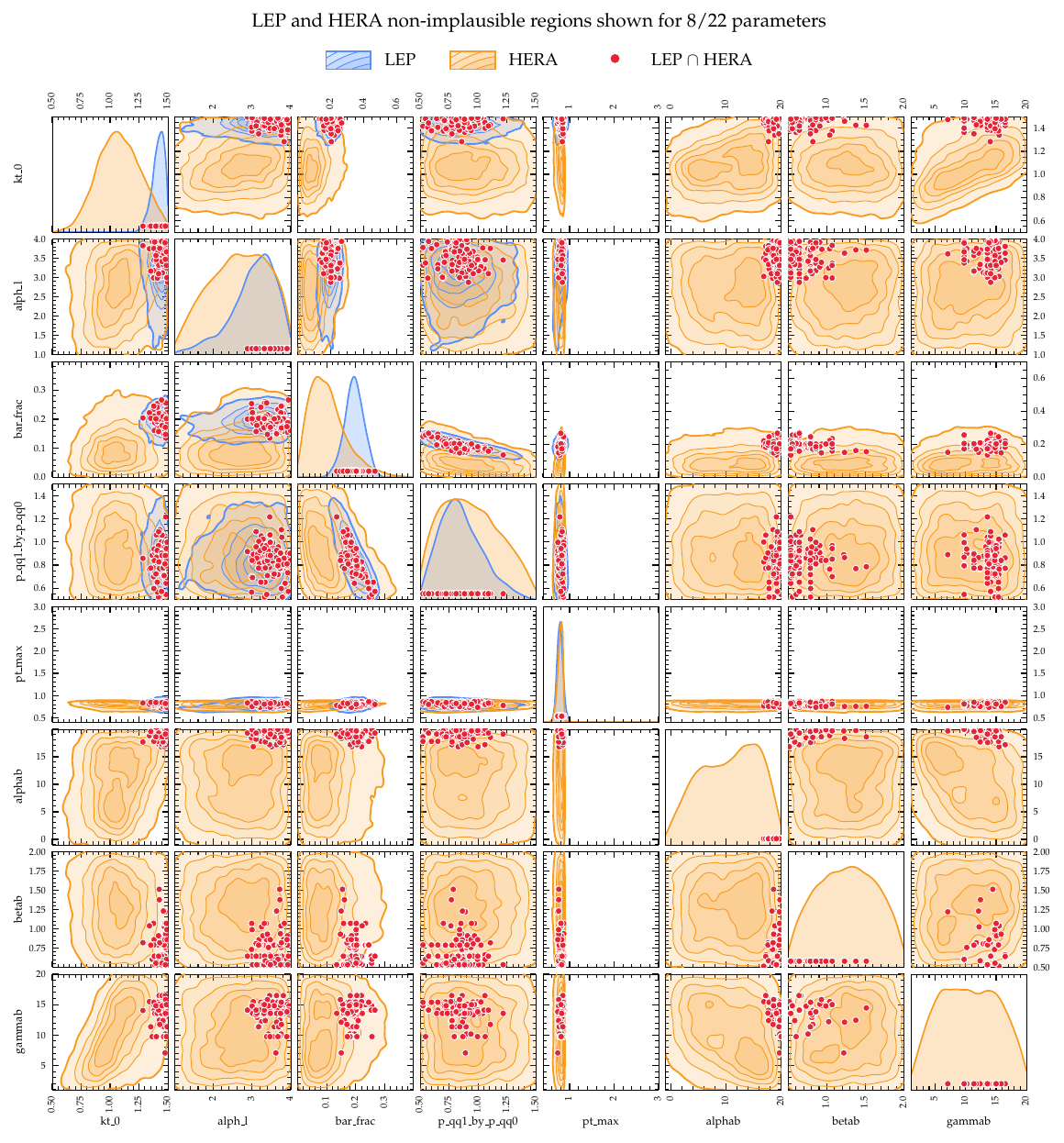}
    \caption{Non-implausible regions of the LEP (blue) and HERA (orange) calibrations after three waves of HM, shown as the density of the $10^4$ points of Figures~\ref{fig:lep_non_implausible_region_5_of_19} and~\ref{fig:hera-region} projected onto 8 of the 22 parameters, together with the 106 points of the wave-3 overlap sample (red). Panels and densities are shown as in Fig.~\ref{fig:lep_non_implausible_region_5_of_19}, with the density of each region normalised separately and the reduced ranges covering both regions. Figure~\ref{fig:overlap-region-full} in App.~\ref{app:additional-material} shows the regions for all 22 parameters.}
    \label{fig:hera-overlap-region}
\end{figure}

As illustrated in Fig.~\ref{fig:hera-overlap-region}, the combined calibration favours larger values of $\alpha_\ell$ and $k_{T,0}$ and restricts $p_{T,\max}$ to a considerably narrower interval. Among the beam-remnant parameters, $\alpha_B$ exhibits a preference for values close to the upper boundary of its initial range.

\begin{figure}
    \centering
    \includegraphics[width=\linewidth]{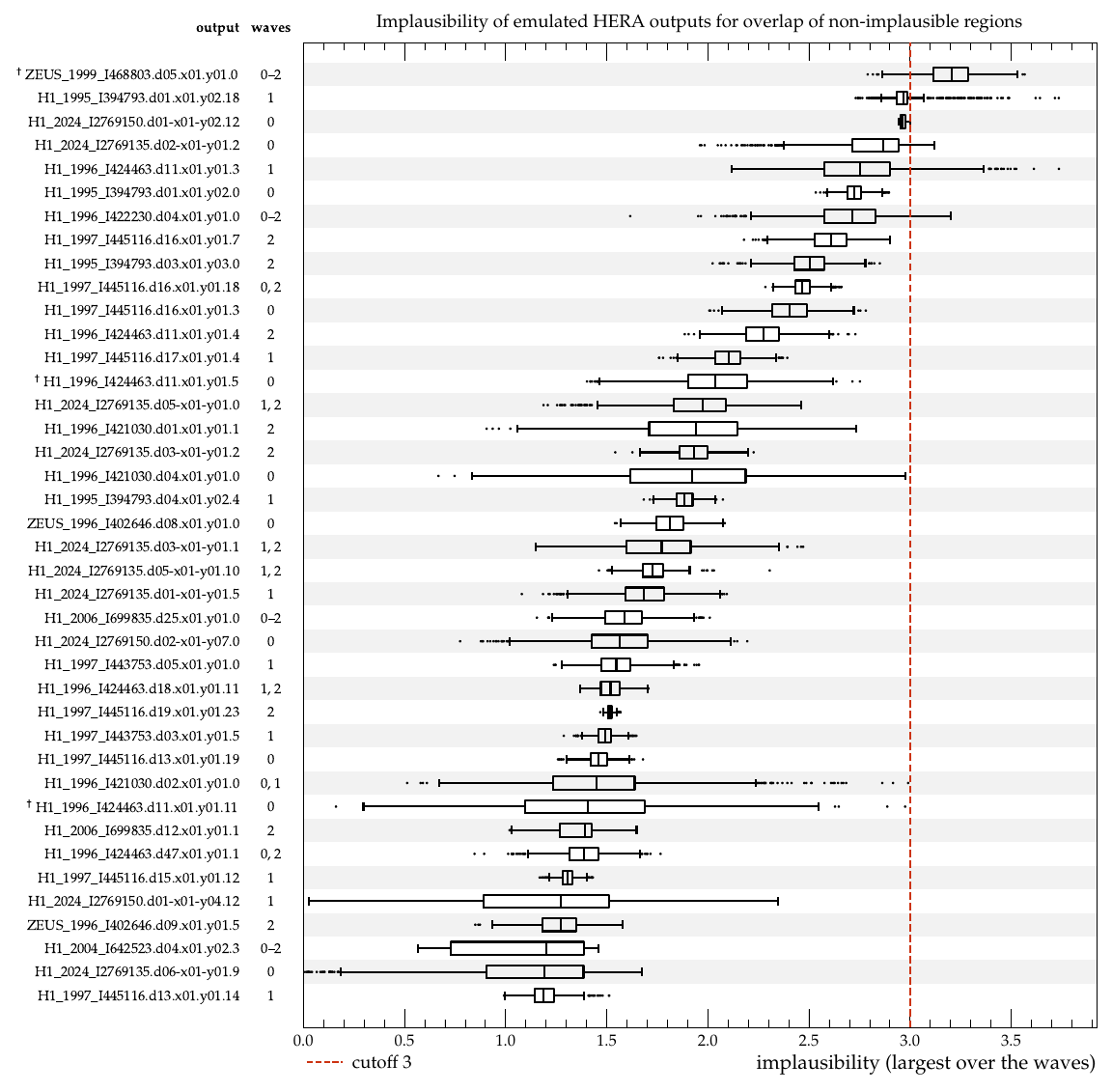}
    \caption{Bin-wise HERA implausibility across the 1276 overlap points obtained from the $10^4$ LEP points, for the 40 bins with the largest median implausibility, following the conventions of Fig.~\ref{fig:lep_implausibility_top_60}. The bins marked with $^\dagger$ belong to the observables shown in Figures~\ref{fig:hera-active-variables} and~\ref{fig:hera-observables}.}
    \label{fig:hera-overlap-implausibility}
\end{figure}

To investigate which HERA measurements are most difficult to accommodate within the combined calibration, Fig.~\ref{fig:hera-overlap-implausibility} shows the distribution of the bin-wise HERA implausibilities evaluated over the larger sample of 1276 overlap points.

Of the 212 emulated HERA bins, nine exhibit a median implausibility above 2.5. These span seven measurements including the ZEUS jet shape~\cite{ZEUS:1998fts} and H1 measurements of quark fragmentation~\cite{H1:1995cqf}, 1-jettiness~\cite{H1:2024aze}, groomed event shapes~\cite{H1:2024pvu}, and charged-particle spectra~\cite{H1:1996muf,H1:1997mpq} and multiplicities~\cite{H1:1996ovs}.

A particularly pronounced tension is observed in the innermost radial bin of the ZEUS jet-shape measurement for $14<E_T/\UGeV<21$, for which the implausibility exceeds three for 87\% of the overlap points. For these points, the $I_{2M}$ criterion requires all remaining HERA bins to individually satisfy the implausibility threshold. 

\subsection{Impact on LEP and HERA predictions}

The reduction in the volume of non-implausible parameter space does not necessarily translate into a corresponding reduction in the spread of observable predictions. The latter depends on the sensitivity of each observable to the parameter combinations constrained by the additional measurements.

To quantify this effect, we compare predictions obtained from three samples of \Sherpa runs:
\begin{itemize}
  \item \textbf{LEP:} the 800 LEP wave-3 points, supplemented for DIS predictions by the default beam-remnant parameters $(\alpha_B,\beta_B,\gamma_B)=(14.2, 1.6, 8.1)$ determined in Ref.~\cite{Knobbe:2023ehi};
  \item \textbf{HERA:} the 800 HERA wave-3 points;
  \item \textbf{LEP\,$\cap$\,HERA:} the 106 points of the wave-3 overlap sample.
\end{itemize}

\begin{figure}
    \centering
    \includegraphics[width=0.49\linewidth]{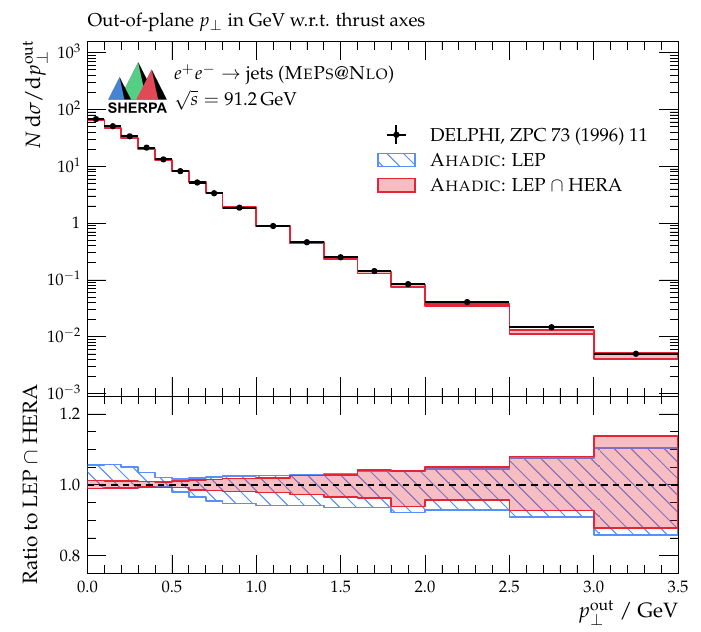}\hfill
    \includegraphics[width=0.49\linewidth]{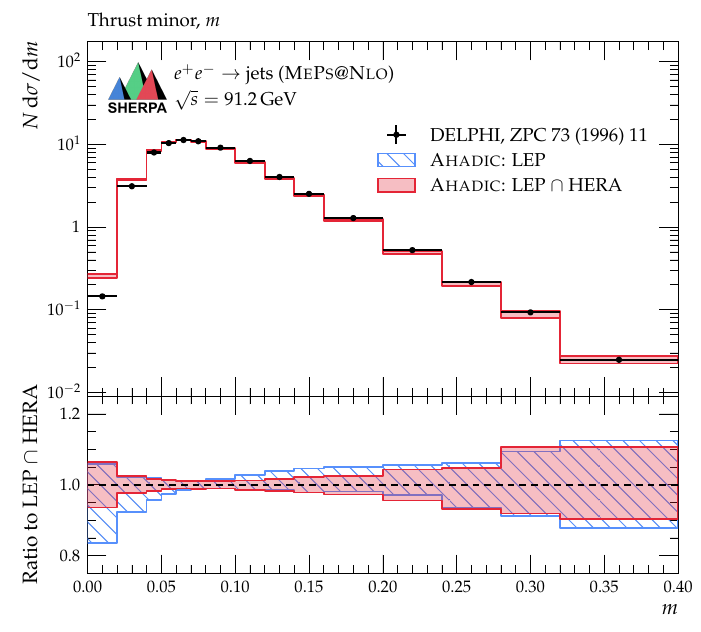}
    \includegraphics[width=0.49\linewidth]{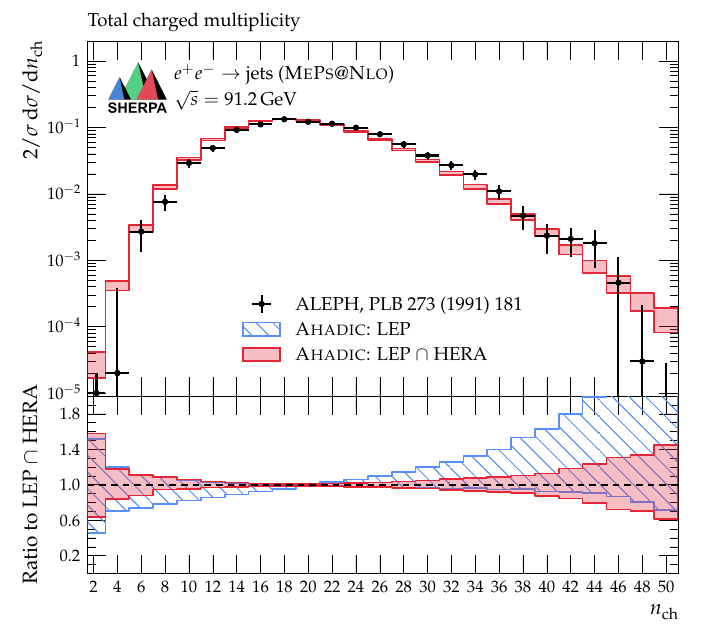}\hfill
    \includegraphics[width=0.49\linewidth]{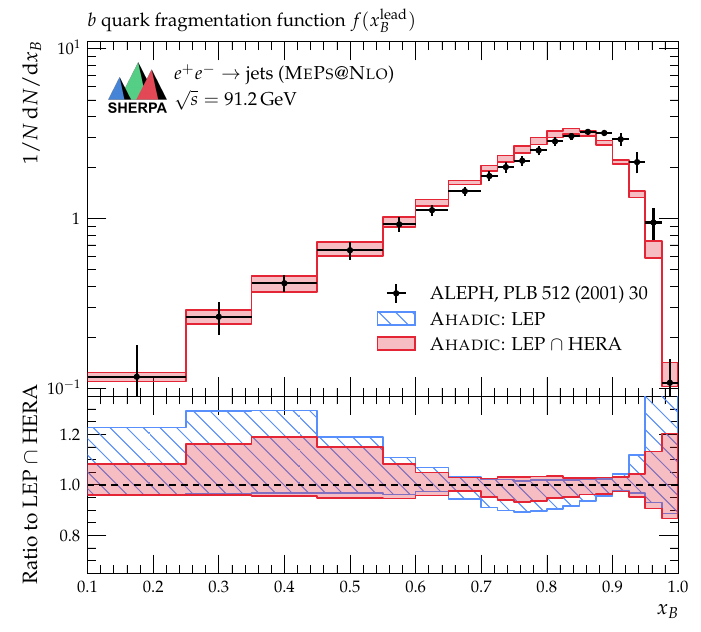}
    \includegraphics[width=0.85\linewidth]{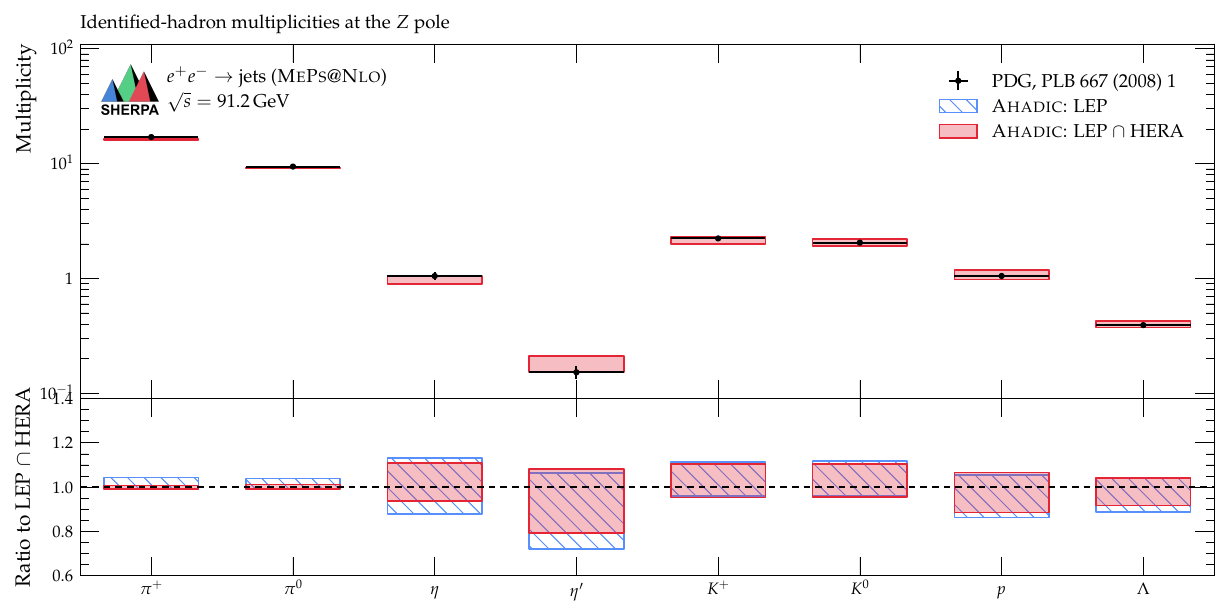}
    \caption{Predictions of the overlap of the LEP and HERA calibrations (LEP\,$\cap$\,HERA) for LEP observables: transverse momentum out of the event plane (top left) and thrust minor (top right) from DELPHI~\cite{DELPHI:1996sen}, charged-particle multiplicity~\cite{ALEPH:1991ldi} (middle left) and $b$-quark fragmentation function~\cite{ALEPH:2001pfo} (middle right) from ALEPH, and mean hadron multiplicities~\cite{ParticleDataGroup:2008zun} (bottom). The lower panels show the overlap and the LEP-only calibration (hatched) relative to the median of the overlap.}
    \label{fig:lep-overlap}
\end{figure}

\begin{figure}
    \centering
    \vspace*{-1cm}
    \includegraphics[width=0.49\linewidth]{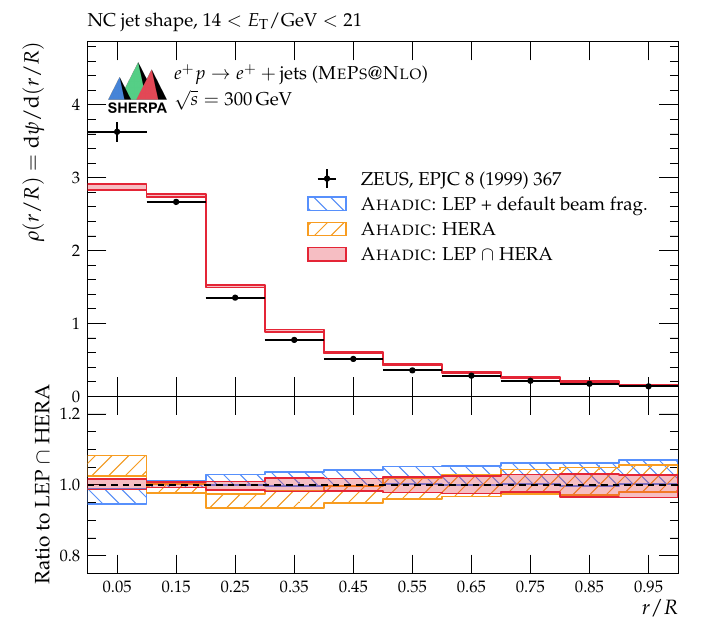}\hfill
    \includegraphics[width=0.49\linewidth]{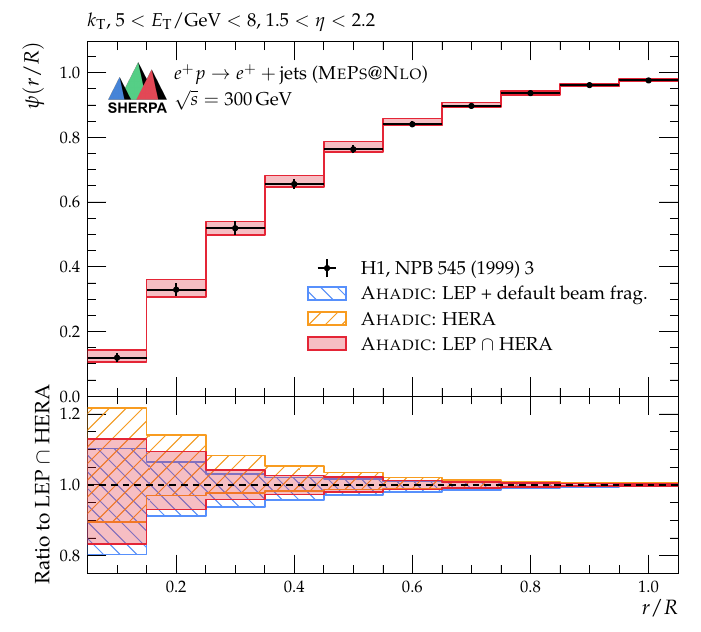}
    \includegraphics[width=0.49\linewidth]{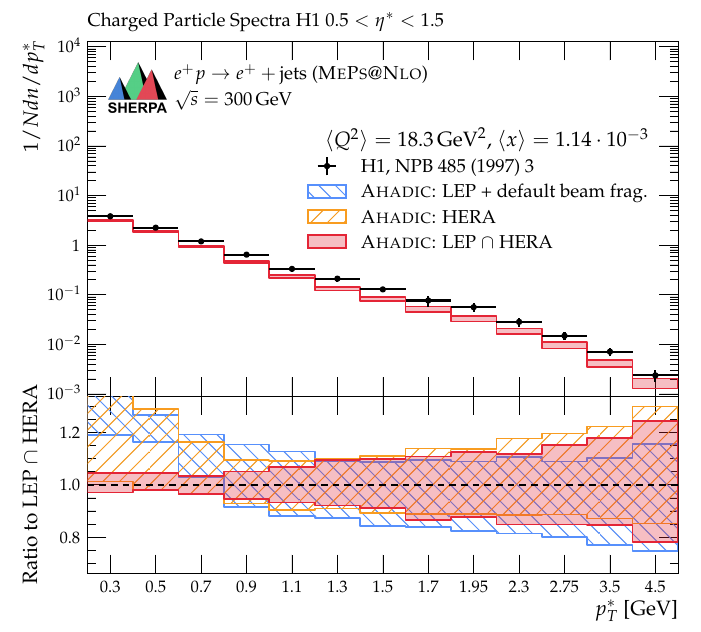}\hfill
    \includegraphics[width=0.49\linewidth]{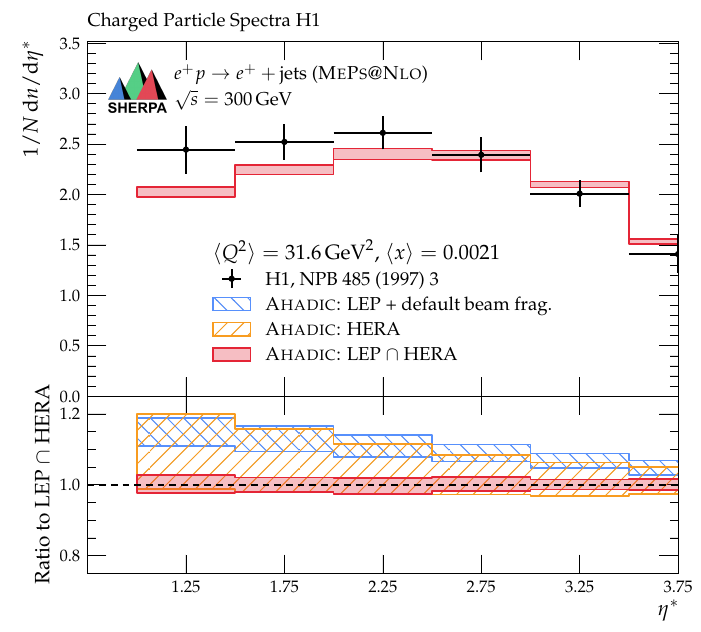}
    \includegraphics[width=0.49\linewidth]{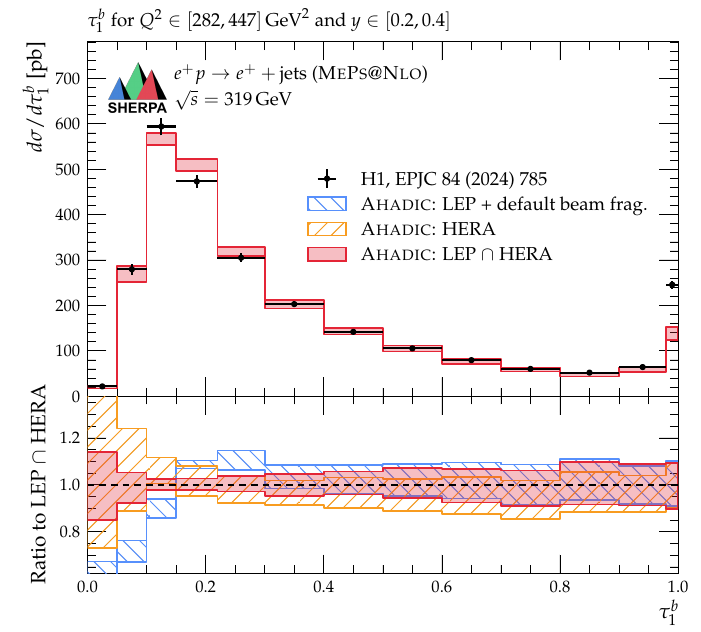}\hfill
    \includegraphics[width=0.49\linewidth]{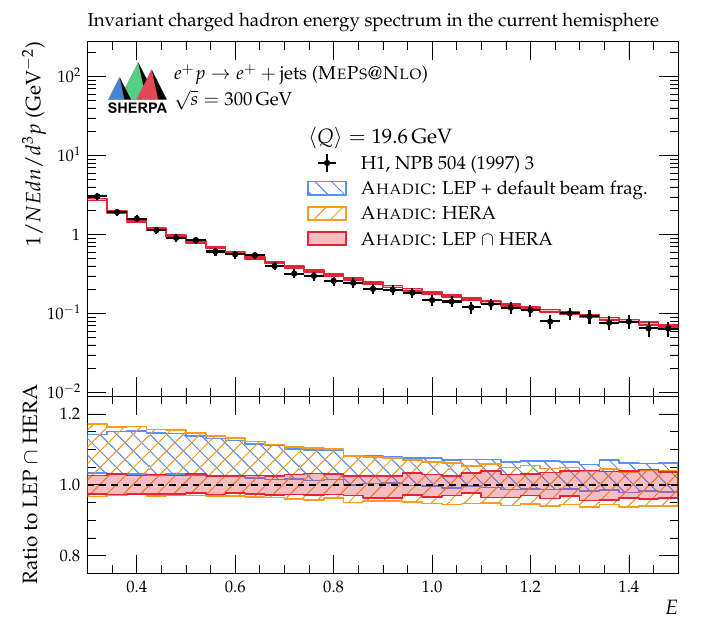}
    \caption{As Fig.~\ref{fig:lep-overlap}, but for HERA observables: differential jet shape for $14<E_T/\UGeV<21$ from ZEUS~\cite{ZEUS:1998fts} (top left), and integrated jet shape for $5<E_T/\UGeV<8$ and $1.5<\eta<2.2$~\cite{H1:1998rpm} (top right), charged-particle $p_T^*$ spectrum for $0.5<\eta^*<1.5$ (middle left) and $\eta^*$ spectrum (middle right)~\cite{H1:1996muf}, 1-jettiness for $282<Q^2/\UGeV^2<447$ and $0.2<y<0.4$~\cite{H1:2024aze} (bottom left), and charged-hadron energy spectrum in the current hemisphere~\cite{H1:1997mpq} (bottom right) from H1. The lower panels in addition show as hatched bands
    the HERA-only calibration and the LEP wave-3 points augmented with default beam-remnant parameters.}
    \label{fig:hera-overlap}
\end{figure}

Throughout this section, we characterise the spread of both the parameter values and the predictions by the central 90\% of the corresponding sample, i.e.\ the interval between the 5th and 95th percentiles; the bands in Figures~\ref{fig:lep-overlap} and~\ref{fig:hera-overlap} show this interval for each bin. It describes the bulk of the non-implausible region and is less sensitive to the different sample sizes (106 versus 800 points). These intervals quantify the variation across the sampled non-implausible parameter points and should not be interpreted as confidence or credible intervals.

\paragraph{Impact on LEP observables.}

Figure~\ref{fig:lep-overlap} compares predictions from the LEP-only and the combined LEP\,$\cap$\,HERA calibration for a selection of LEP observables. 
The additional constraints from HERA are particularly pronounced for observables sensitive to the kinematics of cluster fission.

The combined calibration restricts $p_{T,\max}$ to the interval $0.75$--$0.86$, compared with $0.64$--$0.89$ and $0.68$--$0.86$ for the LEP and HERA calibrations, respectively. This corresponds to a reduction in the interval width of 57\% relative to LEP alone. The impact is clearly visible at small values of the transverse momentum out of the event plane and of thrust minor~\cite{DELPHI:1996sen} (top row), where both observables are particularly sensitive to transverse momenta generated during hadronisation.
At large values, hard perturbative emissions become increasingly important and the spread of the predictions is dominated by the limited MC statistics in the tails of the distributions.

The complementarity of the two datasets is particularly striking for the charged-particle multiplicity~\cite{ALEPH:1991ldi} (middle left). This observable is strongly sensitive to $\alpha_\ell$, which governs the momentum fraction retained by non-leading quarks during cluster fission. Larger momentum fractions result in lighter daughter clusters and consequently fewer hadrons. While the individual calibrations each populate almost the entire initial range of $\alpha_\ell$, from 1.5 to 3.9, their combination restricts this parameter to the interval $3.0$--$3.9$ (cf.\ Fig.~\ref{fig:hera-overlap-region}). The constraint thus emerges from the correlations among parameters probed by the two datasets and would be difficult to anticipate from their individual one-dimensional projections. Correspondingly, the combined calibration favours the lower multiplicities within the range of LEP predictions and substantially reduces their spread.

The impact of the HERA constraints is more modest for observables governed by flavour-specific parameters. The $b$-quark fragmentation function~\cite{ALEPH:2001pfo} (middle right) is primarily sensitive to $\gamma_h$, whose range remains essentially unchanged. The moderate reduction in the spread of the predictions can be attributed to the additional constraints on flavour-independent parameters, in particular $p_{T,\max}$.

A similar pattern is observed for the mean hadron multiplicities~\cite{ParticleDataGroup:2008zun} (bottom).
While the pion yields follow the reduction in the spread of the total charged-particle multiplicity, the kaon and proton yields remain largely unaffected. The corresponding strangeness and baryon fractions, $f_s$ and $f_b$, are already tightly constrained by LEP measurements. The inclusion of HERA data leaves the range of $f_s$ essentially unchanged and reduces that of $f_b$ by approximately 20\%, reflecting the considerably larger uncertainties of the corresponding HERA measurements~\cite{H1:1996kfw}.

\paragraph{Impact on HERA observables.}

For the DIS observables shown in Fig.~\ref{fig:hera-overlap}, we first consider the impact of imposing LEP constraints on the HERA calibration.
The most pronounced reduction in the spread of predictions is observed for the charged-particle spectra (middle row and bottom right).
These observables are sensitive to $k_{T,0}$ and $f_b$, as well as to the parameters governing beam-remnant fragmentation.

The tighter constraints on $k_{T,0}$ and $f_b$ provided by LEP considerably restrict the combinations of beam-remnant parameters compatible with the HERA data (cf.\ Fig.~\ref{fig:hera-overlap-region}). Measurements in electron--positron annihilation can therefore provide indirect constraints on the modelling of proton-remnant fragmentation through correlations with the shared hadronisation parameters.

The comparison with the LEP calibration supplemented by the default beam-remnant parameters illustrates the importance of these correlations. For 1-jettiness~\cite{H1:2024aze} (bottom left), the default parameterisation fails to describe the data at small $\tau_1^b$, where the prediction bands of the two samples are disjoint in the first five bins.

The combined calibration also yields lower predictions for the charged-particle $p_T^*$ spectrum at small $p_T^*$ and for the $\eta^*$ spectrum across almost the entire measured range (middle row). A similar shift is observed at small energies in the charged-hadron energy spectrum in the current hemisphere (bottom right). These observations highlight the importance of accounting for correlations between beam-remnant fragmentation and the remaining hadronisation parameters when calibrating the model.

The jet-shape measurements (top row) exhibit a weaker sensitivity to beam-remnant fragmentation, with the internal structure of the jets largely determined by perturbative radiation. For the H1 measurement at low $E_T$~\cite{H1:1998rpm} (top right), all three samples provide a satisfactory description of the data. 

A clear tension between the LEP and HERA predictions is observed for the ZEUS measurement at higher $E_T$~\cite{ZEUS:1998fts} (top left), particularly in the innermost radial bin, $r/R<0.1$. In this bin, the HERA calibration favours larger values of the differential jet shape than the LEP calibration with default beam-remnant parameters, and the corresponding prediction bands do not overlap. The combined calibration yields intermediate predictions, improving the agreement with the measurement and reducing the spread relative to the LEP calibration.\footnote{Since the bands show only the central 90\% of the predictions, and the overlap occupies the edge of the HERA region where the predictions in this bin are lowest, the bands of the overlap and of the HERA calibration are disjoint here.}

Nevertheless, all three samples underestimate the energy density in the jet core, indicating that the simulated jets are broader than observed in the data. This is consistent with the large implausibility of this bin observed in Fig.~\ref{fig:hera-overlap-implausibility}.
The persistence of this discrepancy across the three calibrations suggests that variations of the hadronisation parameters considered here are insufficient to resolve it. It would be interesting to investigate the sensitivity of this observable for the perturbative description of jet evolution.

\subsection{Projection to the EIC}

The future EIC will provide a unique opportunity to perform detailed studies of hadronic final states produced in DIS at unprecedented luminosities and over a wide range of hard-scattering scales.
In particular, measurements at comparatively low values of $Q^2$ and jet transverse momentum are expected to exhibit enhanced sensitivity to non-perturbative effects.
The precision of the corresponding theoretical predictions will therefore depend critically, among other factors, on uncertainties in the modelling of hadronisation.

To investigate the implications of our combined LEP and HERA calibration, we consider electron--proton collisions at beam energies of $E_e=9\,\UGeV$ and $E_p=130\,\UGeV$, corresponding to a centre-of-mass energy of approximately $68\,\UGeV$. We restrict the particle-level acceptance to $|\eta|<3.5$, representative of the central acceptance of the ePIC detector~\cite{ePIC:2026sgq}, and select neutral-current DIS events with $Q^2>10\,\UGeV^2$.

\begin{figure}
    \centering
    \includegraphics[width=0.49\linewidth]{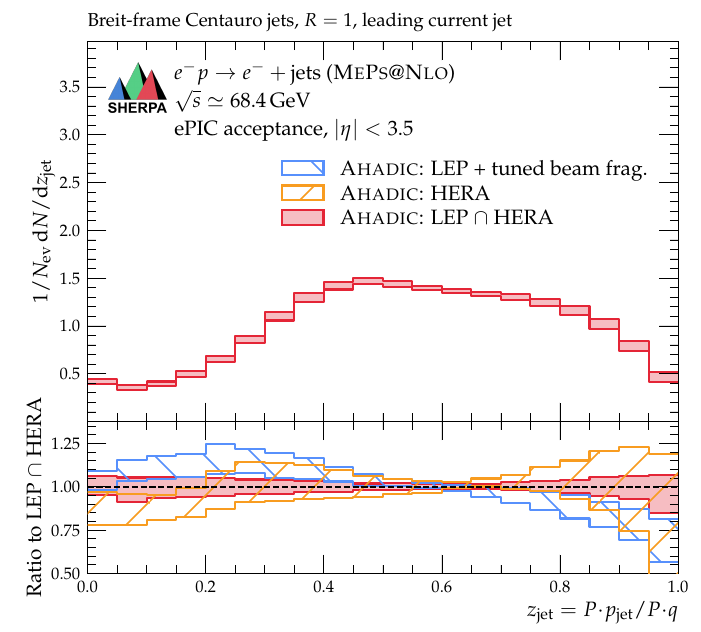}
    \hfill
    \includegraphics[width=0.49\linewidth]{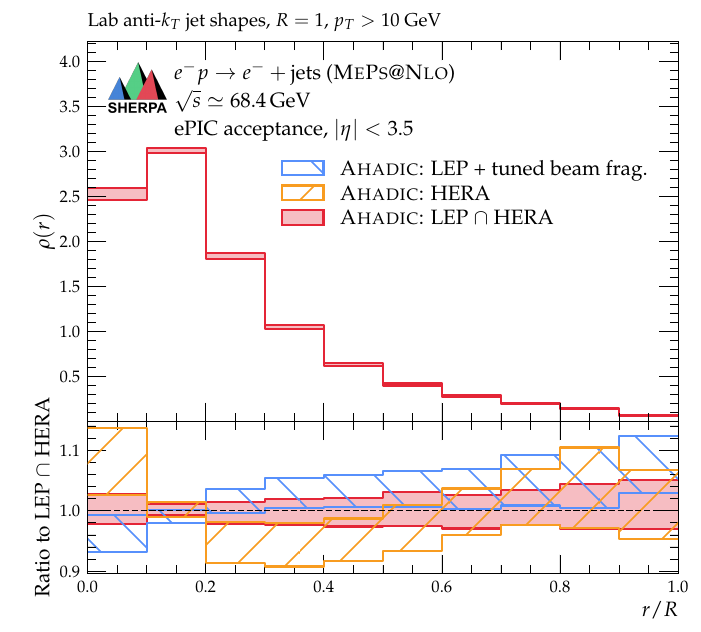}
    \includegraphics[width=0.49\linewidth]{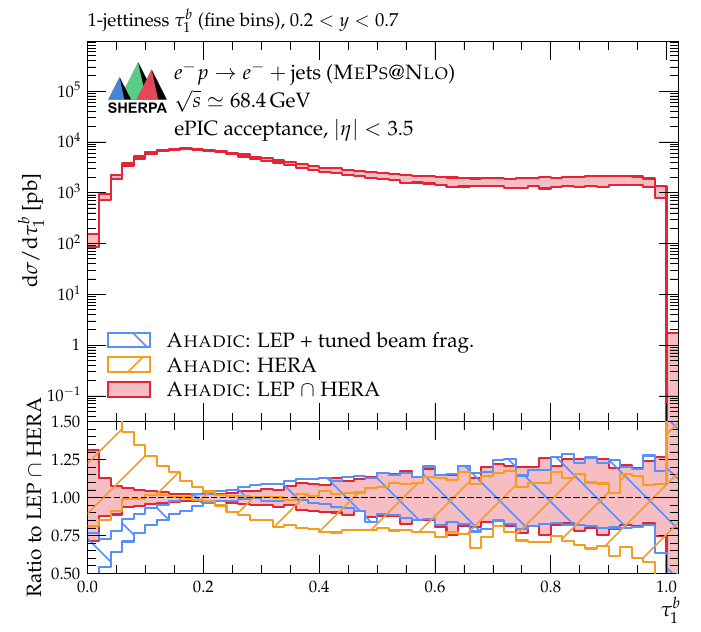}
    \hfill
    \includegraphics[width=0.49\linewidth]{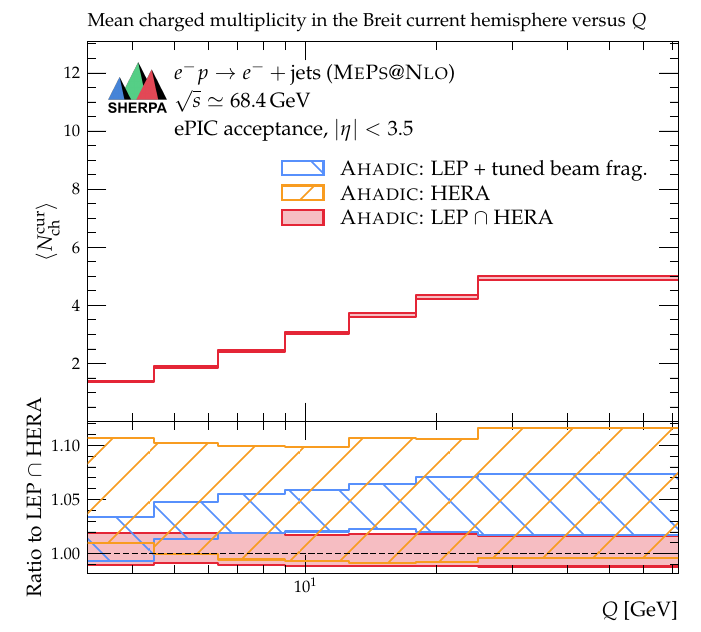}
    \caption{Predictions of the \LEP-only calibration with default beam-remnant parameters, the \HERA-only calibration and their overlap LEP\,$\cap$\,HERA for the early-science phase of the \EIC within the ePIC acceptance $|\eta|<3.5$: $z_\mathrm{jet}$ distribution of the leading current Centauro jet in the Breit frame (top left), differential jet shape $\rho(r)$ of anti-$k_T$ jets in the laboratory frame (top right), differential 1-jettiness cross section for $0.2<y<0.7$ (bottom left), and mean charged-particle multiplicity in the Breit current hemisphere as a function of $Q$ (bottom right). The upper panels show the predictions based on the LEP\;$\cap$\,HERA calibration, the lower panels for all three calibrations relative to the median of the LEP\,$\cap$\,HERA one.}
    \label{fig:eic-predictions}
\end{figure}

Figure~\ref{fig:eic-predictions} compares predictions obtained from the three parameter samples introduced above for four representative DIS observables. Each of these observables has either been measured at HERA or been proposed for studies at the EIC, probing different aspects of hadronisation. In the following, $P$ and $q$ denote the four-momenta of the incoming proton and the exchanged photon, respectively. Several of the observables refer to the Breit frame, in which the photon is purely space-like and collides head-on with the proton. At leading order, the struck quark is thereby back-scattered into the \emph{current hemisphere}, opposite to the proton direction, with an energy of $Q/2$~\cite{Streng:1979pv}.

We first consider the normalised distribution of $z_\mathrm{jet} = P \cdot p_\mathrm{jet} / P \cdot q$ for the leading current jet in the Breit frame (top left), where jets are reconstructed with the Centauro algorithm~\cite{Arratia:2020ssx} using $R=1$. This algorithm accounts for the asymmetry between the current and target regions of the Breit frame and clusters jets with near-Born kinematics. H1 has recently used it in the measurement of groomed event shapes~\cite{H1:2024pvu}. The variable $z_\mathrm{jet}$ constitutes the jet analogue of the hadron variable $z_h = P\cdot p_h/P\cdot q$ of semi-inclusive DIS. At leading order, the jet contains the full struck quark, such that $z_\mathrm{jet}=1$, while QCD radiation and hadronisation move momentum out of the jet and lead to smaller values.

The differential jet shape (top right) is evaluated for anti-$k_T$ jets~\cite{Cacciari:2008gp} using $R=1$ and $p_T>10\,\UGeV$ in the laboratory frame and defined as
\begin{equation}
    \rho(r) = \frac{1}{\Delta r}\,\frac{1}{N_\mathrm{jets}}\sum_\mathrm{jets}\frac{p_T(r-\Delta r,r)}{p_{T,\mathrm{jet}}}\,,
\end{equation}
where $p_T(r-\Delta r,r)$ is the summed transverse momentum of the jet constituents at a distance between $r-\Delta r$ and $r$ from the jet axis in the $(\eta,\phi)$ plane, and $\Delta r=0.1$. Originally introduced to study the internal structure of jets~\cite{Ellis:1992qq}, the jet shape is largely determined by perturbative radiation within the jet, but receives sizeable hadronisation corrections for low-$p_T$ jets~\cite{Seymour:1997kj}, which will be typical at EIC. At HERA, jet shapes were measured in photoproduction~\cite{ZEUS:1997fjy} and in DIS~\cite{ZEUS:1998fts,H1:1998rpm}, where the latter two measurements enter our calibration. Jet production at the EIC has been studied in Refs.~\cite{Page:2019gbf,Arratia:2019vju}, and predictions for differential jet shapes have been presented in Ref.~\cite{Jain:2023fce}.

We furthermore show the differential cross section $\mathrm{d}\sigma/\mathrm{d}\tau_1^b$ for $0.2<y<0.7$ (bottom left). The DIS 1-jettiness~\cite{Stewart:2010tn,Kang:2012zr,Kang:2013nha} is defined as
\begin{equation}
    \tau_1^b = \frac{2}{Q^2}\sum_{i}\min\left\{q_B\cdot p_i,\, q_J\cdot p_i\right\}\,,
\end{equation}
where the sum runs over all hadronic final-state particles $i$, and the reference vectors are given by $q_B = xP$ and $q_J = q+xP$. In the Breit frame, $q_B$ and $q_J$ are back-to-back, such that $\tau_1^b$ divides the event into two hemispheres and coincides with thrust normalised to $Q$~\cite{Antonelli:1999kx,Kang:2013nha}. The 1-jettiness has been proposed for precision studies at the EIC~\cite{Kang:2012zr,Kang:2013nha,Kang:2014qba,Knobbe:2023ehi}. It has recently been measured by H1 in both its plain~\cite{H1:2024aze} and groomed~\cite{H1:2024pvu} form. Small values of $\tau_1^b$ correspond to events in which all hadrons are collimated along the current-jet and proton directions. This region is dominated by soft and collinear radiation and is therefore particularly sensitive to non-perturbative effects. Correspondingly, the H1 data at small $\tau_1^b$ are not described by the LEP calibration with default beam-remnant parameters, as discussed above.

Finally, we consider the mean charged-particle multiplicity in the current hemisphere of the Breit frame as a function of $Q$ (bottom right). Since the struck quark carries an energy of $Q/2$, the current hemisphere can be compared with one hemisphere of $e^+e^-\to$ hadrons at $\sqrt{s}=Q$. Such comparisons were performed by H1 and ZEUS to test the universality of quark fragmentation~\cite{H1:1995cqf,H1:1997mpq,ZEUS:1995red,ZEUS:1999ies}, with deviations from $e^+e^-$ data observed at low $Q$~\cite{H1:1997mpq}. As for the charged-particle multiplicity at LEP, this observable is directly sensitive to the parameters governing cluster fission. The high luminosity of the EIC~\cite{AbdulKhalek:2021gbh} will enable precise measurements at low $Q$, thereby testing the LEP calibration at energies far below the $Z^0$ pole.

For all four observables, the \HERA calibration yields the largest spread of predictions. Relative to the \LEP calibration with default beam-remnant parameters, the combined calibration considerably reduces the spread for the mean charged-particle multiplicity, consistent with the additional constraints on cluster-fission kinematics discussed above, and for 1-jettiness at small $\tau_1^b$. A more modest reduction is observed for the $z_\mathrm{jet}$ distribution at small observable values.

Including HERA data furthermore shifts the central predictions. For $z_\mathrm{jet}$, the jet shape and 1-jettiness, the combined predictions generally lie between those obtained from the individual calibrations. At small $\tau_1^b$, the LEP calibration with default beam-remnant parameters predicts a considerably smaller cross section than the combined calibration, as already observed for the H1 data in Fig.~\ref{fig:hera-overlap}. For the mean charged-particle multiplicity, in contrast, the combined predictions lie at the lower edge of both individual calibrations, in line with the lower multiplicities favoured at LEP. The impact of DIS measurements thus goes beyond a reduction in the estimated hadronisation-parameter uncertainties.

The residual spread of the combined predictions reaches approximately 10\% for the $z_\mathrm{jet}$ distribution and amounts to around 5\% in the bulk of the jet-shape and 1-jettiness 
distributions. For the mean charged-particle multiplicity, it is reduced to approximately 2\%.

The results illustrate how existing measurements from LEP and HERA can inform both central predictions and estimates of hadronisation-parameter uncertainties for future DIS measurements.
Conversely, precise measurements at the \EIC will provide an opportunity to further test the transferability of the combined calibration to a different kinematic regime.

\section{Conclusions}
\label{sec:conclusions}

The description of hadronisation in Monte Carlo event generators relies on phenomenological models traditionally calibrated to precision measurements in electron--positron annihilation.
In this work, we have investigated the transferability of such calibrations to deep-inelastic scattering and the additional constraints that DIS measurements can provide, using the \Ahadic cluster-fragmentation model implemented in \Sherpa.

To this end, we have migrated a total of 14 HERA analyses from the \hztool library to \Rivet, complementing analyses already available in \Rivet and recent measurements based on preserved HERA data. Employing History Matching with Bayes linear emulators, we have independently calibrated \Ahadic to LEP and HERA data, simultaneously varying 19 parameters in the former case and, with three additional ones for beam-remnant fragmentation, 22 parameters in the latter. The identification of non-implausible regions of parameter space, rather than a single best-fit point, allows us to assess the compatibility of the two calibrations and to quantify the impact of their combination on predictions for hadronic final states.

We find that the LEP and HERA measurements admit a common parameterisation of \Ahadic within the uncertainties and exclusion criteria considered in this study. Despite providing considerably weaker constraints in isolation, the HERA measurements substantially restrict the remaining parameter freedom of the LEP calibration. Indeed, only for approximately 13\% of the sampled LEP parameter points do we identify beam-remnant parameter assignments compatible with the HERA constraints.

The complementarity of the two datasets is particularly pronounced for parameters governing the kinematics of cluster fission. The combination reduces the width of the central 90\% interval of $p_{T,\max}$ by almost 60\% relative to the LEP calibration alone. For $\alpha_\ell$, both individual calibrations populate almost the entire initial parameter range of $1.5$--$3.9$, while their combination restricts the central 90\% interval to $3.0$--$3.9$. This restriction arises from correlations among the parameters and illustrates the importance of accounting for them when combining constraints from different collision systems. As the charged-particle multiplicity at LEP is particularly sensitive to $\alpha_\ell$, the spread of its predictions is substantially reduced. For flavour-selection parameters, the additional constraints provided by HERA are comparatively modest.

Conversely, the tighter constraints on $k_{T,0}$ and $f_b$ provided by LEP restrict the combinations of beam-remnant parameters compatible with HERA data. Measurements in electron--positron annihilation thus indirectly constrain the modelling of proton-remnant fragmentation. The importance of this interplay is illustrated by the 1-jettiness $\tau_1^b$ at small values: supplementing the LEP calibration with default beam-remnant parameters, taken from an earlier tune with all other parameters kept fixed~\cite{Knobbe:2023ehi}, fails to reproduce the H1 data. These findings motivate a simultaneous calibration of beam-remnant and final-state fragmentation.

History Matching furthermore allows us to identify measurements that are particularly difficult to accommodate within the combined calibration. The most pronounced tension is observed in the jet core of the ZEUS jet-shape measurement, where the simulated jets are consistently broader than observed in data. Since this discrepancy persists across the LEP, HERA and combined calibrations, it is unlikely to be resolved by varying the hadronisation parameters considered here, which motivates further investigations of both the perturbative and non-perturbative description of jet evolution.

The combined calibration also has an impact on predictions for the future EIC. Relative to the LEP calibration supplemented by default beam-remnant parameters, the spread of predictions is considerably reduced for the mean charged-particle multiplicity and for 1-jettiness $\tau_1^b$ at small values. The residual spread amounts to approximately 2\% for the multiplicity, 5\% in the bulk of the jet-shape and 1-jettiness distributions, and 10\% for the $z_\mathrm{jet}$ distribution.
In addition, the inclusion of HERA data shifts the central predictions; for example, it increases the predicted cross section at small $\tau_1^b$, as already observed in the comparison to H1 data. Future EIC measurements will provide an opportunity to test the transferability of the combined calibration to a different kinematic regime.

Several directions for future work emerge from this study. Propagating hadronisation-parameter uncertainties to new observables currently requires dedicated event simulations for each sampled parameter point. The planned implementation of a reweighting algorithm for \Ahadic, similar to developments for Lund-string fragmentation~\cite{Bierlich:2023fmh,Assi:2025gog} and for the underlying event and colour reconnections in \Sherpa~\cite{Pabst:2026pwv}, would considerably reduce the computational cost of such studies and facilitate more comprehensive uncertainty estimates.
In particular, this would enable the propagation of ensembles of hadronisation-parameter variations through the standard event-generation workflows using multiple event weights, in analogy to the treatment of perturbative scale and PDF uncertainties~\cite{Bothmann:2016nao}. Beyond efficient uncertainty quantification, this would speed up the calibration workflow and facilitate parameter-sensitivity studies that can be used to devise observables with targeted constraining power.

A particularly attractive feature of the HM approach is the possibility of incorporating additional datasets by intersecting independently determined non-implausible regions, without repeating the preceding calibrations.
The most natural extension would be measurements from the LHC, motivating a joint calibration of hadronisation, multiple parton interactions and colour reconnections.
The same strategy can also be applied to alternative hadronisation models, in particular Lund-string fragmentation, for which an HM calibration to LEP data already exists~\cite{Iskauskas:2026rxi}.

Extending these studies to hadron--hadron collisions would be particularly interesting in light of experimental observations that challenge the universality of hadronisation. Examples include the enhanced production of strange hadrons at high charged-particle multiplicities~\cite{ALICE:2016fzo} and charm-quark fragmentation fractions in proton--proton collisions that differ from those measured in electron--positron and electron--proton collisions~\cite{ALICE:2021dhb}.
Establishing the extent to which such measurements admit a common model parameterisation across collision systems could help identify shortcomings of existing models and guide the development of improved hadronisation mechanisms.

Finally, this work provides a concrete illustration of the long-term scientific value of analysis preservation. Measurements performed at HERA several decades ago continue to inform the development of contemporary event generators and the interpretation of future measurements at the EIC. Several potentially relevant HERA measurements could, however, not be included owing to the absence of numerical results or sufficiently detailed analysis definitions. We therefore strongly encourage the publication of experimental results on \textsc{HEPData} together with corresponding particle-level analysis implementations in \Rivet.

\section*{Acknowledgements}
The authors gratefully acknowledge the computing resources
and technical support provided by the high-performance
computing facilities at the
University of Göttingen, the University of Oxford and University College London.
M.P.\ and S.S.\ thank Andrew Iskauskas for helpful discussions and for support with the \hmer package.
They are grateful for financial support from the German Federal Ministry of Research, Technology and
Space (project 05H24MGA).
P.M.\ has been supported by the Swiss National Science Foundation (SNSF) under contract 240015 and by the University of Zurich under the UZH Postdoc Grant, grant no. FK-26-114.
V.A.N.\ was supported by a short term MCNet studentship funded by the LHC Physics Centre at CERN (LPCC), completed at UCL. 
They also acknowledge a PhD studentship funded by the STFC,
grant number ST/Y509474/1, and the sub-department
of particle physics, University of Oxford.

\clearpage

\appendix
\newcommand{\apptablescale}{0.85}

\section{Cluster-fragmentation parameters}

\begin{table}[ht!]
  \centering
  \scriptsize
  \scalebox{\apptablescale}{
  \begin{tabular}{llcp{0.5\textwidth}}\toprule
    Parameter & Label & Range & Physical role \\\midrule
    \multicolumn{3}{l}{Transverse momentum} \\
    $k_{T,0}$ & \texttt{kt\_0} & $[0.5, 1.5]\,\UGeV$ &
      Gaussian width of the $k_T$ distribution in cluster fission and gluon
      splitting; sets the scale of the suppression in Eq.~\eqref{eq:zdist} \\
    $p_{T,\max}$ & \texttt{pt\_max} & $[0.4, 3.0]\,\UGeV$ &
      Upper cutoff on $k_T$ in cluster fission and gluon splitting \\
    \midrule
    \multicolumn{3}{l}{Leading-quark fragmentation} \\
    $\alpha_h$ & \texttt{alph\_h} & $[0.8, 4.0]$ &
      Exponent of $z$ in ${\cal{P}}_h(z)$, Eq.~\eqref{eq:zdist}; controls the
      momentum fraction retained by leading quarks \\
    $\beta_h$ & \texttt{bet\_h} & $[0.3, 1.5]$ &
      Exponent of $(1-z)$ in ${\cal{P}}_h(z)$ \\
    $\gamma_h$ & \texttt{gam\_h} & $[0.0, 0.4]$ &
      Exponential suppression of small momentum fractions in
      ${\cal{P}}_h(z)$ \\
    \midrule
    \multicolumn{3}{l}{Non-leading quark fragmentation} \\
    $\alpha_\ell$ & \texttt{alph\_l} & $[1.0, 4.0]$ &
      Exponent of $z$ in ${\cal{P}}_\ell(z)$, Eq.~\eqref{eq:zdist}; controls
      the momentum fraction retained by non-leading quarks \\
    $\beta_\ell$ & \texttt{bet\_l} & $[0.0, 0.8]$ &
      Exponent of $(1-z)$ in ${\cal{P}}_\ell(z)$ \\
    $\gamma_\ell$ & \texttt{gam\_l} & $[0.1, 0.8]$ &
      Exponential suppression of small momentum fractions in
      ${\cal{P}}_\ell(z)$ \\
    \midrule
    \multicolumn{3}{l}{Diquark fragmentation} \\
    $\alpha_d$ & \texttt{alph\_d} & $[0.0, 4.0]$ &
      Exponent of $z$ in ${\cal{P}}_d(z)$, Eq.~\eqref{eq:zdist}; controls the
      momentum fraction retained by diquarks \\
    $\beta_d$ & \texttt{bet\_d} & $[0.0, 1.5]$ &
      Exponent of $(1-z)$ in ${\cal{P}}_d(z)$ \\
    $\gamma_d$ & \texttt{gam\_d} & $[0.0, 1.0]$ &
      Exponential suppression of small momentum fractions in
      ${\cal{P}}_d(z)$ \\
    \midrule
    \multicolumn{3}{l}{Gluon splitting} \\
    $\alpha_g$ & \texttt{alph\_g} & $[0.0, 1.9]$ &
      Exponent in the momentum-fraction distribution
      $z^{\alpha_g}+(1-z)^{\alpha_g}$ of the non-perturbative gluon
      splitting \\
    \midrule
    \multicolumn{3}{l}{Popping parameters} \\
    $f_s$ & \texttt{str\_frac} & $[0.2, 0.9]$ &
      Suppression factor for strange-quark pair production relative to
      light-quark pairs in the cluster popping stage \\
    $f_b$ & \texttt{bar\_frac} & $[0.0, 0.7]$ &
      Probability of producing a diquark--anti-diquark pair (leading to
      baryon formation) relative to a quark--anti-quark pair in the popping
      stage \\
    $P_{qs}/P_{qq}$ & \texttt{p\_qs\_by\_p\_qq\_norm} & $[0.1, 0.9]$ &
      Normalised probability of popping a $qs$ diquark (containing one
      strange quark) relative to a light $qq$ diquark; the actual probability
      is multiplied by $f_s$ \\
    $P_{ss}/P_{qq}$ & \texttt{p\_ss\_by\_p\_qq\_norm} & $[0.0, 0.1]$ &
      Normalised probability of popping an $ss$ diquark relative to a light
      $qq$ diquark; the actual probability is multiplied by $f_s^2$ \\
    $P_{qq_1}/P_{qq_0}$ & \texttt{p\_qq1\_by\_p\_qq0} & $[0.5, 1.5]$ &
      Relative probability of producing a spin-1 (vector) diquark vs.
      a spin-0 (scalar) diquark in the popping stage \\
    \midrule
    \multicolumn{3}{l}{Meson modifiers} \\
    $\eta$-mod & \texttt{eta\_mod} & $[1.5, 4.0]$ &
      Extra weight multiplier for $\eta$ meson production \\
    $\eta'$-mod & \texttt{eta\_prime\_mod} & $[1.5, 4.0]$ &
      Extra weight multiplier for $\eta'$ meson production \\
    \bottomrule
  \end{tabular}
  }
  \caption{Parameters of the \Ahadic\ hadronisation model, including their ranges used in the calibration.}
  \label{tab:hadronisation-params}
  
   \vspace{1cm}

  \scalebox{\apptablescale}{
  \begin{tabular}{llcp{0.5\textwidth}}\toprule
    Parameter & Label & Range & Physical role \\\midrule
    $\alpha_B$ & \texttt{alphab} & $[-1, 20]$ &
      Exponent of $z$ in ${\cal{P}}_B(z)$, Eq.~\eqref{eq:zdist}; controls the
      momentum fraction retained by beam-remnant (di)quarks \\
    $\beta_B$  & \texttt{betab} & $[0.5, 2.0]$ &
      Exponent of $(1-z)$ in ${\cal{P}}_B(z)$ \\
    $\gamma_B$ & \texttt{gammab} & $[1, 20]$ &
      Exponential suppression of small momentum fractions in
      ${\cal{P}}_B(z)$ \\
    \bottomrule
  \end{tabular}
  }
  \caption{\Ahadic parameters steering the beam-remnant fragmentation.}
  \label{tab:beam-frag-params}
\end{table}

\FloatBarrier

\section{Hadronisation-sensitive data from LEP and HERA}\label{app:anas_obs}

\begin{table}[ht!]
    \centering
    \scriptsize
    \smallskip
    \scalebox{\apptablescale}{
    \begin{tabular}{lcl}\toprule
      \Rivet analysis &  Ref. & Observables \\\midrule
      \texttt{ALEPH\_2004\_I636645 }       & \cite{ALEPH:2003obs} & Event-shape variables ($C$, $M_D$, $A$) \\
      \texttt{ALEPH\_2001\_I558327 }       & \cite{ALEPH:2001pfo} & $b$-quark fragmentation \\
      \texttt{ALEPH\_1999\_I507422 }       & \cite{ALEPH:1999syy}  & Scaled-energy distribution of $D^*$ \\
      \texttt{ALEPH\_1991\_I319520 }       & \cite{ALEPH:1991ldi}  & Charged-particle multiplicity \\
      \texttt{DELPHI\_1996\_I424112 }      & \cite{DELPHI:1996sen} & Event-shape variables, differential jet rates, \\
      & & charged-particle momentum spectra \\
      \texttt{PDG\_HADRON\_MULTIPLICITIES} & \cite{ParticleDataGroup:2008zun} & Various meson and baryon multiplicities \\ \bottomrule
    \end{tabular}
    }
    \caption{\Rivet tags for LEP analyses used in the calibration.}
    \label{tab:lep-analysis}
\end{table}

\vspace{1cm}

\begin{table}[hb!]
  \centering
  \scriptsize
  \smallskip
  \scalebox{\apptablescale}{
  \begin{tabular}{llcc}
    \toprule
    \Rivet analysis & Observable & Range & Bins \\
    \midrule
    \multirow{3}{*}{\texttt{ALEPH\_2004\_I636645}}
      & $C$-parameter                                    & $0 \le C \le 1$              & 50 \\
      & Jet mass difference, $M_D$                       & $0 \le M_D \le 0.38$         & 38 \\
      & Aplanarity, $A$                                  & $0 \le A \le 0.35$           & 35 \\
    \midrule
    \multirow{3}{*}{\texttt{ALEPH\_2001\_I558327}}
      & $b$ fragmentation function, $f(x_B^\mathrm{lead})$ & $0.1 \le x_B \le 1$        & 19 \\
      & Mean $\langle x_B^\mathrm{weak}\rangle$            & --                         & 1 \\
      & Mean $\langle x_B^\mathrm{lead}\rangle$            & --                         & 1 \\
    \midrule
    \texttt{ALEPH\_1999\_I507422}
      & $D^{*\pm}$ scaled energy, $x_E$                  & $0.1 \le x_E \le 1$          & 18 \\
    \midrule
    \multirow{2}{*}{\texttt{ALEPH\_1991\_I319520}}
      & Charged multiplicity, $n_\mathrm{ch}$            & $2 \le n_\mathrm{ch} \le 50$ & 25 \\
      & Mean charged multiplicity, $\langle n_\mathrm{ch}\rangle$ & --                  & 1 \\
    \midrule
    \multirow{12}{*}{\texttt{DELPHI\_1996\_I424112}}
      & $p_\perp^\mathrm{in}$ w.r.t.\ thrust axes        & $0 \le p_\perp^\mathrm{in}/\UGeV \le 14$ & 25 \\
      & $p_\perp^\mathrm{out}$ w.r.t.\ thrust axes       & $0 \le p_\perp^\mathrm{out}/\UGeV \le 3.5$ & 17 \\
      & $p_\perp^\mathrm{in}$ w.r.t.\ sphericity axes    & $0 \le p_\perp^\mathrm{in}/\UGeV \le 14$   & 25 \\
      & $p_\perp^\mathrm{out}$ w.r.t.\ sphericity axes   & $0 \le p_\perp^\mathrm{out}/\UGeV \le 3.5$ & 17 \\
      & Scaled momentum, $x_p$                           & $0 \le x_p \le 1$            & 23 \\
      & $\ln(1/x_p)$                                     & $0 \le \ln(1/x_p) \le 5.4$   & 27 \\
      & $1-T$                                            & $0 \le 1-T \le 0.5$          & 20 \\
      & Thrust major, $M$                                & $0 \le M \le 0.64$           & 22 \\
      & Thrust minor, $m$                                & $0 \le m \le 0.4$            & 15 \\
      & Durham $D_2$ (3-jet rate)                        & $0 \le D_2 \le 0.3$          & 15 \\
      & Durham $D_3$ (4-jet rate)                        & $0 \le D_3 \le 0.1$          & 15 \\
      & Durham $D_4$ (5-jet rate)                        & $0 \le D_4 \le 0.03$         & 15 \\
    \midrule
    \multirow{2}{*}{\texttt{PDG\_HADRON\_MULTIPLICITIES}}
      & Mean identified-hadron multiplicity: &  &  \\
      & $\pi^+$, $\pi^0$, $K^+$, $K^0$, $\eta$, $\eta^\prime(958)$, $p$, $\Lambda$ & -- & 8\\
    \bottomrule
  \end{tabular}
  }
  \caption{Observables from LEP experiments used in the calibration. \label{tab:tune-observables-lep}}
\end{table}

\begin{table}[p]
  \centering
  \vspace*{-2cm}
  \scriptsize
  \scalebox{\apptablescale}{
  \begin{minipage}{\textwidth}
  \begin{tabular}{l>{\raggedright}p{4.0cm}>{\raggedright}p{4.2cm}lc}
    \toprule
    \Rivet analysis & Observable & Region & Range & Bins \\
    \midrule
    \multirow{2}{*}{\texttt{H1\_2024\_I2769150}}
      & 1-jettiness $\tau_1^b$     & $Q^2/\UGeV^2>150$, $0.1<y<0.9$, & $0 \le \tau_1^b \le 1$ & 284 \\
      & & 26 $(Q^2,y)$ bins & &\\
    \midrule
    \multirow{5}{*}{\texttt{H1\_2024\_I2769135}}
      & Groomed invariant mass, $L=\ln(M^2_\mathrm{gr}/Q^2_\mathrm{min})$, $z_\mathrm{cut}=0.05, 0.1, 0.2$ & $150<Q^2/\UGeV^2<20000$, $0.2<y<0.7$ & $-9 \le L \le 4$ & 30 \\
      & Groomed 1-jettiness $\tau_1^b$, $z_\mathrm{cut}=0.05, 0.1, 0.2$ & same & $0 \le \tau_1^b \le 1$ & 36 \\
    \midrule
    \multirow{4}{*}{\texttt{H1\_2006\_I699835}}
      & Thrust $\tau_c$            & $\langle Q\rangle/\UGeV = 18, 58, 81, 116$ & $0 \le \tau_c \le 0.45$ & 32 \\
      & Thrust $\tau$              & $\langle Q\rangle/\UGeV = 58, 81, 116$     & $0 \le \tau \le 1$      & 26 \\
      & Jet broadening $B$         & $\langle Q\rangle/\UGeV = 37, 58, 81, 116$ & $0 \le B \le 0.5$       & 35 \\
      & Jet mass $\rho_0$          & $\langle Q\rangle/\UGeV = 37, 58, 81$      & $0 \le \rho_0 \le 0.25$ & 24 \\
    \midrule
    \multirow{2}{*}{\texttt{H1\_2005\_I690939}}
      & Forward jets vs $x$        & $20<Q^2/\UGeV^2<85$, 3 bins & $0.001 \le x \le 0.004$ & 12 \\
      & & in $p_\mathrm{T}^2$ & &\\
    \midrule
    \multirow{6}{*}{\texttt{H1\_2004\_I642523}}
      & Dijets vs $x_\gamma$       & $25<Q^2/\UGeV^2<80$, 3 bins in $E_T$  & $0.12 \le x_\gamma \le 1$     & 12 \\
      & Dijets vs $\eta_\mathrm{jet}$ & $25<Q^2/\UGeV^2<80$, $0.1<y<0.25$  & $-2.5 \le \eta \le 0$         & 5 \\
      & Dijets vs $E_T$            & $25<Q^2/\UGeV^2<80$, 3 bins in $\eta$ & $5 \le E_T/\UGeV \le 30$        & 15 \\
      & Dijets vs $y$              & $25<Q^2/\UGeV^2<80$, $x_\gamma>0.75$  & $0.1 \le y \le 0.85$          & 5 \\
    \midrule
    \multirow{4}{*}{\texttt{H1\_2000\_I503947}}
      & $E_\perp$ flow vs $\eta$   & $\langle Q^2\rangle/\UGeV^2 = 175$--$2200$, 7 $(x,Q^2)$ bins & $-1.5 \le \eta \le 5.75$ & 60 \\
      & $E_\perp$ flow vs $\eta$   & $220<Q^2/\UGeV^2<400$ and $Q^2/\UGeV^2>400$   & $-1 \le \eta \le 5.25$        & 20 \\
    \midrule
    \multirow{4}{*}{\texttt{H1\_1999\_I482053}}
      & Jet shape $\psi(r/R)$      & $10<Q^2/\UGeV^2<120$, 2 $E_T$ $\times$ 3 $\eta$ bins & all              & 60 \\
      & Subjet multiplicity $\langle n_\mathrm{sub}\rangle$ & same, without $5<E_T/\UGeV<8$, $\eta<1.5$ & $-3.125 \le \log_{10} y_\mathrm{cut} \le -0.625$ & 50 \\
    \midrule
    \texttt{H1\_1999\_I473521}
      & (2+1)-jet rate $R_{2+1}$ vs $Q^2$ & -- & $40 \le Q^2/\UGeV^2 \le 4000$ & 4 \\
    \midrule
    \multirow{2}{*}{\texttt{H1\_1997\_I445116}}
      & Charged hadron energy & $\langle Q\rangle/\UGeV = 19.6$, and 5 bins in & $0.3 \le E/\UGeV \le 1.5$ & 180 \\
      & spectrum & $15<Q^2/\UGeV^2<100$ & &\\
    \midrule
    \multirow{2}{*}{\texttt{H1\_1997\_I443753}}
      & $\langle 1-T_c\rangle$, $\langle(1-T_z)/2\rangle$, $\langle B_c\rangle$, & -- & $7 \le Q/\UGeV \le 100$ & 28 \\
      & $\langle\rho_c\rangle$ vs $Q$ & & &\\
    \midrule
    \multirow{4}{*}{\texttt{H1\_1996\_I424463}}
      & $p_T^*$ spectrum, $1.5<\eta^*<2.5$ & 4 $(x,Q^2)$ bins$^{a}$ & all & 53 \\
      & $p_T^*$ spectrum, $0.5<\eta^*<1.5$ & 5 $(x,Q^2)$ bins$^{a}$ & all & 65 \\
      & $p_T^\mathrm{max}$, $0.5<\eta^*<1.5$ & 3 $(x,Q^2)$ bins$^{a}$ & all & 36 \\
      & $\mathrm{d}N/\mathrm{d}\eta^*$     & 3 $(x,Q^2)$ bins$^{a}$ & all & 18 \\
    \midrule
    \multirow{5}{*}{\texttt{H1\_1996\_I422230}}
      & Multiplicity distribution $P_n$ & $10<Q^2/\UGeV^2<1000$, 4 bins in $W$, $1<\eta^*<2, 3, 4, 5$ & all & 313 \\
      & Moments $\langle n\rangle$, $D_q$, $C_q$, $R_q$ (and $K_3$ in five windows) vs $W$ & same, $\eta^*>0$; $1<\eta^*<2, 3, 4, 5$; $2<\eta^*<3$, $3<\eta^*<4$, $4<\eta^*<5$ & $80 \le W/\UGeV \le 220$ & 283 \\
    \midrule
    \multirow{4}{*}{\texttt{H1\_1996\_I421030}}
      & $K^0$ spectrum vs $x_F$           & $10<Q^2/\UGeV^2<70$ & $0.05 \le x_F \le 0.4$  & 6 \\
      & $\Lambda$ spectrum vs $x_F$       & $10<Q^2/\UGeV^2<70$ & $0.05 \le x_F \le 0.45$ & 3 \\
      & $\langle n_{K^0}\rangle$ vs $W^2$, $x_F>0$     & $10<Q^2/\UGeV^2<70$ & $6400 \le W^2/\UGeV^2 \le 58000$ & 4 \\
      & $\langle n_{\Lambda}\rangle$ vs $W^2$, $x_F>0$ & $10<Q^2/\UGeV^2<70$ & $6400 \le W^2/\UGeV^2 \le 58000$ & 2 \\
    \midrule
    \multirow{4}{*}{\texttt{H1\_1995\_I394793}}
      & $\cos\Theta_B$                         & $Q^2/\UGeV^2>100$ & all & 20 \\
      & $D(x_p)$, positive and negative charges & $Q^2/\UGeV^2>100$ & $0 \le x_p \le 0.9$ & 16 \\
      & $D(\xi)$                               & $Q^2/\UGeV^2>100$ & $0 \le \xi \le 5$ & 25 \\
    \midrule
    \multirow{5}{*}{\texttt{ZEUS\_1999\_I468803}}
      & Differential jet shape $\rho(r/R)$ & $Q^2/\UGeV^2>100$, 4 $\eta^\mathrm{jet}$ + 4 $E_T^\mathrm{jet}$ bins & all & 80 \\
      & $\psi(r/R=0.5)$ vs $\eta^\mathrm{jet}$ and $E_T^\mathrm{jet}$ & $Q^2/\UGeV^2>100$ & all & 8 \\
      & Integrated jet shape $\psi(r/R)$   & $Q^2/\UGeV^2>100$, $37<E_T/\UGeV<45$ & all & 9 \\
    \midrule
    \multirow{8}{*}{\texttt{ZEUS\_1996\_I402646}}
      & Charged particles vs $x_F$         & $10<Q^2/\UGeV^2<160$, $75<W/\UGeV<175$, with and without a large rapidity gap & $0.03 \le x_F \le 0.9$ & 8 \\
      & Charged particles vs $p_T^*$, $x_F>0.05$ & same & $0 \le p_T^*/\UGeV \le 5$ & 11 \\
      & $\langle p_T^{*2}\rangle$ vs $x_F$ (seagull) & same & $0.05 \le x_F \le 0.9$ & 7 \\
      & $\langle p_T^{*2}\rangle$ vs $W$, $0.1<x_F<0.2$ & same & $77 \le W/\UGeV \le 173$ & 4 \\
      & $\langle p_T^{*2}\rangle$ vs $Q^2$, $0.1<x_F<0.2$ & same & $10 \le Q^2/\UGeV^2 \le 160$ & 4 \\
    \bottomrule
  \end{tabular}\\
  \begin{minipage}{1.12\textwidth}
    \footnotesize
    \vspace*{0.2cm}
    $^{a}$ Kinematic bins of Ref.~\cite{H1:1996muf}, with the averages quoted there in parentheses: (i) $5<Q^2/\UGeV^2<50$, $10^{-4}<x<10^{-2}$ ($\langle Q^2\rangle/\UGeV^2=18.3$, $\langle x\rangle=1.14\cdot10^{-3}$); (ii) $10<Q^2/\UGeV^2<20$, $1.5\cdot10^{-3}<x<4\cdot10^{-3}$ ($15.3$, $2.1\cdot10^{-3}$); (iii)--(v) $20<Q^2/\UGeV^2<50$ with $0.5\cdot10^{-3}<x<1.4\cdot10^{-3}$, $1.4\cdot10^{-3}<x<3\cdot10^{-3}$ and $3\cdot10^{-3}<x<10^{-2}$ ($28.6$, $31.6$ and $34.7$; $0.93$, $2.1$ and $4.4\cdot10^{-3}$). The $p_T^*$ spectra use bins (ii)--(v) for $1.5<\eta^*<2.5$ and (i)--(v) for $0.5<\eta^*<1.5$, the $p_T^\mathrm{max}$ spectra bins (i), (iii) and (iv), and $\mathrm{d}N/\mathrm{d}\eta^*$ bins (iii)--(v).
  \end{minipage}
  \end{minipage}
  }
  \caption{Observables from HERA experiments used in the calibration, with the kinematic region of each measurement.\label{tab:tune-observables-hera}}
\end{table}

\FloatBarrier

\section{Additional material}\label{app:additional-material}

\enlargethispage{6\baselineskip}
\begingroup
\setlength{\intextsep}{4pt}
\begin{table}[H]
      \centering
      \scriptsize
      \scalebox{\apptablescale}{
      \begin{tabular}{lcl}\toprule
        \Rivet tag & Ref. & Observables \\
        \midrule
        \texttt{H1\_2005\_I657925}    & \cite{H1:2004bwe}      & Inclusive production of D mesons in DIS \\
        \texttt{H1\_2000\_I472305}    & \cite{H1:1998vns}      & Dijet event rates in DIS \\
	      \texttt{H1\_1999\_I476801}    & \cite{H1:1998cuj}      & Forward-jet \& forward-$\pi^0$/charged production (low $x$) \\
        \texttt{H1\_1999\_I478983}    & \cite{H1:1998vul}      & Leading proton/neutron production ($F_2^{LP/LN}$) \\
        \texttt{H1\_1998\_I451036}    & \cite{H1:1997ggi}      & Thrust jet analysis of deep inelastic large rapidity gap events \\
        \texttt{ZEUS\_2000\_I505056}  & \cite{ZEUS:1999qnm}    & D meson production and charm contribution to $F(2)$ \\
        \bottomrule
      \end{tabular}
      }
      \caption{Additional HERA analyses ported from \hztool to \Rivet as part of this work, but not considered in the calibration.}
      \label{tab:hera-analysis-additional}
\end{table}
\vspace*{0.12cm}
\begin{figure}[H]
    \centering
    \includegraphics[width=.95\linewidth]{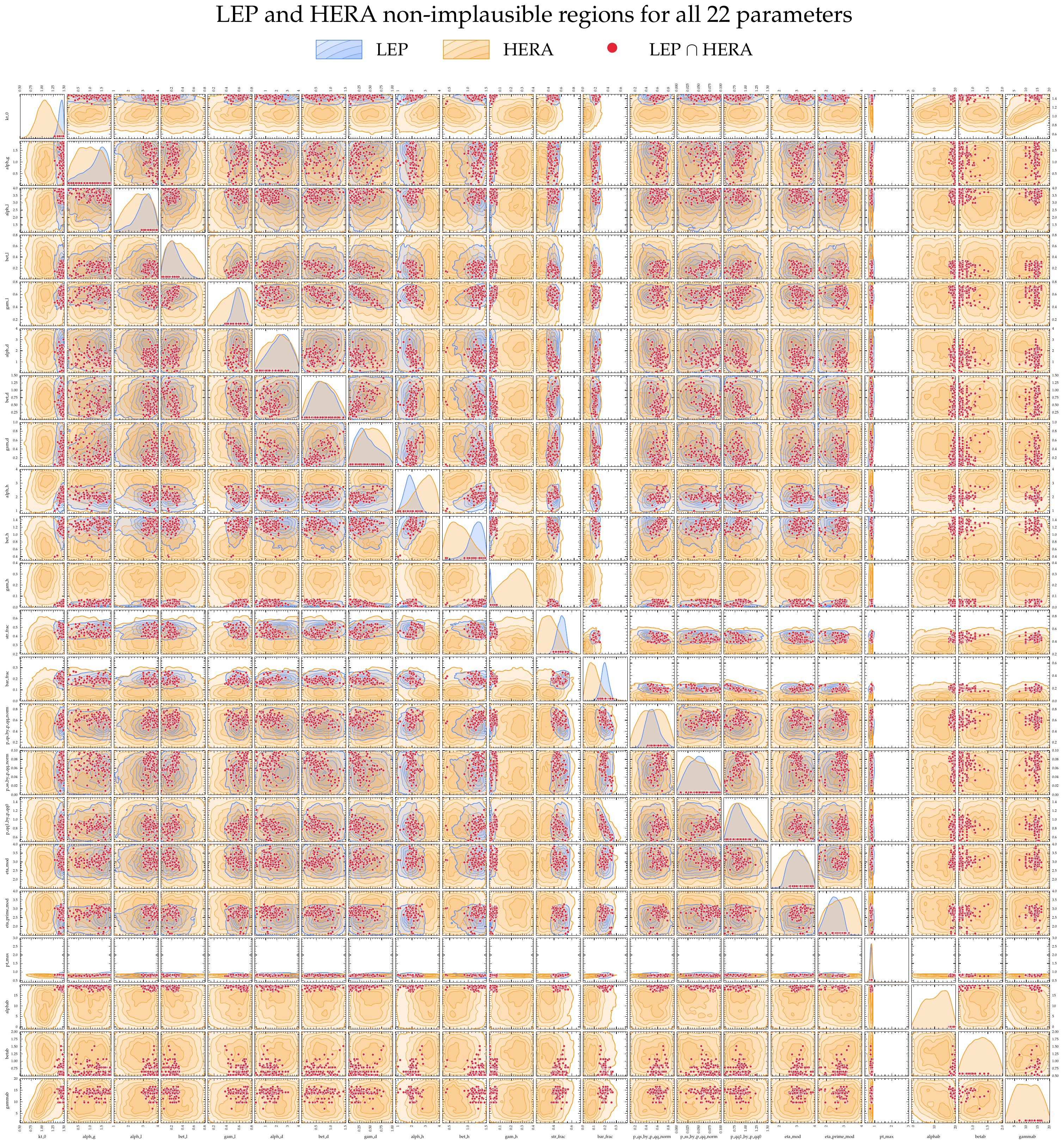}
    \caption{Non-implausible regions of the LEP and HERA calibrations after three waves, shown as the density of the $10^4$ points of Figs.~\ref{fig:lep_non_implausible_region_5_of_19} and~\ref{fig:hera-overlap-region}, respectively, for all 22 parameters, together with the 106 points of the wave-3 overlap sample. Panels and densities are shown as in Fig.~\ref{fig:lep_non_implausible_region_5_of_19}, with the density of each region normalised separately and the reduced ranges covering both regions.}
    \label{fig:overlap-region-full}
\end{figure}
\endgroup

\clearpage

\bibliographystyle{JHEP}
\bibliography{references}

@article{ALEPH:1991ldi,
    author = "Decamp, D. and others",
    collaboration = "ALEPH",
    title = "{Measurement of the charged particle multiplicity distribution in hadronic Z decays}",
    reportNumber = "CERN-PPE-91-159",
    doi = "10.1016/0370-2693(91)90575-B",
    journal = "Phys. Lett. B",
    volume = "273",
    pages = "181--192",
    year = "1991"
}

@article{cumming2007dimension,
  title={Dimension reduction via principal variables},
  author={Cumming, Jonathan A and Wooff, David A},
  journal={Computational statistics \& data analysis},
  volume={52},
  number={1},
  pages={550--565},
  year={2007},
  publisher={Elsevier},
  doi = {10.1016/j.csda.2007.02.012}
}

@article{Gleisberg:2008fv,
    author = "Gleisberg, Tanju and Hoeche, Stefan",
    title = "{Comix, a new matrix element generator}",
    eprint = "0808.3674",
    archivePrefix = "arXiv",
    primaryClass = "hep-ph",
    reportNumber = "SLAC-PUB-13232, IPPP-08-31, DCPT-08-62, MCNET-08-08",
    doi = "10.1088/1126-6708/2008/12/039",
    journal = "JHEP",
    volume = "12",
    pages = "039",
    year = "2008"
}

@article{ALEPH:1999syy,
    author = "Barate, R. and others",
    collaboration = "ALEPH",
    title = "{Study of charm production in Z decays}",
    eprint = "hep-ex/9909032",
    archivePrefix = "arXiv",
    reportNumber = "CERN-EP-99-094",
    doi = "10.1007/s100520000421",
    journal = "Eur. Phys. J. C",
    volume = "16",
    pages = "597--611",
    year = "2000"
}

@article{Krishnamoorthy:2021nwv,
    author = {Krishnamoorthy, Mohan and Schulz, Holger and Ju, Xiangyang and Wang, Wenjing and Leyffer, Sven and Marshall, Zachary and Mrenna, Stephen and M{\"u}ller, Juliane and Kowalkowski, James B.},
    title = "{Apprentice for Event Generator Tuning}",
    eprint = "2103.05748",
    archivePrefix = "arXiv",
    primaryClass = "hep-ex",
    reportNumber = "FERMILAB-CONF-21-068-SCD",
    doi = "10.1051/epjconf/202125103060",
    journal = "EPJ Web Conf.",
    volume = "251",
    pages = "03060",
    year = "2021"
}

@article{Buckley:2011ms,
    author = "Buckley, Andy and others",
    title = "{General-purpose event generators for LHC physics}",
    eprint = "1101.2599",
    archivePrefix = "arXiv",
    primaryClass = "hep-ph",
    reportNumber = "CAVENDISH-HEP-10-21, CERN-PH-TH-2010-298, DCPT-10-202, IPPP-10-101, KA-TP-40-2010, LU-TP-10-28, MAN-HEP-2010-23, SLAC-PUB-14333, HD-THEP-10-24, MCNET-11-01",
    doi = "10.1016/j.physrep.2011.03.005",
    journal = "Phys. Rept.",
    volume = "504",
    pages = "145--233",
    year = "2011"
}

@article{DELPHI:1996sen,
    author = "Abreu, P. and others",
    collaboration = "DELPHI",
    title = "{Tuning and test of fragmentation models based on identified particles and precision event shape data}",
    reportNumber = "CERN-PPE-96-120",
    doi = "10.1007/s002880050295",
    journal = "Z. Phys. C",
    volume = "73",
    pages = "11--60",
    year = "1996"
}

@article{ParticleDataGroup:2008zun,
    author = "Amsler, Claude and others",
    collaboration = "Particle Data Group",
    title = "{Review of Particle Physics}",
    doi = "10.1016/j.physletb.2008.07.018",
    journal = "Phys. Lett. B",
    volume = "667",
    pages = "1--1340",
    year = "2008"
}

@article{ALEPH:2001pfo,
    author = "Heister, A. and others",
    collaboration = "ALEPH",
    title = "{Study of the fragmentation of b quarks into B mesons at the Z peak}",
    eprint = "hep-ex/0106051",
    archivePrefix = "arXiv",
    reportNumber = "CERN-EP-2001-039",
    doi = "10.1016/S0370-2693(01)00690-6",
    journal = "Phys. Lett. B",
    volume = "512",
    pages = "30--48",
    year = "2001"
}

@article{Amati:1979fg,
    author = "Amati, D. and Veneziano, G.",
    title = "{Preconfinement as a Property of Perturbative QCD}",
    reportNumber = "CERN-TH-2620",
    doi = "10.1016/0370-2693(79)90896-7",
    journal = "Phys. Lett. B",
    volume = "83",
    pages = "87--92",
    year = "1979"
}

@article{Campbell:2022qmc,
    author = "Campbell, J. M. and others",
    title = "{Event generators for high-energy physics experiments}",
    eprint = "2203.11110",
    archivePrefix = "arXiv",
    primaryClass = "hep-ph",
    reportNumber = "CP3-22-12, DESY-22-042, FERMILAB-PUB-22-116-SCD-T, IPPP/21/51,
  JLAB-PHY-22-3576, KA-TP-04-2022, LA-UR-22-22126, LU-TP-22-12, MCNET-22-04,
  OUTP-22-03P, P3H-22-024, PITT-PACC 2207, UCI-TR-2022-02",
    doi = "10.21468/SciPostPhys.16.5.130",
    journal = "SciPost Phys.",
    volume = "16",
    number = "5",
    pages = "130",
    year = "2024"
}

@article{Hoeche:2009rj,
    author = "Hoeche, Stefan and Krauss, Frank and Schumann, Steffen and Siegert, Frank",
    title = "{QCD matrix elements and truncated showers}",
    eprint = "0903.1219",
    archivePrefix = "arXiv",
    primaryClass = "hep-ph",
    reportNumber = "ZU-TH-02-09, IPPP-09-14, DCPT-09-28, HD-THEP-09-2, MCNET-09-04",
    doi = "10.1088/1126-6708/2009/05/053",
    journal = "JHEP",
    volume = "05",
    pages = "053",
    year = "2009"
}

@article{Hoeche:2012yf,
    author = "Hoeche, Stefan and Krauss, Frank and Schonherr, Marek and Siegert, Frank",
    title = "{QCD matrix elements + parton showers: The NLO case}",
    eprint = "1207.5030",
    archivePrefix = "arXiv",
    primaryClass = "hep-ph",
    reportNumber = "SLAC-PUB-15191, IPPP-12-52, DCPT-12-104, LPN12-081, MCNET-12-09, FR-PHENO-2012-017",
    doi = "10.1007/JHEP04(2013)027",
    journal = "JHEP",
    volume = "04",
    pages = "027",
    year = "2013"
}

@article{Schumann:2007mg,
    author = "Schumann, Steffen and Krauss, Frank",
    title = "{A Parton shower algorithm based on Catani-Seymour dipole factorisation}",
    eprint = "0709.1027",
    archivePrefix = "arXiv",
    primaryClass = "hep-ph",
    reportNumber = "DCPT-07-86, IPPP-07-43",
    doi = "10.1088/1126-6708/2008/03/038",
    journal = "JHEP",
    volume = "03",
    pages = "038",
    year = "2008"
}

@article{Krauss:2001iv,
    author = "Krauss, F. and Kuhn, R. and Soff, G.",
    title = "{AMEGIC++ 1.0: A Matrix element generator in C++}",
    eprint = "hep-ph/0109036",
    archivePrefix = "arXiv",
    reportNumber = "CAVENDISH-HEP-01-11",
    doi = "10.1088/1126-6708/2002/02/044",
    journal = "JHEP",
    volume = "02",
    pages = "044",
    year = "2002"
}

@article{Chahal:2022rid,
    author = "Chahal, Gurpreet Singh and Krauss, Frank",
    title = "{Cluster Hadronisation in Sherpa}",
    eprint = "2203.11385",
    archivePrefix = "arXiv",
    primaryClass = "hep-ph",
    reportNumber = "IPPP/22/14",
    doi = "10.21468/SciPostPhys.13.2.019",
    journal = "SciPost Phys.",
    volume = "13",
    number = "2",
    pages = "019",
    year = "2022"
}

@article{Buckley:2009bj,
    author = "Buckley, Andy and Hoeth, Hendrik and Lacker, Heiko and Schulz, Holger and von Seggern, Jan Eike",
    title = "{Systematic event generator tuning for the LHC}",
    eprint = "0907.2973",
    archivePrefix = "arXiv",
    primaryClass = "hep-ph",
    reportNumber = "IPPP-09-52, DCPT-104-22, LU-TP-09-18, HU-EP-09-33, MCNET-09-14",
    doi = "10.1140/epjc/s10052-009-1196-7",
    journal = "Eur. Phys. J. C",
    volume = "65",
    pages = "331--357",
    year = "2010"
}

@article{Sherpa:2024mfk,
    author = "Bothmann, Enrico and others",
    collaboration = "Sherpa",
    title = "{Event generation with Sherpa 3}",
    eprint = "2410.22148",
    archivePrefix = "arXiv",
    primaryClass = "hep-ph",
    reportNumber = "IPPP/24/67, LTH-1385, FERMILAB-PUB-24-0748-T, ZU-TH 51/24, MCNET-24-17, CERN-TH-2024-171",
    doi = "10.1007/JHEP12(2024)156",
    journal = "JHEP",
    volume = "12",
    pages = "156",
    year = "2024"
}

@article{Sherpa:2019gpd,
    author = "Bothmann, Enrico and others",
    collaboration = "Sherpa",
    title = "{Event Generation with Sherpa 2.2}",
    eprint = "1905.09127",
    archivePrefix = "arXiv",
    primaryClass = "hep-ph",
    reportNumber = "FERMILAB-PUB-19-218-T, SLAC-PUB-17433, IPPP/19/42, MCNET-19-11",
    doi = "10.21468/SciPostPhys.7.3.034",
    journal = "SciPost Phys.",
    volume = "7",
    number = "3",
    pages = "034",
    year = "2019"
}

@article{Bierlich:2022pfr,
    author = "Bierlich, Christian and others",
    title = "{A comprehensive guide to the physics and usage of PYTHIA 8.3}",
    eprint = "2203.11601",
    archivePrefix = "arXiv",
    primaryClass = "hep-ph",
    reportNumber = "LU-TP 22-16, MCNET-22-04, FERMILAB-PUB-22-227-SCD",
    doi = "10.21468/SciPostPhysCodeb.8",
    journal = "SciPost Phys. Codeb.",
    volume = "2022",
    pages = "8",
    year = "2022"
}

@article{Bellm:2019zci,
    author = "Bellm, Johannes and others",
    title = "{Herwig 7.2 release note}",
    eprint = "1912.06509",
    archivePrefix = "arXiv",
    primaryClass = "hep-ph",
    reportNumber = "MAN/HEP/2019/011, CERN-TH-2019-213, IFJPAN-IV-2019-18, HERWIG-2019-02, UWTHPH-19-36, KA-TP-24-2019, LU-TP 19-57, MCnet-19-28, IPPP/19/91",
    doi = "10.1140/epjc/s10052-020-8011-x",
    journal = "Eur. Phys. J. C",
    volume = "80",
    number = "5",
    pages = "452",
    year = "2020"
}

@incollection{craig1997pressure,
	author = {Craig, Peter S and Goldstein, Michael and Seheult, Allan H and Smith, James A},
	booktitle = {Case studies in Bayesian statistics},
	pages = {37--93},
	publisher = {Springer-Verlag},
	title = {Pressure Matching for Hydrocarbon Reservoirs: A Case Study in the Use of Bayes Linear Strategies for Large Computer Experiments},
	year = {1997},
    doi = {10.1007/978-1-4612-2290-3_2}
	}

@book{goldstein2007bayes,
	author = {Goldstein, Michael and Wooff, David},
	publisher = {John Wiley \& Sons},
	title = {Bayes Linear Statistics: Theory and Methods},
	volume = {716},
	year = {2007}
	}

@article{bower2010galaxy,
	author = {Vernon, Ian and Goldstein, Michael and Bower, Richard},
	journal = {Bayesian analysis},
	number = {4},
	pages = {619--669},
	publisher = {International Society for Bayesian Analysis},
	title = {Galaxy Formation: A Bayesian Uncertainty Analysis},
	volume = {5},
	year = {2010},
    doi = {10.1214/10-BA524}
	}

@article{vernon2014galaxy,
	author = {Vernon, Ian and Goldstein, Michael and Bower, Richard},
	journal = {Statistical science},
	pages = {81--90},
	publisher = {JSTOR},
	title = {Galaxy Formation: Bayesian History Matching for the Observable Universe},
	year = {2014},
    archivePrefix = {arXiv},
    eprint = {1405.4976},
    doi = {10.1214/12-STS412},
    primaryClass = {stat.ME}
	}

@article{pukelsheim1994three,
	author = {Pukelsheim, Friedrich},
	journal = {The American Statistician},
	number = {2},
	pages = {88--91},
	publisher = {Taylor \& Francis},
	title = {The Three Sigma Rule},
	volume = {48},
	year = {1994},
    doi = {10.1080/00031305.1994.10476030}
	}

@misc{iskauskas2021hmer,
    author = {Andrew Iskauskashpdat},
    title = {hmer: History Matching and Emulation Package},
    howpublished = {https://CRAN.R-project.org/package=hmer}
}

@article{Bellm:2025pcw,
    author = "Bellm, J. and others",
    title = "{The Physics of Herwig 7}",
    eprint = "2512.16645",
    archivePrefix = "arXiv",
    primaryClass = "hep-ph",
    reportNumber = "CERN-TH-2025-252, IPPP-25-57, HERWIG-2025-01, KA-TP-36-2025, MCNET-25-31",
    month = "12",
    year = "2025"
}

@article{Knobbe:2023njd,
    author = "Knobbe, Max and Krauss, Frank and Reichelt, Daniel and Schumann, Steffen",
    title = "{Measuring hadronic Higgs boson branching ratios at future lepton colliders}",
    eprint = "2306.03682",
    archivePrefix = "arXiv",
    primaryClass = "hep-ph",
    reportNumber = "IPPP/23/26, MCNET-23-06",
    doi = "10.1140/epjc/s10052-024-12430-4",
    journal = "Eur. Phys. J. C",
    volume = "84",
    number = "1",
    pages = "83",
    year = "2024"
}

@article{Bierlich:2024vqo,
    author = "Bierlich, Christian and Buckley, Andy and Butterworth, Jonathan Mark and Gutschow, Christian and Lonnblad, Leif and Procter, Tomasz and Richardson, Peter and Yeh, Yoran",
    title = "{Robust independent validation of experiment and theory: Rivet version 4 release note}",
    eprint = "2404.15984",
    archivePrefix = "arXiv",
    primaryClass = "hep-ph",
    reportNumber = "MCNET-24-05",
    doi = "10.21468/SciPostPhysCodeb.36",
    journal = "SciPost Phys. Codeb.",
    volume = "36",
    pages = "1",
    year = "2024"
}

@article{Andersson:1983ia,
    author = "Andersson, Bo and Gustafson, G. and Ingelman, G. and Sjostrand, T.",
    title = "{Parton Fragmentation and String Dynamics}",
    reportNumber = "LU-TP-83-10",
    doi = "10.1016/0370-1573(83)90080-7",
    journal = "Phys. Rept.",
    volume = "97",
    pages = "31--145",
    year = "1983"
}

@article{Bothmann:2016nao,
    author = {Bothmann, Enrico and Sch{\"o}nherr, Marek and Schumann, Steffen},
    title = "{Reweighting QCD matrix-element and parton-shower calculations}",
    eprint = "1606.08753",
    archivePrefix = "arXiv",
    primaryClass = "hep-ph",
    reportNumber = "MCNET-16-22, ZU-TH-21-16, ZU--TH--21-16",
    doi = "10.1140/epjc/s10052-016-4430-0",
    journal = "Eur. Phys. J. C",
    volume = "76",
    number = "11",
    pages = "590",
    year = "2016"
}

@article{Bierlich:2023fmh,
    author = "Bierlich, Christian and Ilten, Philip and Menzo, Tony and Mrenna, Stephen and Szewc, Manuel and Wilkinson, Michael K. and Youssef, Ahmed and Zupan, Jure",
    title = "{Reweighting Monte Carlo predictions and automated fragmentation variations in Pythia 8}",
    eprint = "2308.13459",
    archivePrefix = "arXiv",
    primaryClass = "hep-ph",
    reportNumber = "FERMILAB-PUB-23-414-CSAID",
    doi = "10.21468/SciPostPhys.16.5.134",
    journal = "SciPost Phys.",
    volume = "16",
    number = "5",
    pages = "134",
    year = "2024"
}

@article{Assi:2025gog,
    author = "Assi, Beno{\^{i}}t and Bierlich, Christian and Ilten, Philip and Menzo, Tony and Mrenna, Stephen and Szewc, Manuel and Wilkinson, Michael K. and Youssef, Ahmed and Zupan, Jure",
    collaboration = "MLhad",
    title = "{Post-hoc reweighting of hadron production in the Lund string model}",
    eprint = "2505.00142",
    archivePrefix = "arXiv",
    primaryClass = "hep-ph",
    reportNumber = "FERMILAB-PUB-25-0267-CSAID, MCNET-25-07",
    doi = "10.21468/SciPostPhys.19.4.104",
    journal = "SciPost Phys.",
    volume = "19",
    number = "4",
    pages = "104",
    year = "2025"
}

@article{Gleisberg:2003xi,
    author = "Gleisberg, Tanju and Hoeche, Stefan and Krauss, Frank and Schalicke, Andreas and Schumann, Steffen and Winter, Jan-Christopher",
    title = "{SHERPA 1. alpha: A Proof of concept version}",
    eprint = "hep-ph/0311263",
    archivePrefix = "arXiv",
    reportNumber = "CERN-TH-2003-284",
    doi = "10.1088/1126-6708/2004/02/056",
    journal = "JHEP",
    volume = "02",
    pages = "056",
    year = "2004"
}

@article{ALEPH:2003obs,
    author = "Heister, A. and others",
    collaboration = "ALEPH",
    title = "{Studies of QCD at e+ e- centre-of-mass energies between 91-GeV and 209-GeV}",
    reportNumber = "CERN-EP-2003-084",
    doi = "10.1140/epjc/s2004-01891-4",
    journal = "Eur. Phys. J. C",
    volume = "35",
    pages = "457--486",
    year = "2004"
}

@article{H1:2005zsk,
    author = "Aktas, A. and others",
    collaboration = "H1",
    title = "{Measurement of event shape variables in deep-inelastic scattering at HERA}",
    eprint = "hep-ex/0512014",
    archivePrefix = "arXiv",
    reportNumber = "DESY-05-225",
    doi = "10.1140/epjc/s2006-02493-x",
    journal = "Eur. Phys. J. C",
    volume = "46",
    pages = "343--356",
    year = "2006"
}

@article{H1:1995cqf,
    author = "Aid, S. and others",
    collaboration = "H1",
    title = "{A Study of the fragmentation of quarks in e- p collisions at HERA}",
    eprint = "hep-ex/9505003",
    archivePrefix = "arXiv",
    reportNumber = "DESY-95-072",
    doi = "10.1016/0550-3213(95)91599-H",
    journal = "Nucl. Phys. B",
    volume = "445",
    pages = "3--21",
    year = "1995"
}

@article{H1:1996ovs,
    author = "Aid, S. and others",
    collaboration = "H1",
    title = "{Charged particle multiplicities in deep inelastic scattering at HERA}",
    eprint = "hep-ex/9608011",
    archivePrefix = "arXiv",
    reportNumber = "DESY-96-160",
    doi = "10.1007/s002880050280",
    journal = "Z. Phys. C",
    volume = "72",
    pages = "573--592",
    year = "1996"
}

@article{H1:1996muf,
    author = "Adloff, C. and others",
    collaboration = "H1",
    title = "{Measurement of charged particle transverse momentum spectra in deep inelastic scattering}",
    eprint = "hep-ex/9610006",
    archivePrefix = "arXiv",
    reportNumber = "DESY-96-215",
    doi = "10.1016/S0550-3213(96)00675-X",
    journal = "Nucl. Phys. B",
    volume = "485",
    pages = "3--24",
    year = "1997"
}

@article{H1:1997mpq,
    author = "Adloff, C. and others",
    collaboration = "H1",
    title = "{Evolution of e p fragmentation and multiplicity distributions in the Breit frame}",
    eprint = "hep-ex/9707005",
    archivePrefix = "arXiv",
    reportNumber = "DESY-97-108",
    doi = "10.1016/S0550-3213(97)00585-3",
    journal = "Nucl. Phys. B",
    volume = "504",
    pages = "3--23",
    year = "1997"
}

@article{H1:1999dbb,
    author = "Adloff, C. and others",
    collaboration = "H1",
    title = "{Measurements of transverse energy flow in deep inelastic scattering at HERA}",
    eprint = "hep-ex/9907027",
    archivePrefix = "arXiv",
    reportNumber = "DESY-99-091",
    doi = "10.1007/s100520000287",
    journal = "Eur. Phys. J. C",
    volume = "12",
    pages = "595--607",
    year = "2000"
}

@article{H1:1996kfw,
    author = "Aid, S. and others",
    collaboration = "H1",
    title = "{Strangeness production in deep inelastic positron - proton scattering at HERA}",
    eprint = "hep-ex/9607010",
    archivePrefix = "arXiv",
    reportNumber = "DESY-96-122",
    doi = "10.1016/S0550-3213(96)00503-2",
    journal = "Nucl. Phys. B",
    volume = "480",
    pages = "3--34",
    year = "1996"
}

@article{H1:1997hbl,
    author = "Adloff, C. and others",
    collaboration = "H1",
    title = "{Measurement of event shape variables in deep inelastic e p scattering}",
    eprint = "hep-ex/9706002",
    archivePrefix = "arXiv",
    reportNumber = "DESY-97-098",
    doi = "10.1016/S0370-2693(97)00754-5",
    journal = "Phys. Lett. B",
    volume = "406",
    pages = "256--270",
    year = "1997"
}

@article{H1:1997ggi,
    author = "Adloff, C. and others",
    collaboration = "H1",
    title = "{Thrust jet analysis of deep inelastic large rapidity gap events}",
    eprint = "hep-ex/9711006",
    archivePrefix = "arXiv",
    reportNumber = "DESY-97-210",
    doi = "10.1007/s100520050098",
    journal = "Eur. Phys. J. C",
    volume = "1",
    pages = "495--507",
    year = "1998"
}

@article{H1:1998qoz,
    author = "Adloff, C. and others",
    collaboration = "H1",
    title = "{Multijet event rates in deep inelastic scattering and determination of the strong coupling constant}",
    eprint = "hep-ex/9807019",
    archivePrefix = "arXiv",
    reportNumber = "DESY-98-087",
    doi = "10.1007/s100529901014",
    journal = "Eur. Phys. J. C",
    volume = "6",
    pages = "575--585",
    year = "1999"
}

@article{H1:1998cuj,
    author = "Adloff, C. and others",
    collaboration = "H1",
    title = "{Forward jet and particle production at HERA}",
    eprint = "hep-ex/9809028",
    archivePrefix = "arXiv",
    reportNumber = "DESY-98-143",
    doi = "10.1016/S0550-3213(98)00745-7",
    journal = "Nucl. Phys. B",
    volume = "538",
    pages = "3--22",
    year = "1999"
}

@article{H1:1998vul,
    author = "Adloff, C. and others",
    collaboration = "H1",
    title = "{Measurement of leading proton and neutron production in deep inelastic scattering at HERA}",
    eprint = "hep-ex/9811013",
    archivePrefix = "arXiv",
    reportNumber = "DESY-98-169",
    doi = "10.1007/s100529901072",
    journal = "Eur. Phys. J. C",
    volume = "6",
    pages = "587--602",
    year = "1999"
}

@article{H1:1998rpm,
    author = "Adloff, C. and others",
    collaboration = "H1",
    title = "{Measurement of internal jet structure in dijet production in deep inelastic scattering at HERA}",
    eprint = "hep-ex/9901010",
    archivePrefix = "arXiv",
    reportNumber = "DESY-98-210",
    doi = "10.1016/S0550-3213(99)00118-2",
    journal = "Nucl. Phys. B",
    volume = "545",
    pages = "3--20",
    year = "1999"
}

@article{ZEUS:1998fts,
    author = "Breitweg, J. and others",
    collaboration = "ZEUS",
    title = "{Measurement of jet shapes in high $Q^{2}$ deep inelastic scattering at HERA}",
    eprint = "hep-ex/9804001",
    archivePrefix = "arXiv",
    reportNumber = "DESY-98-038",
    doi = "10.1007/s100520050471",
    journal = "Eur. Phys. J. C",
    volume = "8",
    pages = "367--380",
    year = "1999"
}

@article{Buckley:2014ana,
    author = {Buckley, Andy and Ferrando, James and Lloyd, Stephen and Nordstr{\"o}m, Karl and Page, Ben and R{\"u}fenacht, Martin and Sch{\"o}nherr, Marek and Watt, Graeme},
    title = "{LHAPDF6: parton density access in the LHC precision era}",
    eprint = "1412.7420",
    archivePrefix = "arXiv",
    primaryClass = "hep-ph",
    reportNumber = "GLAS-PPE-2014-05, MCNET-14-29, IPPP-14-111, DCPT-14-222",
    doi = "10.1140/epjc/s10052-015-3318-8",
    journal = "Eur. Phys. J. C",
    volume = "75",
    pages = "132",
    year = "2015"
}

@article{Cascioli:2011va,
    author = "Cascioli, Fabio and Maierhofer, Philipp and Pozzorini, Stefano",
    title = "{Scattering Amplitudes with Open Loops}",
    eprint = "1111.5206",
    archivePrefix = "arXiv",
    primaryClass = "hep-ph",
    reportNumber = "ZU-TH-23-11, LPN11-66",
    doi = "10.1103/PhysRevLett.108.111601",
    journal = "Phys. Rev. Lett.",
    volume = "108",
    pages = "111601",
    year = "2012"
}

@article{Denner:2002ii,
    author = "Denner, Ansgar and Dittmaier, S.",
    title = "{Reduction of one loop tensor five point integrals}",
    eprint = "hep-ph/0212259",
    archivePrefix = "arXiv",
    reportNumber = "MPI-PHT-2002-63, PSI-PR-02-21",
    doi = "10.1016/S0550-3213(03)00184-6",
    journal = "Nucl. Phys. B",
    volume = "658",
    pages = "175--202",
    year = "2003"
}

@article{Denner:2005nn,
    author = "Denner, Ansgar and Dittmaier, S.",
    title = "{Reduction schemes for one-loop tensor integrals}",
    eprint = "hep-ph/0509141",
    archivePrefix = "arXiv",
    reportNumber = "MPP-2005-84, PSI-PR-05-08",
    doi = "10.1016/j.nuclphysb.2005.11.007",
    journal = "Nucl. Phys. B",
    volume = "734",
    pages = "62--115",
    year = "2006"
}

@article{Denner:2010tr,
    author = "Denner, A. and Dittmaier, S.",
    title = "{Scalar one-loop 4-point integrals}",
    eprint = "1005.2076",
    archivePrefix = "arXiv",
    primaryClass = "hep-ph",
    reportNumber = "FR-PHENO-2010-020, PSI-PR-10-10",
    doi = "10.1016/j.nuclphysb.2010.11.002",
    journal = "Nucl. Phys. B",
    volume = "844",
    pages = "199--242",
    year = "2011"
}

@article{Hoeche:2011fd,
    author = "Hoeche, Stefan and Krauss, Frank and Schonherr, Marek and Siegert, Frank",
    title = "{A critical appraisal of NLO+PS matching methods}",
    eprint = "1111.1220",
    archivePrefix = "arXiv",
    primaryClass = "hep-ph",
    reportNumber = "SLAC-PUB-14661, IPPP-11-67, DCPT-11-134, LPN11-58, FR-PHENO-2011-019, MCNET-11-24",
    doi = "10.1007/JHEP09(2012)049",
    journal = "JHEP",
    volume = "09",
    pages = "049",
    year = "2012"
}

@article{Gleisberg:2007md,
    author = "Gleisberg, Tanju and Krauss, Frank",
    title = "{Automating dipole subtraction for QCD NLO calculations}",
    eprint = "0709.2881",
    archivePrefix = "arXiv",
    primaryClass = "hep-ph",
    reportNumber = "DCPT-07-88, IPPP-07-44",
    doi = "10.1140/epjc/s10052-007-0495-0",
    journal = "Eur. Phys. J. C",
    volume = "53",
    pages = "501--523",
    year = "2008"
}

@article{Gehrmann:2012yg,
    author = "Gehrmann, Thomas and Hoche, Stefan and Krauss, Frank and Schonherr, Marek and Siegert, Frank",
    title = "{NLO QCD matrix elements + parton showers in $e^+e^-$ ---{\ensuremath{>}} hadrons}",
    eprint = "1207.5031",
    archivePrefix = "arXiv",
    primaryClass = "hep-ph",
    reportNumber = "ZU-TH-11-12, SLAC-PUB-15190, IPPP-12-51, DCPT-12-102, LPN12-080, MCNET-12-08, FR-PHENO-2012-018",
    doi = "10.1007/JHEP01(2013)144",
    journal = "JHEP",
    volume = "01",
    pages = "144",
    year = "2013"
}

@article{PDF4LHCWorkingGroup:2022cjn,
    author = "Ball, Richard D. and others",
    collaboration = "PDF4LHC Working Group",
    title = "{The PDF4LHC21 combination of global PDF fits for the LHC Run III}",
    eprint = "2203.05506",
    archivePrefix = "arXiv",
    primaryClass = "hep-ph",
    reportNumber = "Edinburgh 2021/31, FERMILAB-PUB-22-121-QIS-SCD-T, MSUHEP-22-010, SMU-HEP-22-01, Nikhef 2021-033",
    doi = "10.1088/1361-6471/ac7216",
    journal = "J. Phys. G",
    volume = "49",
    number = "8",
    pages = "080501",
    year = "2022"
}

@article{Iskauskas:2026rxi,
    author = "Iskauskas, Andrew and Knobbe, Max and Krauss, Frank and Schumann, Steffen",
    title = "{Robust calibration of non-perturbative models with history matching}",
    eprint = "2602.22324",
    archivePrefix = "arXiv",
    primaryClass = "hep-ph",
    reportNumber = "FERMILAB-PUB-26-0091-T, IPPP/26/018, MCNET-26-02",
    doi = "10.1007/JHEP08(2026)066",
    journal = "JHEP",
    volume = "08",
    pages = "066",
    year = "2026"
}

@article{Pabst:2026pwv,
    author = "Pabst, Moritz and Knobbe, Max and Krauss, Frank and Schumann, Steffen",
    title = "{Reweighting underlying event and colour reconnection parameter variations in Sherpa}",
    eprint = "2606.24702",
    archivePrefix = "arXiv",
    primaryClass = "hep-ph",
    reportNumber = "FERMILAB-PUB-26-0425-T, IPPP/26/53, MCNET-26-16",
    doi = "10.1007/JHEP09(2026)087",
    journal = "JHEP",
    volume = "09",
    pages = "087",
    year = "2026"
}

@article{Knobbe:2023ehi,
    author = "Knobbe, Max and Reichelt, Daniel and Schumann, Steffen",
    title = "{(N)NLO+NLL{\textquoteright} accurate predictions for plain and groomed 1-jettiness in neutral current DIS}",
    eprint = "2306.17736",
    archivePrefix = "arXiv",
    primaryClass = "hep-ph",
    reportNumber = "MCNET-23-07, IPPP/23/32",
    doi = "10.1007/JHEP09(2023)194",
    journal = "JHEP",
    volume = "09",
    pages = "194",
    year = "2023"
}

@article{Winter:2003tt,
    author = "Winter, Jan-Christopher and Krauss, Frank and Soff, Gerhard",
    title = "{A Modified cluster hadronization model}",
    eprint = "hep-ph/0311085",
    archivePrefix = "arXiv",
    reportNumber = "CERN-TH-2003-272",
    doi = "10.1140/epjc/s2004-01960-8",
    journal = "Eur. Phys. J. C",
    volume = "36",
    pages = "381--395",
    year = "2004"
}

@article{Webber:1983if,
    author = "Webber, B. R.",
    title = "{A QCD Model for Jet Fragmentation Including Soft Gluon Interference}",
    reportNumber = "CERN-TH-3713",
    doi = "10.1016/0550-3213(84)90333-X",
    journal = "Nucl. Phys. B",
    volume = "238",
    pages = "492--528",
    year = "1984"
}

@article{Hoeche:2010kg,
    author = "Hoche, Stefan and Krauss, Frank and Schonherr, Marek and Siegert, Frank",
    title = "{NLO matrix elements and truncated showers}",
    eprint = "1009.1127",
    archivePrefix = "arXiv",
    primaryClass = "hep-ph",
    reportNumber = "ZU-TH-13-10, IPPP-10-73, DCPT-10-146, CERN-PH-TH-2010-195, MCNET-10-17",
    doi = "10.1007/JHEP08(2011)123",
    journal = "JHEP",
    volume = "08",
    pages = "123",
    year = "2011"
}

@book{Andersson:1997xwk,
    author = "Andersson, Bo",
    title = "{The Lund Model}",
    doi = "10.1017/9781009401296",
    isbn = "978-1-009-40129-6",
    publisher = "Cambridge University Press",
    volume = "7",
    year = "1998"
}

@article{Andersson:1983jt,
    author = "Andersson, Bo and Gustafson, G. and Soderberg, B.",
    title = "{A General Model for Jet Fragmentation}",
    reportNumber = "LU-TP-83-2",
    doi = "10.1007/BF01407824",
    journal = "Z. Phys. C",
    volume = "20",
    pages = "317",
    year = "1983"
}

@article{Sjostrand:2006za,
    author = "Sjostrand, Torbjorn and Mrenna, Stephen and Skands, Peter Z.",
    title = "{PYTHIA 6.4 Physics and Manual}",
    eprint = "hep-ph/0603175",
    archivePrefix = "arXiv",
    reportNumber = "FERMILAB-PUB-06-052-CD-T, LU-TP-06-13",
    doi = "10.1088/1126-6708/2006/05/026",
    journal = "JHEP",
    volume = "05",
    pages = "026",
    year = "2006"
}

@article{Sjostrand:1986hx,
    author = "Sjostrand, Torbjorn and Bengtsson, Mats",
    title = "{The Lund Monte Carlo for Jet Fragmentation and e+ e- Physics. Jetset Version 6.3: An Update}",
    reportNumber = "LU-TP-86-22",
    doi = "10.1016/0010-4655(87)90054-3",
    journal = "Comput. Phys. Commun.",
    volume = "43",
    pages = "367",
    year = "1987"
}

@article{Bengtsson:1987kr,
    author = "Bengtsson, Hans-Uno and Sjostrand, Torbjorn",
    title = "{The Lund Monte Carlo for Hadronic Processes: Pythia Version 4.8}",
    reportNumber = "LU-TP-87-3, UCLA-87-001",
    doi = "10.1016/0010-4655(87)90036-1",
    journal = "Comput. Phys. Commun.",
    volume = "46",
    pages = "43",
    year = "1987"
}

@article{Sjostrand:1993yb,
    author = "Sjostrand, Torbjorn",
    title = "{High-energy physics event generation with PYTHIA 5.7 and JETSET 7.4}",
    reportNumber = "CERN-TH-7111-93",
    doi = "10.1016/0010-4655(94)90132-5",
    journal = "Comput. Phys. Commun.",
    volume = "82",
    pages = "74--90",
    year = "1994"
}

@article{Gottschalk:1983fm,
    author = "Gottschalk, Thomas D.",
    title = "{An Improved Description of Hadronization in the {QCD} Cluster Model for $e^+ e^-$ Annihilation}",
    reportNumber = "CALT-68-1052",
    doi = "10.1016/0550-3213(84)90253-0",
    journal = "Nucl. Phys. B",
    volume = "239",
    pages = "349--381",
    year = "1984"
}

@article{Meinzinger:2025pam,
    author = "Meinzinger, Peter and Reichelt, Daniel and Silvetti, Federico",
    title = "{Event generation at MEPS@NLO accuracy in neutral and charged current DIS at the EIC}",
    eprint = "2506.08994",
    archivePrefix = "arXiv",
    primaryClass = "hep-ph",
    reportNumber = "ZU-TH 43/25, CERN-TH-2025-110, IPPP/25/31, MCNET-25-13",
    doi = "10.1103/1c38-jrb1",
    journal = "Phys. Rev. D",
    volume = "112",
    number = "7",
    pages = "074039",
    year = "2025"
}

@article{Banfi:2023mhz,
    author = {Banfi, Andrea and Ferrario Ravasio, Silvia and J{\"a}ger, Barbara and Karlberg, Alexander and Reichenbach, Felix and Zanderighi, Giulia},
    title = "{A POWHEG generator for deep inelastic scattering}",
    eprint = "2309.02127",
    archivePrefix = "arXiv",
    primaryClass = "hep-ph",
    reportNumber = "CERN-TH-2023-152",
    doi = "10.1007/JHEP02(2024)023",
    journal = "JHEP",
    volume = "02",
    pages = "023",
    year = "2024"
}

@article{Carli:2010cg,
    author = "Carli, Tancredi and Gehrmann, Thomas and Hoeche, Stefan",
    title = "{Hadronic final states in deep-inelastic scattering with Sherpa}",
    eprint = "0912.3715",
    archivePrefix = "arXiv",
    primaryClass = "hep-ph",
    reportNumber = "ZU-TH-20-09, MCNET-09-19",
    doi = "10.1140/epjc/s10052-010-1261-2",
    journal = "Eur. Phys. J. C",
    volume = "67",
    pages = "73--97",
    year = "2010"
}

@article{Buonocore:2024pdv,
    author = "Buonocore, Luca and Limatola, Giovanni and Nason, Paolo and Tramontano, Francesco",
    title = "{An event generator for Lepton-Hadron deep inelastic scattering at NLO+PS with POWHEG including mass effects}",
    eprint = "2406.05115",
    archivePrefix = "arXiv",
    primaryClass = "hep-ph",
    reportNumber = "CERN-TH-2024-070",
    doi = "10.1007/JHEP08(2024)083",
    journal = "JHEP",
    volume = "08",
    pages = "083",
    year = "2024"
}

@article{Krauss:2026lzf,
    author = "Krauss, Frank and Reichelt, Daniel",
    title = "{Heavy charm quark production in deep-inelastic scattering of atmospheric neutrinos}",
    eprint = "2612.05376",
    archivePrefix = "arXiv",
    primaryClass = "hep-ph",
    reportNumber = "IPPP/26/92, CERN-TH-2026-327, MCNET-26-39",
    month = "12",
    year = "2026"
}

@article{FerrarioRavasio:2024kem,
    author = {Ferrario Ravasio, Silvia and Gauld, Rhorry and J{\"a}ger, Barbara and Karlberg, Alexander and Zanderighi, Giulia},
    title = "{An event generator for neutrino-induced deep inelastic scattering and applications to neutrino astronomy}",
    eprint = "2407.03894",
    archivePrefix = "arXiv",
    primaryClass = "hep-ph",
    reportNumber = "CERN-TH-2024-091, MPP-2024-121",
    doi = "10.1140/epjc/s10052-025-14539-6",
    journal = "Eur. Phys. J. C",
    volume = "85",
    number = "8",
    pages = "888",
    year = "2025"
}

@article{Karlberg:2024hnl,
    author = "Karlberg, Alexander",
    title = "{disorder: Deep inelastic scattering at high orders}",
    eprint = "2401.16964",
    archivePrefix = "arXiv",
    primaryClass = "hep-ph",
    reportNumber = "CERN-TH-2023-229",
    doi = "10.21468/SciPostPhysCodeb.32",
    journal = "SciPost Phys. Codeb.",
    volume = "2024",
    pages = "32",
    year = "2024"
}

@article{Borsa:2024rmh,
    author = {Borsa, Ignacio and J{\"a}ger, Barbara},
    title = "{Parton-shower effects in polarized deep inelastic scattering}",
    eprint = "2404.07702",
    archivePrefix = "arXiv",
    primaryClass = "hep-ph",
    doi = "10.1007/JHEP07(2024)177",
    journal = "JHEP",
    volume = "07",
    pages = "177",
    year = "2024"
}

@article{Ahmadova:2025vzd,
    author = "Ahmadova, F. and others",
    title = "{The large hadron electron collider as a bridge project for CERN}",
    eprint = "2503.17727",
    archivePrefix = "arXiv",
    primaryClass = "hep-ex",
    doi = "10.1088/1361-6471/aebca1",
    journal = "J. Phys. G",
    volume = "53",
    number = "11",
    pages = "110501",
    year = "2026"
}

@article{AbdulKhalek:2021gbh,
    author = "Abdul Khalek, R. and others",
    title = "{Science Requirements and Detector Concepts for the Electron-Ion Collider}: {EIC Yellow Report}",
    eprint = "2103.05419",
    archivePrefix = "arXiv",
    primaryClass = "physics.ins-det",
    reportNumber = "BNL-220990-2021-FORE, JLAB-PHY-21-3198, LA-UR-21-20953",
    doi = "10.1016/j.nuclphysa.2022.122447",
    journal = "Nucl. Phys. A",
    volume = "1026",
    pages = "122447",
    year = "2022"
}

@article{Accardi:2012qut,
    author = "Accardi, A. and others",
    editor = "Deshpande, A. and Meziani, Z. E. and Qiu, J. W.",
    title = "{Electron Ion Collider: The Next QCD Frontier}: {Understanding the glue that binds us all}",
    eprint = "1212.1701",
    archivePrefix = "arXiv",
    primaryClass = "nucl-ex",
    reportNumber = "BNL-98815-2012-JA, JLAB-PHY-12-1652",
    doi = "10.1140/epja/i2016-16268-9",
    journal = "Eur. Phys. J. A",
    volume = "52",
    number = "9",
    pages = "268",
    year = "2016"
}

@article{Helenius:2026odp,
    author = "Helenius, Ilkka and Laulainen, Joni O. and Preuss, Christian T.",
    title = "{Multiplicative matching of neutral current deep-inelastic scattering processes at next-to-leading order in PYTHIA 8}",
    eprint = "2605.00502",
    archivePrefix = "arXiv",
    primaryClass = "hep-ph",
    reportNumber = "P3H-26-033, MCNET-26-08, TTK-26-13",
    month = "5",
    year = "2026"
}

@article{Catani:1996vz,
    author = "Catani, S. and Seymour, M. H.",
    title = "{A General algorithm for calculating jet cross-sections in NLO QCD}",
    eprint = "hep-ph/9605323",
    archivePrefix = "arXiv",
    reportNumber = "CERN-TH-96-029, CERN-TH-96-29",
    doi = "10.1016/S0550-3213(96)00589-5",
    journal = "Nucl. Phys. B",
    volume = "485",
    pages = "291--419",
    year = "1997",
    note = "[Erratum: Nucl.Phys.B 510, 503--504 (1998)]"
}

@article{Catani:2002hc,
    author = "Catani, Stefano and Dittmaier, Stefan and Seymour, Michael H. and Trocsanyi, Zoltan",
    title = "{The Dipole formalism for next-to-leading order QCD calculations with massive partons}",
    eprint = "hep-ph/0201036",
    archivePrefix = "arXiv",
    reportNumber = "CERN-TH-2001-305, DESY-01-099",
    doi = "10.1016/S0550-3213(02)00098-6",
    journal = "Nucl. Phys. B",
    volume = "627",
    pages = "189--265",
    year = "2002"
}

@article{McCabe01051984,
author = {McCabe, George P.},
title = {Principal Variables},
journal = {Technometrics},
volume = {26},
number = {2},
pages = {137--144},
year = {1984},
publisher = {Taylor \& Francis},
doi = {10.1080/00401706.1984.10487939},
URL = {https://www.tandfonline.com/doi/abs/10.1080/00401706.1984.10487939},
eprint = {https://www.tandfonline.com/doi/pdf/10.1080/00401706.1984.10487939}
}

@article{Maguire:2017ypu,
    author = "Maguire, Eamonn and Heinrich, Lukas and Watt, Graeme",
    editor = "Mount, Richard and Tull, Craig",
    title = "{HEPData: a repository for high energy physics data}",
    eprint = "1704.05473",
    archivePrefix = "arXiv",
    primaryClass = "hep-ex",
    reportNumber = "IPPP-17-31",
    doi = "10.1088/1742-6596/898/10/102006",
    journal = "J. Phys. Conf. Ser.",
    volume = "898",
    number = "10",
    pages = "102006",
    year = "2017"
}

@misc{HepData,
    howpublished = {https://www.hepdata.net/}
}

@inproceedings{Bromley:1995np,
    author = "Bromley, J. and Brook, N. and Bunyatyan, A. and Carli, T. and Grindhammer, Guenter and Kuhlen, M. and Mohr, R. and Hayes, M. and Lonnblad, L.",
    title = "{HZTOOL: A package for Monte Carlo-data comparison at HERA (version 1.0)}",
    booktitle = "{Workshop on Future Physics at HERA (To be followed by meetings 7-9 Feb and 30-31 May 1996 at DESY)}",
    year = "1995"
}

@inproceedings{Waugh:2006ip,
    author = "Waugh, B. M. and Jung, H. and Buckley, A. and Lonnblad, L. and Butterworth, J. M. and Nurse, E.",
    title = "{HZTool and Rivet: Toolkit and Framework for the Comparison of Simulated Final States and Data at Colliders}",
    booktitle = "{15th International Conference on Computing in High Energy and Nuclear Physics}",
    eprint = "hep-ph/0605034",
    archivePrefix = "arXiv",
    month = "5",
    year = "2006"
}

@misc{HZTool,
    howpublished = {https://hztool.hepforge.org/}
}

@article{H1:2024pvu,
    author = "Andreev, V. and others",
    collaboration = "H1",
    title = "{Measurement of groomed event shape observables in deep-inelastic electron-proton scattering at HERA}",
    eprint = "2403.10134",
    archivePrefix = "arXiv",
    primaryClass = "hep-ex",
    reportNumber = "DESY-24-036",
    doi = "10.1140/epjc/s10052-024-12987-0",
    journal = "Eur. Phys. J. C",
    volume = "84",
    number = "7",
    pages = "718",
    year = "2024"
}

@article{H1:2024aze,
    author = "Andreev, V. and others",
    collaboration = "H1",
    title = "{Measurement of the 1-jettiness event shape observable in deep-inelastic electron-proton scattering at HERA}",
    eprint = "2403.10109",
    archivePrefix = "arXiv",
    primaryClass = "hep-ex",
    reportNumber = "DESY-24-035",
    doi = "10.1140/epjc/s10052-024-13115-8",
    journal = "Eur. Phys. J. C",
    volume = "84",
    number = "8",
    pages = "785",
    year = "2024"
}

@article{Larkoski:2014wba,
    author = "Larkoski, Andrew J. and Marzani, Simone and Soyez, Gregory and Thaler, Jesse",
    title = "{Soft Drop}",
    eprint = "1402.2657",
    archivePrefix = "arXiv",
    primaryClass = "hep-ph",
    reportNumber = "MIT-CTP-4531, DCPT-14-24, IPPP-14-12",
    doi = "10.1007/JHEP05(2014)146",
    journal = "JHEP",
    volume = "05",
    pages = "146",
    year = "2014"
}

@article{H1:2024mox,
    author = "Andreev, V. and others",
    collaboration = "H1",
    title = "{Machine Learning-Assisted Measurement of Lepton-Jet Azimuthal Angular Asymmetries in Deep-Inelastic Scattering at HERA}",
    eprint = "2412.14092",
    archivePrefix = "arXiv",
    primaryClass = "hep-ex",
    reportNumber = "DESY24-200",
    month = "12",
    year = "2024"
}

@article{H1:2024nde,
    author = "Andreev, V. and others",
    collaboration = "H1",
    title = "{Observation and differential cross section measurement of neutral current DIS events with an empty hemisphere in the Breit frame}",
    eprint = "2403.08982",
    archivePrefix = "arXiv",
    primaryClass = "hep-ex",
    reportNumber = "DESY-24-034",
    doi = "10.1140/epjc/s10052-024-13003-1",
    journal = "Eur. Phys. J. C",
    volume = "84",
    number = "7",
    pages = "720",
    year = "2024"
}

@article{H1:2004nvb,
    author = "Aktas, A. and others",
    collaboration = "H1",
    title = "{Measurement of dijet production at low Q**2 at HERA}",
    eprint = "hep-ex/0401010",
    archivePrefix = "arXiv",
    reportNumber = "DESY-03-206",
    doi = "10.1140/epjc/s2004-01989-7",
    journal = "Eur. Phys. J. C",
    volume = "37",
    pages = "141--159",
    year = "2004"
}

@article{Arratia:2020ssx,
    author = "Arratia, Miguel and Makris, Yiannis and Neill, Duff and Ringer, Felix and Sato, Nobuo",
    title = "{Asymmetric jet clustering in deep-inelastic scattering}",
    eprint = "2006.10751",
    archivePrefix = "arXiv",
    primaryClass = "hep-ph",
    reportNumber = "JLAB-THY-20-3209",
    doi = "10.1103/PhysRevD.104.034005",
    journal = "Phys. Rev. D",
    volume = "104",
    number = "3",
    pages = "034005",
    year = "2021"
}

@article{Cacciari:2008gp,
    author = "Cacciari, Matteo and Salam, Gavin P. and Soyez, Gregory",
    title = "{The anti-$k_t$ jet clustering algorithm}",
    eprint = "0802.1189",
    archivePrefix = "arXiv",
    primaryClass = "hep-ph",
    reportNumber = "LPTHE-07-03",
    doi = "10.1088/1126-6708/2008/04/063",
    journal = "JHEP",
    volume = "04",
    pages = "063",
    year = "2008"
}

@article{H1:2005cox,
    author = "Aktas, A. and others",
    collaboration = "H1",
    title = "{Forward jet production in deep inelastic scattering at HERA}",
    eprint = "hep-ex/0508055",
    archivePrefix = "arXiv",
    reportNumber = "DESY-05-135",
    doi = "10.1140/epjc/s2005-02471-x",
    journal = "Eur. Phys. J. C",
    volume = "46",
    pages = "27--42",
    year = "2006"
}

@article{H1:2004bwe,
    author = "Aktas, A. and others",
    collaboration = "H1",
    title = "{Inclusive production of D+, D0, D+(s) and D*+ mesons in deep inelastic scattering at HERA}",
    eprint = "hep-ex/0408149",
    archivePrefix = "arXiv",
    reportNumber = "DESY-04-156",
    doi = "10.1140/epjc/s2004-02069-x",
    journal = "Eur. Phys. J. C",
    volume = "38",
    pages = "447--459",
    year = "2005"
}

@article{H1:1998vns,
    author = "Adloff, C. and others",
    collaboration = "H1",
    title = "{Dijet event rates in deep inelastic scattering at HERA}",
    eprint = "hep-ex/9806029",
    archivePrefix = "arXiv",
    reportNumber = "DESY-98-076",
    doi = "10.1007/s100520050705",
    journal = "Eur. Phys. J. C",
    volume = "13",
    pages = "415--426",
    year = "2000"
}

@article{ZEUS:1999qnm,
    author = "Breitweg, J. and others",
    collaboration = "ZEUS",
    title = "{Measurement of D*+- production and the charm contribution to F(2) in deep inelastic scattering at HERA}",
    eprint = "hep-ex/9908012",
    archivePrefix = "arXiv",
    reportNumber = "DESY-99-101, ANL-HEP-PR-99-94",
    doi = "10.1007/s100529900244",
    journal = "Eur. Phys. J. C",
    volume = "12",
    pages = "35--52",
    year = "2000"
}

@article{ZEUS:1995acw,
    author = "Derrick, M. and others",
    collaboration = "ZEUS",
    title = "{Inclusive charged particle distributions in deep inelastic scattering events at HERA}",
    eprint = "hep-ex/9511010",
    archivePrefix = "arXiv",
    reportNumber = "DESY-95-221",
    doi = "10.1007/s002880050075",
    journal = "Z. Phys. C",
    volume = "70",
    pages = "1--16",
    year = "1996"
}

@article{Bellm:2015jjp,
    author = "Bellm, Johannes and others",
    title = "{Herwig 7.0/Herwig++ 3.0 release note}",
    eprint = "1512.01178",
    archivePrefix = "arXiv",
    primaryClass = "hep-ph",
    reportNumber = "CERN-PH-TH-2015-289, MAN-HEP-2015-15, IFJPAN-IV-2015-13, KA-TP-18-2015, DCPT-15-142, MCNET-15-28, IPPP-15-71, HERWIG-2015-01",
    doi = "10.1140/epjc/s10052-016-4018-8",
    journal = "Eur. Phys. J. C",
    volume = "76",
    number = "4",
    pages = "196",
    year = "2016"
}

@article{ePIC:2026sgq,
    author = "Abbott, D. and others",
    collaboration = "ePIC",
    title = "{ePIC Early Science Report}",
    eprint = "2608.05377",
    archivePrefix = "arXiv",
    primaryClass = "nucl-ex",
    reportNumber = "epic-AN-AC-2026-004",
    month = "8",
    year = "2026"
}

@article{ALICE:2016fzo,
    author = "Adam, Jaroslav and others",
    collaboration = "ALICE",
    title = "{Enhanced production of multi-strange hadrons in high-multiplicity proton-proton collisions}",
    eprint = "1606.07424",
    archivePrefix = "arXiv",
    primaryClass = "nucl-ex",
    reportNumber = "CERN-EP-2016-153",
    doi = "10.1038/nphys4111",
    journal = "Nature Phys.",
    volume = "13",
    pages = "535--539",
    year = "2017"
}

@article{ALICE:2021dhb,
    author = "Acharya, Shreyasi and others",
    collaboration = "ALICE",
    title = "{Charm-quark fragmentation fractions and production cross section at midrapidity in pp collisions at the LHC}",
    eprint = "2105.06335",
    archivePrefix = "arXiv",
    primaryClass = "nucl-ex",
    reportNumber = "CERN-EP-2021-088",
    doi = "10.1103/PhysRevD.105.L011103",
    journal = "Phys. Rev. D",
    volume = "105",
    number = "1",
    pages = "L011103",
    year = "2022"
}

@article{Stewart:2010tn,
    author = "Stewart, Iain W. and Tackmann, Frank J. and Waalewijn, Wouter J.",
    title = "{N-Jettiness: An Inclusive Event Shape to Veto Jets}",
    eprint = "1004.2489",
    archivePrefix = "arXiv",
    primaryClass = "hep-ph",
    reportNumber = "MIT-CTP-4139",
    doi = "10.1103/PhysRevLett.105.092002",
    journal = "Phys. Rev. Lett.",
    volume = "105",
    pages = "092002",
    year = "2010"
}

@article{Kang:2012zr,
    author = "Kang, Zhong-Bo and Mantry, Sonny and Qiu, Jian-Wei",
    title = "{N-Jettiness as a Probe of Nuclear Dynamics}",
    eprint = "1204.5469",
    archivePrefix = "arXiv",
    primaryClass = "hep-ph",
    doi = "10.1103/PhysRevD.86.114011",
    journal = "Phys. Rev. D",
    volume = "86",
    pages = "114011",
    year = "2012"
}

@article{Kang:2013nha,
    author = "Kang, Daekyoung and Lee, Christopher and Stewart, Iain W.",
    title = "{Using 1-Jettiness to Measure 2 Jets in DIS 3 Ways}",
    eprint = "1303.6952",
    archivePrefix = "arXiv",
    primaryClass = "hep-ph",
    reportNumber = "MIT-CTP-4375, LA-UR-13-20960",
    doi = "10.1103/PhysRevD.88.054004",
    journal = "Phys. Rev. D",
    volume = "88",
    pages = "054004",
    year = "2013"
}

@article{Kang:2014qba,
    author = "Kang, Daekyoung and Lee, Christopher and Stewart, Iain W.",
    title = "{Analytic calculation of 1-jettiness in DIS at $\mathcal{O}(\alpha_s)$}",
    eprint = "1407.6706",
    archivePrefix = "arXiv",
    primaryClass = "hep-ph",
    reportNumber = "MIT-CTP-4567, LA-UR-14-25039, NSF-KITP-14-079",
    doi = "10.1007/JHEP11(2014)132",
    journal = "JHEP",
    volume = "11",
    pages = "132",
    year = "2014"
}

@article{Antonelli:1999kx,
    author = "Antonelli, Vito and Dasgupta, Mrinal and Salam, Gavin P.",
    title = "{Resummation of thrust distributions in DIS}",
    eprint = "hep-ph/9912488",
    archivePrefix = "arXiv",
    reportNumber = "BICOCCA-FT-99-32, CERN-TH-99-396",
    doi = "10.1088/1126-6708/2000/02/001",
    journal = "JHEP",
    volume = "02",
    pages = "001",
    year = "2000"
}

@article{Ellis:1992qq,
    author = "Ellis, Stephen D. and Kunszt, Zoltan and Soper, Davison E.",
    title = "{Jets at hadron colliders at order $\alpha_s^3$: A look inside}",
    eprint = "hep-ph/9208249",
    archivePrefix = "arXiv",
    reportNumber = "UW-PT-92-01, DOE-ER-40614-16",
    doi = "10.1103/PhysRevLett.69.3615",
    journal = "Phys. Rev. Lett.",
    volume = "69",
    pages = "3615--3618",
    year = "1992"
}

@article{Seymour:1997kj,
    author = "Seymour, M. H.",
    title = "{Jet shapes in hadron collisions: Higher orders, resummation and hadronization}",
    eprint = "hep-ph/9707338",
    archivePrefix = "arXiv",
    reportNumber = "RAL-TR-97-026",
    doi = "10.1016/S0550-3213(97)00711-6",
    journal = "Nucl. Phys. B",
    volume = "513",
    pages = "269--300",
    year = "1998"
}

@article{ZEUS:1997fjy,
    author = "Breitweg, J. and others",
    collaboration = "ZEUS",
    title = "{Measurement of jet shapes in photoproduction at HERA}",
    eprint = "hep-ex/9710002",
    archivePrefix = "arXiv",
    reportNumber = "DESY-97-191",
    doi = "10.1007/s100520050124",
    journal = "Eur. Phys. J. C",
    volume = "2",
    pages = "61--75",
    year = "1998"
}

@article{Arratia:2019vju,
    author = "Arratia, Miguel and Song, Youqi and Ringer, Felix and Jacak, Barbara V.",
    title = "{Jets as precision probes in electron-nucleus collisions at the future Electron-Ion Collider}",
    eprint = "1912.05931",
    archivePrefix = "arXiv",
    primaryClass = "nucl-ex",
    doi = "10.1103/PhysRevC.101.065204",
    journal = "Phys. Rev. C",
    volume = "101",
    number = "6",
    pages = "065204",
    year = "2020"
}

@article{Page:2019gbf,
    author = "Page, B. S. and Chu, Xiaoxuan and Aschenauer, E. C.",
    title = "{Experimental Aspects of Jet Physics at a Future EIC}",
    eprint = "1911.00657",
    archivePrefix = "arXiv",
    primaryClass = "hep-ph",
    doi = "10.1103/PhysRevD.101.072003",
    journal = "Phys. Rev. D",
    volume = "101",
    number = "7",
    pages = "072003",
    year = "2020"
}

@article{Jain:2023fce,
    author = "Jain, Siddharth and Aggarwal, R. and Kaur, M.",
    title = "{Jet substructure in neutral current deep inelastic $e^+p$ scattering at the upcoming Electron-Ion Collider}",
    eprint = "2302.06941",
    archivePrefix = "arXiv",
    primaryClass = "hep-ph",
    doi = "10.1103/PhysRevD.107.116002",
    journal = "Phys. Rev. D",
    volume = "107",
    number = "11",
    pages = "116002",
    year = "2023"
}

@article{Streng:1979pv,
    author = "Streng, K. H. and Walsh, T. F. and Zerwas, P. M.",
    title = "{Quark and Gluon Jets in the Breit Frame of Lepton - Nucleon Scattering}",
    reportNumber = "DESY-79-10",
    doi = "10.1007/BF01474667",
    journal = "Z. Phys. C",
    volume = "2",
    pages = "237",
    year = "1979"
}

@article{ZEUS:1995red,
    author = "Derrick, M. and others",
    collaboration = "ZEUS",
    title = "{Measurement of multiplicity and momentum spectra in the current fragmentation region of the Breit frame at HERA}",
    eprint = "hep-ex/9501012",
    archivePrefix = "arXiv",
    reportNumber = "DESY-95-007",
    doi = "10.1007/BF01564824",
    journal = "Z. Phys. C",
    volume = "67",
    pages = "93--108",
    year = "1995"
}

@article{ZEUS:1999ies,
    author = "Breitweg, J. and others",
    collaboration = "ZEUS",
    title = "{Measurement of multiplicity and momentum spectra in the current and target regions of the Breit frame in deep inelastic scattering at HERA}",
    eprint = "hep-ex/9903056",
    archivePrefix = "arXiv",
    reportNumber = "DESY-99-041",
    doi = "10.1007/s100520050630",
    journal = "Eur. Phys. J. C",
    volume = "11",
    pages = "251--270",
    year = "1999"
}

\end{document}